\documentclass[aps,prb,twocolumn,superscriptaddress]{revtex4-2}
\usepackage{amsmath}
\usepackage{amsfonts}
\usepackage{amssymb}
\usepackage{bbm}
\usepackage{graphicx}
\usepackage{xcolor}
\usepackage[colorlinks=True]{hyperref}
\usepackage{hypcap}
\usepackage{hyperref}
\usepackage{bbold}
\usepackage{braket}
\usepackage{bm}
\usepackage{dsfont}
\usepackage{mathtools}
\usepackage[export]{adjust box} 
\usepackage{verbatim}
\usepackage{wasysym}
\usepackage[compatibility=false, labelsep=period]{caption}
\DeclareCaptionJustification{fulljust}{\leftskip=0pt\rightskip=0pt\parfillskip=0pt plus 1fil\relax}
\usepackage{subcaption}

\begin{document}
\title{Local charge configurations cannot be recovered locally}

\author{Yi-Cheng Wang}
\affiliation{Department of Physics, University of California, Berkeley, CA 94720, USA}

\author{Jer{o}me Lloyd}
\affiliation{Max-Planck-Institut f\"ur Quantenoptik, Hans-Kopfermann-Straße 1, D-85748 Garching, Germany}
\affiliation{Munich Center for Quantum Science and Technology (MCQST), Schellingstraße 4, D-80799 Munich, Germany}

\author{Sarang Gopalakrishnan}
\affiliation{ECE Department, Princeton University, Princeton, NJ 08544, USA}

\author{Samuel J. Garratt}
\affiliation{Department of Physics, Princeton University, Princeton, NJ 08544, USA}

\begin{abstract}
We introduce a Monte Carlo method for calculating conditional correlations in probability distributions arising from arbitrary classical stochastic processes. To demonstrate the method we study exclusion processes in one and two spatial dimensions. Starting from a fixed particle configuration, the conditional mutual information (CMI) becomes long-range at a finite critical time in two dimensions. The large CMI at late times has two contributions: conditional correlations in the particle \emph{number} and in the particle \emph{configurations}. To isolate these contributions we introduce a symmetry-resolved CMI (SCMI), which controls how far particle-conserving noise can be locally reversed. Using a worm algorithm for sampling conditional distributions over spacetime trajectories, we show that the late-time SCMI decays as a power-law in space, with a prefactor that decays as a power of time. We also find agreement with analytical calculations in an approximate field theory for conditional correlations. These results indicate that distributions generated by charge-conserving processes in two spatial dimensions have scale-invariant features at arbitrarily late times. Hence, local charge configurations cannot be recovered from local data alone.
\end{abstract}

\maketitle

\section{Introduction}

That Gibbs states of thermodynamically large systems can be classified into phases of matter is a familiar fact~\cite{chaikin1995principles}. Extending this classification to general high-dimensional probability distributions beyond Gibbs states has remained an active research topic. Recent work---addressing the more general question of classifying \emph{quantum} mixed states---has arrived at a dynamical characterization of such phases \cite{coser2019classification,rakovszky2024defining,sang2025stability,sang2025mixed}, which reads as follows in the classical setting: two probability distributions are in the same phase if one can go back and forth between them using local (and locally reversible) Markov processes, denoted $\mathcal{N}$ and $\mathcal{R}$ respectively (in many cases these processes can be understood as noise and recovery). Here, \emph{local} reversibility means that the action of $\mathcal{N}$ on some subsystem is reversed by $\mathcal{R}$ acting on and near that subsystem. 

The error in any such local reconstruction is controlled by the \emph{conditional mutual information} (CMI): to recover a region $A$, one needs to use a region $B$ around it such that $A$ is uncorrelated with its surroundings \emph{conditional} on the state of $B$. If the CMI is short-range then, by the Hammersley-Clifford theorem~\cite{clifford1971markov}, the distribution is a Gibbs state. However, recent work has shown that many nonequilibrium phenomena --- including thresholds in error correction and in the process of learning from data --- feature states whose long-range CMI is an essential feature (e.g., obstructing local recovery from errors) \cite{lessa2025strong,sang2025stability,sang2025mixed,kumar2026unlearnable,hu2026learning,hu2026local,chen2026nonperturbative,chen2026local,chen2026markov,hauser2026strong,lloyd2025diverging,temkin2025charge,vijay2026information,zhang2026local}.

\begin{figure}
\includegraphics[width=\linewidth]{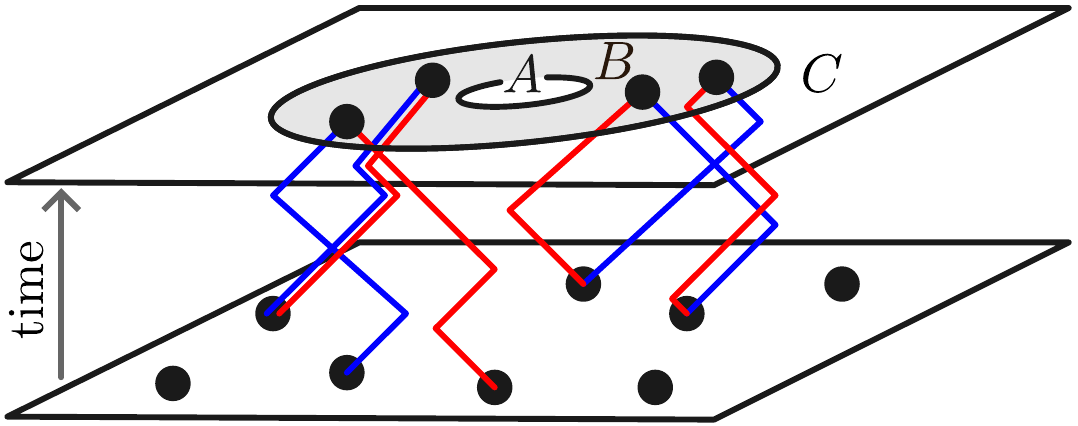}
\caption{Conditional correlations in a two-dimensional exclusion process. We study CMI in the geometry shown, with region $A$ shielded from $C$ by $B$ (gray region in upper layer). A fixed initial configuration (black circles in lower layer) evolves for a time $t$ and we then condition on a configuration of particles in $B$ (black circles in upper layer). A given configuration of $B$ can in general arise from many different sets of stochastic trajectories; the red and blue paths are two examples. Our Monte Carlo method involves sampling different trajectories consistent with fixed configurations of $B$.}
\label{fig:geometry}
\end{figure}

Characterizing CMI in nonequilibrium probability distributions requires new tools: without an explicit representation of the probability distribution (for example, as a tensor network~\cite{lloyd2025diverging, chen2026local}), access is limited to samples. Generating a conditional distribution from samples might seem prohibitively expensive, as one has to keep generating samples until the conditioned region has the desired configuration---a ``post-selection problem''~\cite{Fisher2023RandomQuantumCircuits}. Our central technical result is a way around this issue: we show how to efficiently calculate the CMI and related quantities in distributions generated by classical stochastic processes.

We assume access to a description of the stochastic process but not to an explicit form of the probability distribution of interest. Knowledge of the process allows us to express the non-equilibrium distribution, indirectly, as a sum over spacetime trajectories weighted by their probabilities. For a local stochastic process these probabilities define a local spacetime Hamiltonian. Trajectories can therefore be updated using standard Monte Carlo (MC) methods that satisfy a trajectory detailed balance (TDB) condition with respect to this spacetime Hamiltonian. Importantly, the stochastic process itself need not satisfy any detailed balance condition. Moreover, since TDB is satisfied at the level of individual updates, we can efficiently sample from conditionals simply by omitting certain updates. 

Under spacetime-local TDB-satisfying updates the divergence of a Markov length, the decay length scale of the CMI, 
is generally associated with a divergence of the algorithm's mixing time (i.e., Monte Carlo time, which is distinct from the ``time'' axis of the trajectory). This feature necessitates the use of nonlocal updates, and here we implement these nonlocal updates of the trajectory using a worm algorithm~\cite{prokofev2001worm}. Our method can be viewed as a variation on transition path sampling \cite{pratt1986statistical,bolhuis2002transition}, adapted to local many-body systems where we only condition on part of the final state. Related quantum Monte Carlo methods have also been used to study measurement-induced phenomena in ground states \cite{baweja2025post,baweja2026shape}, quantum error correction \cite{weinstein2026quantum}, and conditional correlations in classical processes after mapping to quantum imaginary-time evolution \cite{hauser2026strong}. We note also that  Refs.~\cite{sun2026rare,barthel2026conditional} recently implemented a quantum Monte Carlo-inspired cluster update to study rare events in a model for epidemic spreading.

Using our method we characterize the emergence of long-range conditional correlations in processes with conservation laws. Our focus is on the symmetric and asymmetric simple exclusion processes (SSEP and ASEP, respectively) in one and two spatial dimensions. These processes describe the stochastic dynamics of hard-core particles on lattices. In what follows we focus on the standard annular geometry [see Fig.~\ref{fig:geometry}], and use ``distance'', denoted $r$, to mean the width of the annulus $B$. Initially, we take the system to be in a definite configuration: all correlations are zero, and so is the Markov length. At infinite time, the distributions generated by the SSEP and ASEP are essentially structureless, but due to the constraint of fixed particle number they nevertheless have long-range CMI: recovering the state on a subsystem $A$ requires knowing how many particles are in the \emph{entire} complement. A recent study of the the SSEP~\cite{hauser2026strong} argued that the Markov length grows linearly in time in one dimension, and diverges at a finite time in two or more dimensions. 
This growing Markov length was shown to be related to the length-scale on which the total charge in an erased region $A$ can be inferred from its surroundings $B$.

From the perspective of local reversibility, this last question is not a natural one: it asks whether \emph{any} channel can be reversed, but we know the channel $\mathcal{N}$ in this case (SSEP or ASEP) is charge-conserving. The relevant length-scale is instead that on which charge-conserving noise can be reversed. Our second contribution is to introduce a symmetry-resolved CMI (SCMI) that is adapted to conserving noise. Just as a small CMI guarantees the ability to locally recover a distribution from a generic local error, a small SCMI guarantees the ability to recover from a symmetric local error (for example, in SSEP and ASEP, an error that preserves particle number). We prove this claim both for classical and quantum systems; an immediate corollary is that phase transitions driven by symmetric noise must cause the SCMI to diverge~\cite{coser2019classification,sang2025mixed,sang2025stability}. Unlike the CMI, the SCMI for the exclusion process is zero-range both initially and at infinite time. Nevertheless, the SCMI grows under SSEP/ASEP dynamics, and diverges at finite time in two dimensions. Moreover, in the late-time phase, the SCMI remains long-range, decaying approximately as $\sim 1/(t r^2)$, where $r$ is the width of region $B$. This long-range SCMI has a surprising operational meaning: the precise charge configuration in region $A$ cannot be accurately inferred from its surroundings; instead it is conditionally dependent on arbitrarily distant regions.

We support our numerical calculations with an effective theory for conditional correlations in particle number-conserving systems. This theory and its variants, previously studied in  Refs.~\cite{lessa2025strong,temkin2025charge,hauser2026strong}, describes a distribution of random currents on the edges of the lattice of spatial sites, with charges (particle numbers) tied to currents by the conservation law. Earlier work showed that, after conditioning on all of the charges, the distribution of currents can undergo a modified Berezinskii-Kosterlitz-Thouless (BKT) transition as a stiffness parameter is varied; in exclusion processes, this parameter increases with time. Our main analytical contributions in this work are to determine the behavior of the CMI and SCMI of charges in the effective theory. After matching the stiffness parameter to simulations of exclusion processes, we find solid agreement between our predictions and numerics, including a long-range CMI and algebraically decaying SCMI at late times. We note also that our theoretical analyses of the conditional current and charge distributions has clear parallels in recent studies of geometrically local inference problems \cite{nahum2025bayesian,putz2026learning,patil2025shannon,gopalakrishnan2026monitored,wiese2026bayesian,patil2026learning} (see also earlier work in Refs.~\cite{iba1999nishimori,zdeborova2016statistical}).

This work is organized as follows. In Sec.~\ref{sec:SCMI} we discuss conditional correlations and introduce the SCMI. Then in Sec.~\ref{sec:CMC} we show how to calculate these quantities via Monte Carlo sampling of particle worldline configurations. We also define discrete-time exclusion processes and describe our implementation of the worm algorithm in Sec.~\ref{sec:models}. In Sec.~\ref{sec:SEP} we use our method to numerically calculate the CMI and SCMI in exclusion processes and identify a finite-time transition in two spatial dimensions. We also show that late-time behavior can be understood from a Gaussian theory. Section~\ref{sec:Z2} then discusses CMI and SCMI in a related parity-conserving process. We discuss our results and provide an outlook in Sec.~\ref{sec:discussion}. 

\section{Symmetry-resolved conditional mutual information}\label{sec:SCMI}

Here we introduce the SCMI and describe its basic properties. Since our focus is on exclusion processes, whose evolution operators have $\rm{U}(1)$ symmetry, we will use such number-conserving systems to ground our discussion. In Sec.~\ref{sec:Z2} we will also discuss systems whose evolution operators have $\mathbb{Z}_2$ symmetry, but the ideas developed in the present section generalize straightforwardly.

\subsection{Basic properties}

Denoting by $a$ a configuration of the particles in $A$, i.e. $a = \{ n_j|j \in A\}$ with $n_j=0,1$, and similar for configurations $b$ of $B$ and $c$ of $C$, we write the probability for a particular configuration $abc$ of the full system as $p(abc) = p_{ABC}(abc)$. Note that, when we omit the subscripts on probability distributions, we are referring to the full distribution of the particles (which we often refer to as charges). The CMI between $A$ and $C$ conditioned on $B$ is
\begin{align}
	I(A:C|B) \equiv H(A|B) - H(A|BC),\label{eq:CMI}
\end{align}
where e.g. $H(A|B)$ is the conditional Shannon entropy, defined as $H(A|B)=H(AB)-H(B)$, where $H(AB)$ and $H(B)$ are Shannon entropies of $p_{AB} \equiv \sum_c p(abc)$ and $p_B$, respectively. 

The CMI and its generalization to quantum systems control the ability to recover a state following an arbitrary local operation. If a system is described by the distribution $p_{ABC}$ with $I(A:C|B)=\epsilon$, and a local operation is applied to the subregion $A$ (for example, erasure of the degrees of freedom there), then there exists an operation acting only on $AB$ that recovers the original distribution $p_{ABC}$ to with error $\sqrt{\epsilon}$ (as quantified by the total variation  distance). This statement and its quantum analog \cite{fawzi2015quantum} are key to the current understanding of mixed-state phases of matter~\cite{sang2025stability,sang2025mixed}. 

In a system with fixed particle number we can express the CMI as a sum of two terms
\begin{align}
    I(A:C|B) = I(N_A:C|B) + I(A:C|BN_A), \label{eq:chainrule}
\end{align}
where the variable $N_A$ is the total number of particles in subregion $A$. The first term on the right-hand side captures conditional correlations between the number of particles in $A$ and the configuration of $C$. We refer to this as the number CMI (NCMI). If the total number of particles in the system is fixed, so that the conditional entropy $H(N_A|BC)=0$, this term reduces to ${I(N_A:C|B)=H(N_A|B)}$. 

We define the second term in Eq.~\eqref{eq:chainrule} as the SCMI,
\begin{align}
	I(A:C|BN_A) &\equiv H(A|N_A B) - H(A|N_A BC).\label{eq:SCMI}
\end{align} 
Because we condition on $N_A$, the SCMI captures correlations between the locations of the particles in $A$ and in $C$, rather than between the numbers of particles in these regions.

SCMI in a classical probability distribution has the following interpretation. If, for a fixed configuration of $B$, a change in the locations of the particles within $C$ leads to a change in the $B$- and $C$-conditioned distribution over configurations of $A$, then there is SCMI. This idea is illustrated in Fig.~\ref{fig:SCMIdef}. Moreover, in direct analogy with the relation between the CMI and local recovery, in Appendix~\ref{app:recovery} we prove that the SCMI (for classical and quantum systems) is related to the ability to recover the initial state after it is subjected to a number-preserving local operation on $A$. 

It is straightforward to connect the SCMI to this recovery operation in the classical case. First note that the CMI satisfies
\begin{align}
    | p_{ABC} - p_{A|B}p_{BC}| \leq \sqrt{(2\ln2)I(A:C|B)}. \label{eq:CMIbound}
\end{align}
Here the left-hand side is twice the total variation distance between $p_{ABC}$ and the product of marginals $p_{A|B}p_{BC}$, in which the CMI is zero by construction. The analogous statement for the SCMI follows from
\begin{align}
    | p_{ABC} - p_{A|BN_A}p_{BC N_A}| \leq \sqrt{(2\ln2)I(A:C|BN_A)}. \label{eq:SCMIrecovery}
\end{align}
If information on the configuration of the particles in $A$ is lost, but the particle number there does not change, we are left with degrees of freedom described by $p_{BC N_A}$. However, if $I(A:C|BN_A)=\epsilon$, then $p_{ABC}$ can be recovered to within tolerance $O(\sqrt{\epsilon})$ using an operation acting on $N_A B$.

If the CMI decays exponentially $\sim e^{-r/\xi_M}$ with the width $r$ of the shield then the associated length scale $\xi_M$ is known as the Markov length. For $ABC$ the entire system this Markov length controls the required locality of recovery operations $\mathcal{R}$ following generic local noise $\mathcal{N}$. Analogously, if the SCMI $\sim e^{-r/\xi_S}$ with $\xi_S$ the `smarkov length', then recovery of $p_{ABC}$ to within tolerance $O(\sqrt{\epsilon})$ ---  following a number-conserving local error $\mathcal{N}$ on $A$ --- can be achieved using $\mathcal{R}$ acting on a region $AB$ where $B$ has linear extent $\sim \xi_S \ln(1/\epsilon)$.

\begin{figure}
\includegraphics[width=0.47\textwidth]{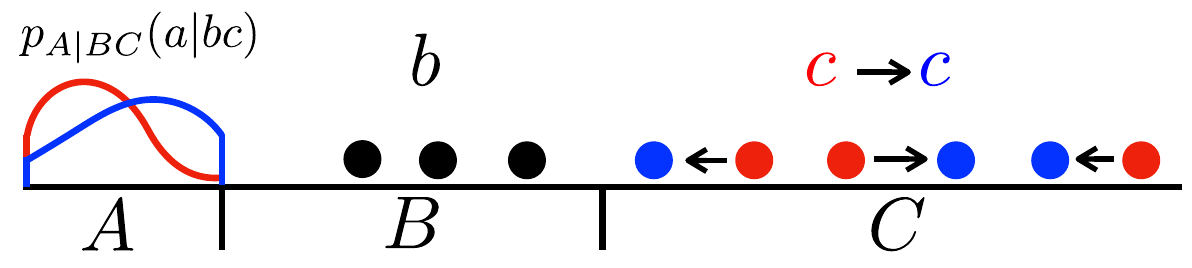}
\caption{Interpretation of SCMI in a system with a fixed number of particles. The colored curves on the left indicate distributions over configurations $a$ of $A$, conditioned on configurations $b$ of $B$ and $c$ of $C$, respectively. For example, if there is a single particle in $A$, these curves represent probability distributions over the position of that particle. For fixed $b$, if a particle number-preserving change in the configuration of $C$ (here from the red to the blue configuration) causes a change in the distribution over $a$, then there is SCMI between $A$ and $C$.}
\label{fig:SCMIdef}
\end{figure}

\subsection{Canonical ensembles}
In a canonical ensemble (which by definition has fixed particle number) with respect to a finite-range classical Hamiltonian, the SCMI vanishes beyond the interaction range. By contrast, the CMI is finite at long distances provided the temperature is finite. It is useful to discuss this example in some detail because the steady state of the SSEP process that we will study is an example of a canonical ensemble. We write a generic finite-range canonical ensemble with total particle number $N$ as
\begin{align}
    p(abc) \propto \delta_{\sum_j n_j,N} e^{-\beta [E_{AB}(a,b) + E_{BC}(b,c)]}, \label{eq:canonical}
\end{align}
where we have chosen the region $B$ to have width larger than the interaction range so that the Hamiltonian $E_{ABC}(abc)=E_{AB}(ab)+E_{BC}(bc)$. Since the total particle number is fixed the first contribution to the CMI in Eq.~\eqref{eq:chainrule} is just the conditional entropy $H(N_A|B)$, and this only vanishes if conditioning on the degrees of freedom in $B$ uniquely determines the number of particles in $A$. However, this will not occur at finite temperature; for a small subsystem $A$ we expect $H(N_A|B)$ to approach zero smoothly as $\beta \to \infty$. From Eq~\eqref{eq:chainrule} and $I(A:C|BN_A) \geq 0$ the CMI therefore approaches a temperature-dependent constant at large distances. 

The vanishing of the SCMI in such a canonical ensemble follows from the fact that
\begin{align}
    p_{A|BCN_A}(a|bcN_A) = \frac{e^{-\beta E(a,b)}}{\sum_{a'|N_A} e^{-\beta E(a',b)}}, \label{eq:canonical_conditional}
\end{align}
for $a$ containing $N_A$ particles and $bc$ containing $N-N_A$ particles, respectively. The sum in the denominator is over configurations $a'$ of $A$ containing $N_A$ particles. Because the right-hand side of Eq.~\eqref{eq:canonical_conditional} is independent of $c$, the conditional entropies $H(A|N_A B)=H(A|N_A BC)$, so the SCMI vanishes according to its definition in Eq.~\eqref{eq:SCMI}.

As discussed above, the fact that the SCMI is zero beyond the interaction range means that we can recover the distribution $p_{ABC}$ from information on the configuration $b$ and the total number of particles in $C$. This is one way of understanding why there must exist local number-conserving Monte Carlo moves that satisfy detailed balance with respect to the canonical ensemble (despite the long-range CMI). A well-known example is Kawasaki's model for the stochastic dynamics of Ising models \cite{kawasaki1966diffusion}.

In this section we have introduced the SCMI, connected it to the notion of a recovery operation in classical systems (see Appendix~\ref{app:recovery} for the quantum recovery theorem), and described its behavior in canonical ensembles of systems with fixed particle number. We note that the SCMI is also investigated in parallel upcoming work \cite{kim2026diagnostics}. In the next section we introduce our MC method. 

\section{Conditional Monte Carlo of stochastic trajectories}\label{sec:CMC}

In this section we introduce a method for efficiently calculating properties of conditional probability distribution generated by stochastic processes. We first describe the MC method quite generally. We then discuss the connection between the mixing times of these methods and the Markov length. This will motivate our application of the worm algorithm, which involves nonlocal updates, to study conditional distributions arising from the SSEP and ASEP. 

\subsection{General scheme}

Before discussing our approach for sampling from nonequilibrium states we discuss a related equilibrium problem. Consider a lattice gas 
\begin{align}
    p(n) \propto e^{\sum_{jk} K_{jk} n_j n_k}, \label{eq:latticegas}
\end{align}
where $n=\{n_j=0,1\}$, $j$ and $k$ are site labels, and $K_{jk}$ describes interactions between sites. Setting issues of ergodicity aside, we can sample from this distribution using detailed balance-satisfying MC updates in which the densities $n_j$ of individual sites are flipped between $0$ and $1$. Let us define a set of transition probabilities $u_j(n \to n')$ for updating $n$ to $n'$, which differs from $n$ only at $j$, i.e. $n_j \neq n'_j$ and $n_k = n'_k$ for $k \neq j$. The detailed balance condition is
\begin{align}
    p(n)u_j(n\to n') = p(n')u_j(n'\to n). \label{eq:DB}
\end{align}
By definition, detailed balance is satisfied at the level of each individual move, here indexed by the corresponding sites $j$. 

Given a set of detailed balance-satisfying updates, how can we sample from conditional distributions? Suppose that we fix the site $k$ to be occupied $n_k=1$, and aim to sample from the conditional distribution $p(n|n_k=1)$. An easy way to do this is simply to \emph{omit} the update $u_k$ above from our allowed set of MC updates. This works because the remaining set of updates, which have the original probabilities $u_j(n \to n')$, satisfy
\begin{align}
    p(n|n_k=1)u_j(n\to n') = p(n'|n_k=1)u_j(n'\to n). \label{eq:conditionalMCeqm}
\end{align}
for all $j \neq k$. If the initial configuration has $n_k=1$ then, provided the set of updates $u_{j \neq k}$ is ergodic in the set of configurations $n$ with $n_k=1$, a MC algorithm involving these updates will sample from $p(n|n_k=1)$. One way of understanding this method is that, once we fix $n_k=1$ in Eq.~\eqref{eq:latticegas}, the effect on all other sites $j$ is the same as introducing local potentials of strength $K_{jk}$, i.e. we just find another problem in equilibrium statistical mechanics. 

The overall point is that we can sample from conditional distributions simply by omitting elements of a set of detailed balance-satisfying updates. Our method for studying conditional distributions arising from nonequilibrium processes extends this idea to distributions over spacetime trajectories.

In the following our label $n$ for a configuration of the system (at a fixed time) is in principle completely general, but in the context of exclusion processes it will be $n=\{n_j=0,1\}$ as above. It will also be useful to include a superscript $n^{t'}$ to indicate the time step $t'$ (for simplicity we work in discrete time, but this is not essential), and we reserve the symbol $t$ to indicate the time at which we probe the distribution, so $t'=0,1,\ldots,t$ (note that in our discussion of exclusion processes below we will use a non-integer time step). Where we omit the time subscript we refer to time $t$, i.e. $n^t=n$. The state of site $j$ at time $t$ is $n^t_j = n_j$. 

The evolution of the system (in real time, not MC time) is described by the iterated action of a transition matrix $T$, with $T(n \to n')$ the probability for a transition from configuration $n$ to $n'$. If the system starts in configuration $n^0$ with probability $p^0(n^0)$, the probability distribution $p(n^t) \equiv p^t(n^t)$ over $n^t$ at time $t$ can be expressed as a sum over paths,
\begin{align}
    p^t(n^t) &= \sum_{\bm{m} \atop m^t = n^t}  P(\bm{m}) \label{eq:bigTsum}\\
    P(\bm{n}) &= p^0(n^0)\prod_{t'=0}^{t-1}T(n^{t'} \to n^{t'+1}).\notag
\end{align}
Here we have introduced the probability $P(\bm{n})$ for a full trajectory $\bm{n} = \{n^{t'}_j\}$ where $t'$ runs from $0$ to $t$ and $j$ runs over all degrees of freedom (i.e. sites in an exclusion process). 

Because each term in Eq.~\eqref{eq:bigTsum} is non-negative, we can view the sum there as a partition function for a statistical mechanics model defined in spacetime. For example, for the SSEP in $d$ spatial dimensions, we have a sum over all possible trajectories $\bm{n}$ of the particles in $(d+1)$-dimensional spacetime. The condition $m^t=n^t$ in Eq.~\eqref{eq:bigTsum} is then interpreted as a fixed boundary condition on this $(d+1)$-dimensional model. When the initial configuration $n^0$ is fixed, such that $p^0(m^0)$ vanishes for $m^0 \neq n^0$, this too is interpreted as a fixed boundary condition. 

Our numerical approach for calculating conditional correlations is based on sampling trajectories $\bm{n}$ according to their statistical weights $P(\bm{n})$. It is useful to start from an unconstrained partition function $\sum_{\bm{n}}P(\bm{n})$. A MC scheme consists of a set of updates $U_{\nu}$, here indexed by $\nu$, specify probabilities for transitions between different \emph{trajectories} $\bm{n}$ and $\bm{n'}$. Under move $U_{\nu}$, the probability for the transition $\bm{n} \to \bm{n'}$ is denoted $U_{\nu}(\bm{n}\to\bm{n'})$. These updates satisfy detailed balance with respect to the partition function over trajectories if
\begin{align}
    P(\bm{n})U_{\nu}(\bm{n}\to \bm{n'}) = P(\bm{n'})U_{\nu}(\bm{n'}\to \bm{n}). \label{eq:TDB}
\end{align}
This trajectory detailed balance (TDB) condition will be useful for calculating conditional correlations in the time-evolved probability distribution. It is important to note that we \emph{do not} require the updates defining the real-time transition matrices $T(\bm{n} \to \bm{n'})$ to satisfy detailed balance with respect to any probability distribution. We only require detailed balance for updates in MC time. 

At this stage it is useful to again focus on a tripartite system $ABC$, such that $n^{t'} = a^{t'} b^{t'} c^{t'}$ with e.g. $a^{t'}$ the configuration of subsystem $A$ at time $t'$, and $a^t=a$. Our aim is to calculate properties of conditional distributions such as
\begin{align}
    p_{AC|B}(a c|b) = \frac{p_{ABC}(a b c)}{p_B(b)},
\end{align}
where $p = p^t = p_{ABC}$. As a concrete example, the conditional entropy of $A$ given $B$, denoted $H(A|B)$, is
\begin{align}
    H(A|B) = -\sum_{ab} p_B(b) p_{A|B}(a|b) \log_2 p_{A|B}(a|b), \label{eq:conditionalentropy}
\end{align}
where for brevity we omitted time subscripts. We are generally interested in the cases where $B$ and $C$ are large while $A$ is small, consisting of a number of sites that does not grow with system size. For small subsystems $A$ the conditional entropy $H(A|B)$ can be calculated by (i) sampling a configuration $b$ of $B$ and (ii) sampling from the conditional distribution $p_{A|B}(a|b)$ to estimate the  probabilities $p_{A|B}(a|b)$ for all $a$. From these estimates we can directly compute the sum over $a$ for each sampled value of $b$ in Eq.~\eqref{eq:conditionalentropy}.

The first of these steps, where we sample a configuration $b$ with probability $p_B(b)$, can be achieved using a standard MC simulation. One possibility is to directly simulate the stochastic process itself up to time $t$, and then read out the state of $B$. One can also run an unconstrained MC simulation of the classical statistical mechanics model defined by the partition function $\sum_{\bm{n}} P(\bm{n})$, allow this simulation to thermalize, and then read out the state of $B$. By construction, the frequency with which we observe $b$ is given by $p_B(b)$.

The second step, which involves sampling $p_{A|B}(a|b)$ for a particular $b$, requires more care. Running an unconstrained MC simulation and post-selecting for configuration $b$ in $B$ is not practical. This is because the probability to observe a particular $b$ is, in general, exponentially small in the number of degrees of freedom in region $B$, and we are interested in cases where $B$ is large. To circumvent this issue, we use a conditional MC algorithm to sample from $p_{A|B}(a|b)$ without post-selection.  

Our starting point is the representation of the probability distribution $p^t(n^t)=p_{ABC}(abc)$ of the state $n^t=abc$ at time $t$ as a sum over spacetime histories in Eq.~\eqref{eq:bigTsum}. Having sampled a configuration $b^t$ at the final time $t$ we perform MC updates of trajectories \emph{without changing $b^t$}. To do this we can start from any set of updates $U_{\nu}$ that satisfies the TDB condition in Eq.~\eqref{eq:TDB}, and then exclude any updates in this set that could change $b^t$. We still allow for updates that change $b^{t'}$ with $0 \leq t' < t$, as well as $a^{t'}$ and $c^{t'}$ for all $t' \geq 0$. 

This works for exactly the same reason as the equilibrium method discussed below Eq.~\eqref{eq:conditionalMCeqm}. The only difference is that, if the distribution at time $t$ is known explicitly, then it is possible to define detailed balance satisfying updates with respect to that distribution. Omitting certain updates there defines a conditional MC over configurations. In nonequilibrium settings we do not know the distribution over configurations explicitly, but we often do know the stochastic process, and therefore the distribution over trajectories. Omitting updates of trajectories then defines an analogous conditional MC over these trajectories, which implicitly defines a conditional MC over final-time configurations.  

\begin{figure}
\includegraphics[width=0.8\linewidth]{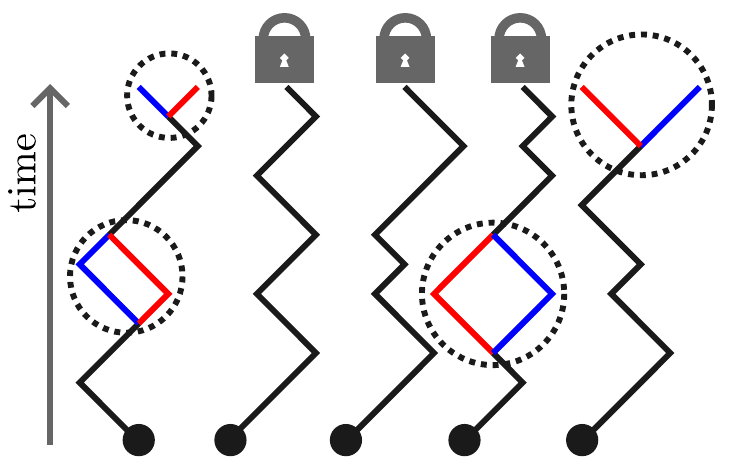}
\caption{Illustration of local updates of a trajectories in a one-dimensional exclusion process. In exclusion processes particle hop to neighboring unoccupied sites, and the worldlines of particles are here shown as solid black lines. The spacetime locations of trajectory updates are indicated by dotted circles, and the trajectory before (after) each local update is shown blue (red). These updates should be understood as satisfying detailed balance with respect to the statistical weights in Eq.~\eqref{eq:bigTsum}; see Eq.~\eqref{eq:TDB}. The final positions of the three particles in the center are in the $B$ region, and these are not updated when sampling from $p_{AC|B}$. However, trajectories of these particles before the final time can be updated.}
\label{fig:localupdate}
\end{figure}

As an example, in Fig.~\ref{fig:localupdate} we illustrate local updates of the trajectory for a one-dimensional exclusion process. There we show updates of the spacetime configuration relevant to MC sampling of configurations of $A$ and $C$ from the distribution $p_{AC|B}$. The locations of particles in $B$ are fixed at the final time $t$, but the rest of the trajectory can be modified.

\subsection{Mixing times}\label{sec:mixingtime}

Conditioning on the configuration of a large subregion $B$ can drastically reduce the number of allowed MC updates. For this reason it is natural to be concerned about the mixing times $t_{\text{mix}}$ of MC algorithms for sampling from $p_{AC|B}$. Here we first discuss some general relations between the mixing times of conditional MC methods and the CMI of the distribution $p_{ABC}$. Following this we discuss ergodicity breaking in local conditional MC schemes for exclusion processes in one spatial dimension.

A set of spacetime-local TDB-satisfying updates defines a local stochastic process over trajectories. To understand the mixing times $t_{\text{mix}}$ of such processes we can leverage existing results on Markov chains in geometrically local systems. In particular, Ref.~\cite{masaoka2025rigorous} proved that if the steady state (in our case of the spacetime configurations) has a correlation length $\ell$, then the mixing time scales as $t_{\text{mix}} \sim \ell^z$ for large $\ell$, where the exponent $z \geq 2$. 

We are interested in the growth of the Markov length as a function of time $t$ under geometrically local stochastic dynamics. In this setting, if the initial configuration of the system is uncorrelated, correlations in the unconstrained ensemble of trajectories cannot extend beyond the `lightcone', so $\ell$ is finite. On the other hand, correlations in the distribution $p_{AC|B}(ac|b)$ decay (on average) over the \emph{Markov length} $\xi_M$. For the ensemble of trajectories with $b_t=b$, the appropriate length scale is $\ell=\xi_M$. This implies that the mixing time of a MC algorithm based on local TDB-satisfying updates diverges at least as $t_{\text{mix}} \sim \xi_M^2$.

The bound in Ref.~\cite{masaoka2025rigorous} strictly applies only to systems whose trajectories are not subject to hard constraints, so that the configuration space has a tensor product structure over the individual local degrees of freedom (when applying these ideas to TDB-satisfying processes, these degrees of freedom are associated with points in spacetime). At the level of trajectories, however, a stochastic process with a conservation law is associated with an ensemble of spacetime configurations that does have a hard constraint. For this reason, the results of Ref.~\cite{masaoka2025rigorous} cannot be directly applied to the exclusion processes. This said, we expect that introducing such constraints will only lengthen the mixing time, and hence that $t_{\text{mix}}$ will be parametrically larger than $\xi_M^2$.

\begin{figure}
    \centering
    \includegraphics[width=0.7\linewidth]{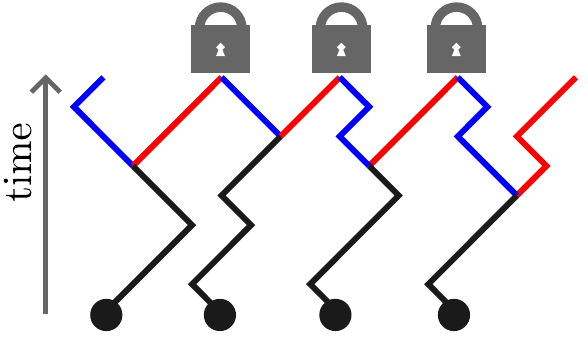}
    \caption{Process by which a particle is transported from $A$ to $C$ (left to right) when the configuration $b_t$ in $B$ (center, indicated by padlocks) at time $t$ is fixed. Particles at the initial time are shown as black circles, and their worldlines before the update are the concatenated black and blue lines. The worldlines after the update are the concatenated black and red lines. In order to transport a particle from $A$ to $C$ all of the worldlines in between must shift as shown. Such a change in the worldline configuration is not necessarily possible when the conditional MC only involves spacetime local changes in worldlines.}
    \label{fig:conga}
\end{figure}

As an example with a much larger mixing time, consider calculating conditional correlations in the SSEP in one dimension. First, as usual, we imagine running an unconditioned MC of $p_{ABC}$ and sampling a configuration $b$ of $B$. Now, fixing the configuration to $b$, we run our conditional MC of $p_{AC|B}$. If there is, for example, one particle in $A$ at $t$, the mixing time $t_{\text{mix}}$ of the MC algorithm is lower bounded by the expected number of steps that it takes the particle to escape from $A$ into $C$.

The problem is that, since the configuration $b_t$ of particles in $B$ is fixed at the final time, a particle in $A$ can easily find itself trapped. Any update of the trajectory that would remove a particle from $A$ has to be extremely nonlocal: an example of a move that removes a particle from $A$ without changing $b_t$ is illustrated in Fig.~\ref{fig:conga}. Under spacetime local updates there is no guarantee that the worldlines can be rearranged as shown in Fig.~\ref{fig:conga}. If the particle in $A$ cannot escape, the conditional MC algorithm is not ergodic, i.e. $t_{\text{mix}}=\infty$.

The discussion in this subsection has highlighted the fact that calculations of the Markov length can be extremely costly when using local TDB-satisfying updates. In the next section we show how the (nonlocal) worm algorithm can be leveraged in the context of the SSEP and, through comparisons with matrix product state simulations in one spatial dimension, we will provide numerical evidence for ergodicity.

\subsection{Models and worm algorithm}\label{sec:models}

Here we define the discrete-time SSEP and ASEP and then explain how the worm algorithm is used to sample trajectories. In spatial dimension $d=1$ we consider $N$ particles on lattices of $L$ sites $j$, which can be indexed by their positions $x=1,\ldots,L$. In $d=2$ we consider square lattices with sites $j=(x,y)$ with each of $x,y=1,\ldots,L$. In both cases we use periodic boundary conditions and work at half filling, $N = \frac{1}{2}L^d$. Particles are hard-core: no site can host more than one particle. The state of the system is a distribution $p(n)$ over the $\binom{L^d}{N}$ possible particle configurations $n$ where, e.g. in $d=2$, $n=\{n_{(x,y)}\}$ is the set of local occupations $n_{(x,y)}=0,1$. As the initial state in $d=1$ we have particles on even sites, i.e. $n_x=1$ for $x$ even and $n_x=0$ for $x$ odd. In $d=2$ the particles are initially arranged on `even sites' of a checkerboard: $n_{(x,y)}=1$ iff $(x+y) \text{ mod } 2 = 0$. The average hopping rate is denoted $h$, and our results are presented in terms of a time coordinate $t=h\tau$, with $\tau$ an integer.

\begin{figure}
    \centering
    \includegraphics[width=\linewidth]{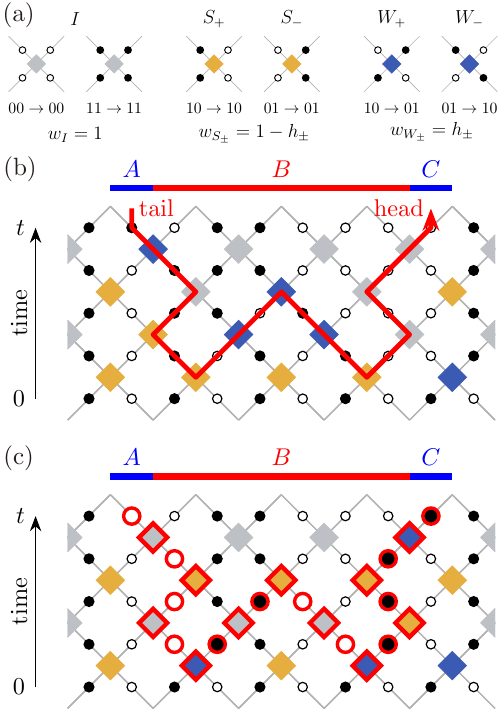}
    \caption{Worm update of a trajectory of 1d exclusion process. (a) Vertex classes $\alpha = I,S_{\pm},W$ (grey, yellow, and blue, respectively), with time running vertically. Filled and open circles indicate sites with and without particles, respectively. The probabilities for the various vertices, conditional on the initial state of the two sites, are indicated by $w_{\alpha}$. (b) Drawing a worm (solid red line) through a spacetime configuration of particles. The worm begins and ends at the final time $t = \frac{1}{2}(h_+ + h_-)\tau$ in either $A$ or $C$; here $\tau$ is the number of integer time steps, each consisting of one vertex per bond. The worm update involves changing all filled sites along the worm into empty ones, and vice versa. (c) Trajectory after performing the update described by the worm shown in (b).}
    \label{fig:worm}
\end{figure}

Explicitly, in $d=1$ we divide time steps into halves, so that after $\tau$ steps the system has evolved through $2\tau$ half-steps indexed by $\tau'=0,\frac{1}{2},1,\frac{3}{2},\ldots,\tau$. For $\tau'$ integer we evolve even pairs of sites, $(2k-1,2k)$ with $k$ integer. If both $x=2k-1$ and $2k$ are occupied or empty there is no update. If $2k-1$ ($2k$) is occupied and $2k$ ($2k-1$) is empty, the particle hops to $2k$ ($2k-1$) with probability $h_+$ ($h_-$) or otherwise stays still. These moves are illustrated in Fig.~\ref{fig:worm}. For $\tau'$ half integer we instead evolve odd pairs of sites $(2k,2k+1)$, and the updates are otherwise the same. The hopping rates $h_{\pm}$, with $h=h_{\pm}$ in the SSEP and $h_+ \neq h_-$ in the ASEP.

Similarly, in $d=2$ we divide steps into quarters, so that after $\tau$ steps the system has evolved through $4\tau$ quarter-steps indexed by $\tau'=0,\frac{1}{4},\frac{1}{2},\frac{3}{4},1,\ldots,\tau$. 
In the first quarter, particles on even sites $(x+y) \text{ mod } 2 = 0$ hop `north' $(x,y) \to (x,y+1)$, in the second quarter they hop south, in the third east, and in the fourth west $(x,y) \to (x-1,y)$. Particles on odd sites $(x+y) \text{ mod } 2 = 1$ hop in the opposite direction, e.g. in the third quarter they hop west. In the SSEP the hopping rates $h$ are the same in all directions. The ASEP can be defined by introducing a bias to hop east rather than west, although in $d=2$ we will only study SSEP numerically. 

Spacetime trajectories of exclusion processes are sets of worldlines as shown in Fig.~\ref{fig:localupdate}, and we need an efficient MC algorithm for sampling from the ensemble of trajectories. However, in discussing Fig.~\ref{fig:conga}, we have seen that in $d=1$ fixing the configuration $b^t$ of $B$ can break the ergodicity of Markov chains defined by spacetime-local updates.

The worm algorithm overcomes this issue by allowing for nonlocal updates. In particular, it can realize updates of the form shown in Fig.~\ref{fig:conga}. It also satisfies the TDB condition. Here we explain the algorithm in the one-dimensional case. In Sec.~\ref{sec:1dnumerics} we will provide empirical evidence that it is ergodic by comparing MC calculations of the CMI with calculations based on matrix product states (MPS). We then describe the generalization to two-dimensional processes.

It is convenient to view a spacetime trajectory as a collection of vertices, with each vertex corresponding to a particle number-conserving update of a pair of neighboring sites. Accordingly, vertices can be classified into three classes~[Fig.~\ref{fig:worm}(a)]: identity vertices~($I$), where both sites are empty or occupied; straight vertices~($S_\pm$), where a single particle does not hop and $\pm$ respective denotes the hopping direction; and swap vertices~($W_\pm$), where a particle hops. The spacetime weight $w_\alpha$ of a vertex of class $\alpha$ is given by the corresponding transition probability, e.g. $w_I=1$, $w_{S_\pm}=1-h_\pm$, and $w_{W_\pm}=h_\pm$ in $d=1$. Hence the weight of a full trajectory in Eq.~\eqref{eq:bigTsum} becomes the product of all weights of its vertices. A set of vertices combined with the fixed initial condition specifies a trajectory, which is a configuration of spacetime-local densities; these densities are indicated by the filled and empty circles in Fig.~\ref{fig:worm}(b). 

The worm algorithm involves drawing paths (`worms') through spacetime that connect spacetime-local densities; in $d=1$ an example of a worm is illustrated as the solid red line in Fig.~\ref{fig:worm}(b). A worm update involves identifying a worm and then flipping the occupations of all sites along the worm, i.e. all occupied spacetime sites become unoccupied ones, and vica versa. Valid worms are those for which this update respects particle number conservation. As an example, the trajectory in Fig.~\ref{fig:worm}(c) is generated from the one in Fig.~\ref{fig:worm}(b) by such an update. In the following the two ends of the worm are referred to as its head and tail.

In practice, when sampling a conditional distribution such as $p_{AC|B}(ac|b)$ for fixed $b$, we place the tail of the worm at a random site in $A$ or $C$ at the final time, i.e. it does not start in the region on which we condition (here $B$). Flipping the density only at the location of the tail would create a `defect': the resulting trajectory would not be allowed in a particle number-conserving process. We are then forced to grow the worm through an adjacent vertex in order to locally restore particle number-conservation. 

Through this process the head moves through the spacetime one vertex at a time. When the worm enters a vertex in class $\alpha$ through a leg $l$, exactly three of the four legs of $\alpha$ can be flipped to restore particle-number conservation. Flipping an appropriate `exit leg' $i'$ produces a valid vertex $\alpha'$, and the head moves to the neighboring vertex that shares the leg $i'$. For any vertex and entrance leg, the three possible exit legs correspond to different classes $\alpha'$ of the repaired vertex. The motion of the worm is a sequence of changes in vertex class. The worm's journey ends when it resurfaces, i.e. when its head reaches an unconditioned site at the final time (here $A$ or $C$); see Fig.~\ref{fig:worm}(b). 

Worms are sampled such that the corresponding updates satisfy the TDB condition. Since the path of a worm corresponds to changes in vertices, we work with vertex-vertex transition probabilities $U_{\nu}(\alpha\to\alpha')$, where $\nu$ indexes spacetime locations of vertices. These transition probabilities are in one-to-one correspondence with those expressed in terms of spacetime-local densities in Eq.~\eqref{eq:TDB}. Omitting the subscript $\nu$, it is convenient to write $U(\alpha \to \alpha') = v_{\alpha \alpha'}/w_{\alpha}$. Choosing $v_{\alpha\alpha'}=v_{\alpha'\alpha}$ and imposing $\sum_{\alpha'} v_{\alpha\alpha'}=w_\alpha$ makes $U(\alpha\to\alpha')$ a valid probability. As an example, for the SSEP with $w_{S_{\pm}}=w_S$, a convenient choice of the matrix elements $v_{\alpha \alpha'}$ is
\begin{equation}
  v=\begin{pmatrix}
    1-w_S-w_W+2\kappa & w_S-\kappa & w_W-\kappa\\
    w_S-\kappa & 0 & \kappa\\
    w_W-\kappa & \kappa & 0
  \end{pmatrix},  \label{eq:amatrix}
\end{equation}
where rows and columns are ordered $\alpha = I,S,W$. Here we have introduced another parameter $\kappa$ satisfying $\max\big(0,(w_S+w_W-1)/2\big)\leq\kappa\leq\min(w_S,w_W)$. The choice of $\kappa$ does not change the sampled distribution, and in practice we use $\kappa = 0.1\min(w_S,w_W)$. The transition rates specified by Eq.~\eqref{eq:amatrix} are appropriate for vertices whose legs are unconstrained, while legs at the initial time and conditioned legs at the final time (in $B$) cannot be flipped. Vertex updates with probabilities given by Eq.~\eqref{eq:amatrix} are therefore resampled until one consistent with the boundary conditions is identified. 

As mentioned above, certain updates correspond to the nonlocal move indicated in Fig.~\ref{fig:conga}; this is the example shown in Figs.~\ref{fig:worm}(b) and (c). Starting a worm from $A$, the head travels through the interior of the trajectory, updates the worldlines of all the particles that end in $B$, and stops in $C$. The overall effect is to transport a particle at the final time from $A$ to $C$ without changing $b^t$. 

\section{CMI in exclusion processes}\label{sec:SEP}

We now study conditional correlations in one- and two-dimensional exclusion processes using our conditional MC method. First, in Sec.~\ref{sec:1dnumerics} we numerically study the scaling of the Markov length with time in the one-dimensional SSEP and ASEP. There we also benchmark the MC results against MPS calculations. Turning to two-dimensional systems in Sec.~\ref{sec:2dnumerics} we calculate the conditional (or R\'{e}nyi-$1$) stiffness introduced in Ref.~\cite{hauser2026strong} and find a transition in this quantity at a finite critical time. We then numerically calculate the NCMI and SCMI, showing power-law decay of the SCMI at late times. In Sec.~\ref{sec:effectivetheory} we describe a simple theory for conditional correlations and use this to determine the behavior of the NCMI and SCMI in the late-time phase; details of these calculations are deferred to Appendix~\ref{app:analyticCMI}. In Sec.~\ref{sec:fieldtheory2} we state the predictions and compare them with numerical calculations in the SSEP. Finally in Sec.~\ref{sec:earlytime} we characterize the early-time phase, where the NCMI and SCMI decay exponentially with the width of $B$.

\begin{figure}[!t]
\includegraphics[width=\linewidth]{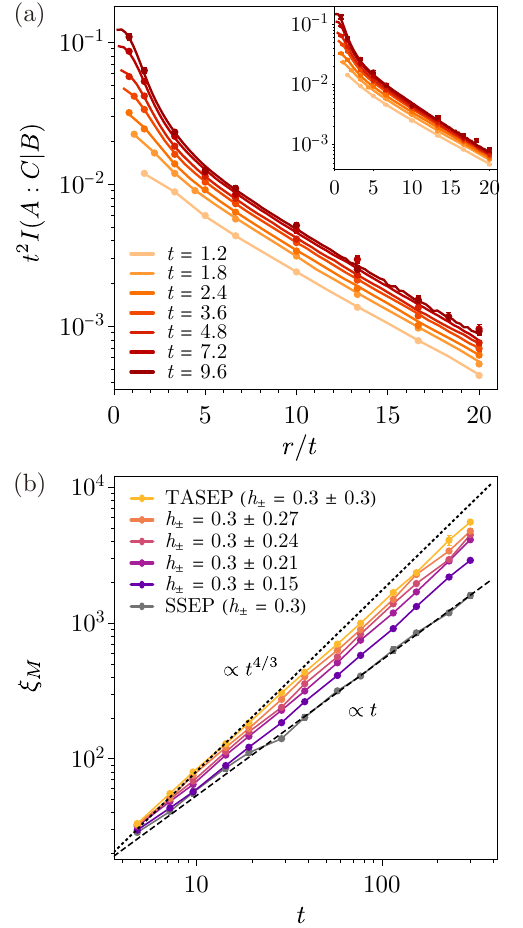}
\caption{(a) Conditional mutual information of ASEP in one dimension, with $h_{\pm} = 0.3 \pm 0.15$. Inset: analogous result for the SSEP, i.e.\ with $h_{\pm}=0.3$. Here we compare results from MC (points) and iMPS (lines). The system size used in MC is $L=\max(256,r+4\tau)$ with $\tau$ the integer number of time steps. (b) Markov length $\xi_M$ as a function of time for $h=0.3$ and relative bias $(h_+-h_-)/(h_++h_-)\in\{0,0.5,0.7,0.8,0.9,1\}$, with a relative bias of unity the totally ASEP (TASEP). Dashed and dotted lines are guides proportional to $t$ and $t^{4/3}$. For the SSEP, $\xi_M\propto t$. With bias, $\xi_M$ crosses over to faster growth, consistent with $\xi_M\propto t^{4/3}$ at late times. The iMPS results use bond dimensions up to $256$ (and $384$ for TASEP).}
\label{fig:1d}
\end{figure}

\subsection{Growth of Markov length in 1D}\label{sec:1dnumerics}

In one dimension there is NCMI $I(N_A:C|B) \neq 0$ between $A$ and $C$ when, after conditioning on $B$, it is possible to transport charge from $A$ through $B$ to the large region $C$ as illustrated in Fig.~\ref{fig:conga}. At finite time $t$, the probability that charge transport from $A$ to $C$ is possible is expected to decay exponentially with distance $r$ due to the quasi-one-dimensional nature of the problem. Moreover, since nonzero NCMI requires processes that transport individual charges, while nonzero SCMI arises from correlations between the probabilities to move pairs of charges, we generally expect the NCMI to be much greater than the SCMI at large $r$: NCMI $\approx$ CMI $\sim e^{-r/\xi_M(t)}$ where the Markov length $\xi_M(t)$ increases with time.

In Fig.~\ref{fig:1d}(a) we numerically compute the CMI for the ASEP (main panel) and SSEP (inset) using iMPS \cite{lloyd2025diverging} (lines) as well as our MC method (points). In these calculations in one spatial dimension, $ABC$ is not the entire system: subregions $A$ and $C$ are individual sites separated by a region $B$ of length $r$ sites. We refer to Appendix \ref{app:mps} for additional details on our MPS simulations. 

We find quantitative agreement between these approaches, indicating that the worm algorithm ergodically samples the conditional distribution. Moreover, in both cases we find a clear exponential decay of the CMI with the width of the region $B$ which we denote by $r$. 

In Fig.~\ref{fig:1d}(b) we extract the Markov length as a function of time using iMPS simulations. For the SSEP the linear growth $\xi_M(t) \sim t$ is consistent with the result of Ref.~\cite{hauser2026strong}. For ASEP we find a faster growth with $t$, approaching $\xi_M(t) \sim t^{4/3}$ in the limit of the totally ASEP (TASEP). This difference between the SSEP and ASEP can be understood from a Gaussian theory as follows.

The evolution of the coarse-grained density $n(x,t)$ can be described by 
\begin{align}
    \partial_t n = \partial_x (D \partial_x n - \lambda n^2 + \xi + \ldots),
\end{align}
where $\lambda$ is the anisotropy, which is zero for the SSEP, $\xi(x,t)$ is white noise $\braket{\xi(x,t)\xi(x',t')}=\delta(x-x')\delta(t-t')$, and the ellipsis denotes higher-order corrections. For the SSEP and ASEP our approach will be to extract the equal-time structure factors $S_t(k)$, which are the Fourier transforms of the correlators $\braket{n(0,t)n(x,t)}$ with respect to the spatial coordinate $x$, and then to infer a relation between the Markov lengths in the two models. 

Since at any finite time $t$ two-point correlations in space must fall off beyond the lightcone, the structure factor $S_t(k)$ is analytic at small $k$: $S_t(k) = u(t) k^2+\ldots$. At large length and time scales, under a rescaling of spatial (temporal) coordinates by a factor $b$ ($b^z$) we then have
\begin{align}
    S_t(k) = S_{t/b^z}(bk). \label{eq:structurefactorrescaling}
\end{align}
The dynamic critical exponent $z=2$ for the SSEP ($\lambda=0$), where dynamics is diffusive, but for the ASEP ($\lambda \neq 0$) whose dynamics is in the Kardar-Parisi-Zhang universality class it is $z=3/2$. As we discuss in Appendix~\ref{app:structurefactor}, there is no $b$-dependent prefactor on the right-hand side of Eq.~\eqref{eq:structurefactorrescaling} in the ASEP or SSEP in $d=1$. Combining the scaling relation with analyticity at small $k$ we find
\begin{align}
    S_t(k) \sim t^{2/z}k^2, \label{eq:structurefactor}
\end{align}
which indicates that density correlations in the ASEP develop more quickly than in the SSEP. 

Although in the case of ASEP the true distribution of $n(x,t)$ is certainly not Gaussian, we do not expect this feature of the problem to modify the scaling of the Markov length with time. A Gaussian distribution $p_n$ of the density, with correlations in Eq.~\eqref{eq:structurefactor}, is
\begin{align}
    p(n) \propto e^{-\frac{1}{2}\int dx dy S^{-1}_t(x-y)n(x)n(y)}\label{eq:1dgaussian}
\end{align}
where $S^{-1}_t(x)$ is the Fourier transform of $S^{-1}_t(k)$. 

Rather than directly calculating the CMI it is convenient to study the Bhattacharyya coefficient $B(r)$ associated with moving a particle by a distance $r$ (in classical systems this is equivalent to the R\'{e}nyi-$1$ correlator \cite{weinstein2025efficient,liu2025diagnosing}). This is because the CMI of the Gaussian theory is not sensitive to the fact that particles are discrete, but this feature is essential for understanding the true CMI in one dimension \cite{hauser2026strong}. On the lattice the Bhattacharyya coefficient is defined as
\begin{align}
    B(r) = \sum_{n} p(n) \sqrt{\frac{p(n')}{p(n)}},
\end{align}
where $n'$ is the configuration obtained from $n$ by moving a particle from a site $x$ to $x+r$. If $n_x=0$ or $n_{x+r}=1$ we define $p(n')=0$, so there is a nonzero contribution for $n_x=n'_{x+r}=1$, $n_{x+r}=n'_{x}=0$ only. It follows from an argument of Ref.~\cite{lessa2025strong} that the length scale of the decay of $B(r)$ lower bounds the Markov length $\xi_M$. 

In $d=1$ we can understand the behavior of $B(r)$ with reference to Fig.~\ref{fig:conga}: for a given $n$ sampled from $p(n)$, $p(n')$ will be nonzero only if it is possible to perform an update of the kind displayed there. At early times $B(r)$ decays rapidly with $r$ and the length scale of its decay increases with time $t$. In the Gaussian theory in $d=1$ we find 
\begin{align}
    B(r) \sim \exp(-c t^{-2/z}r),
\end{align}
for a constant $c$. For $z=2$ we recover the result of Ref.~\cite{hauser2026strong} for the SSEP that the Markov length grows at least as $\xi_M \sim t$. In the ASEP the Markov length instead grows at least as fast as $\xi_M \sim t^{4/3}$. 
These exponents are in good agreement with the numerical results in Fig.~\ref{fig:1d}.

The purpose of this section was to demonstrate our MC algorithm in a controlled setting where it is straightforward to test it against MPS methods. We have also provided evidence that, in the ASEP in one spatial dimension, the Markov length grows parametrically faster with time than in the SSEP.

\subsection{Transition in conditional correlations in 2D}\label{sec:2dnumerics}

Moving on to two dimensions, here we present numerical evidence for a finite-time transition in the SSEP using our MC method. First, to detect a transition, we study a system with periodic boundary conditions, and with the full initial and final configurations of the particles fixed. Our diagnostic will be fluctuations of the winding number of particles around the torus. The conditional stiffness (a.k.a. the R\'{e}nyi-1 stiffness \cite{hauser2026strong}), which we denote $\bar{\rho}_s$, is given by the variance of the winding number when configurations of the particles at the final time are sampled from the time-evolved probability distribution (we note that a quantity of this form has also been studied in the context of quantum error correction \cite{temkin2025charge}). Following this we numerically determine the behavior of the NCMI and SCMI in the early and late-time phases.

It is convenient to work with the probability distribution $p(\delta n)$ of changes in site-local charges $\delta n_{\mathbf x}=n_{\mathbf x}(t)-n_{\mathbf x}(0)$. This description is equivalent to $p(abc)=p_{ABC}(abc)$, but soon we will switch to a description of a probability distribution of coarse-grained density fluctuations $\delta n(\mathbf{x})$ which we will continue to denote $p(\delta n)$. Starting from the N\'eel state, we group the trajectories up to time $t$ by their time-integrated bond currents
\begin{equation}
  J_{\mathbf x,\mu}=N^+_{\mathbf x,\mu}-N^-_{\mathbf x,\mu}\in\mathbb Z,
  \label{eq:J}
\end{equation}
where $N^\pm_{\mathbf x,\mu}$ is the number of hops across the bond $(\mathbf x,\mathbf x+\hat\mu)$ in the $\pm\hat\mu$ direction between time $0$ and $t$, and $\mathbf J_{\mathbf x}=(J_{\mathbf x,x},J_{\mathbf x,y})$. Summing the weights of all trajectories with the same currents gives the probability distribution of current configurations $p_J(J)$, where $J = \{\mathbf J_{\mathbf x}\}$. Each $J$ determines the final charges through continuity
\begin{equation}
  \delta n_{\mathbf x}=-\nabla\!\cdot\!\mathbf J_{\mathbf x}=-\sum_{\mu=x,y}\big(J_{\mathbf x,\mu}-J_{\mathbf x-\hat\mu,\mu}\big),
  \label{eq:cons}
\end{equation}
so that the charge distribution $p(\delta n)$ is the sum over all currents with the prescribed divergence,
\begin{equation}
  p(\delta n)=\sum_J p_J(J)\,\delta_{\delta n,\,-\nabla\cdot\mathbf J}.
  \label{eq:PdnJ}
\end{equation}
The NCMI and SCMI characterize how the charge configuration in $A$ can fluctuate when the charge configuration of $B$ is fixed. The current configuration in $B$ can still fluctuate, but these fluctuations are subject to the constraint in Eq.~\eqref{eq:cons}. As we now discuss, the transition in conditional correlations is essentially a transition in properties of the currents in regions where the charges are fixed. 

\begin{figure}
\centering
\includegraphics[width=\linewidth]{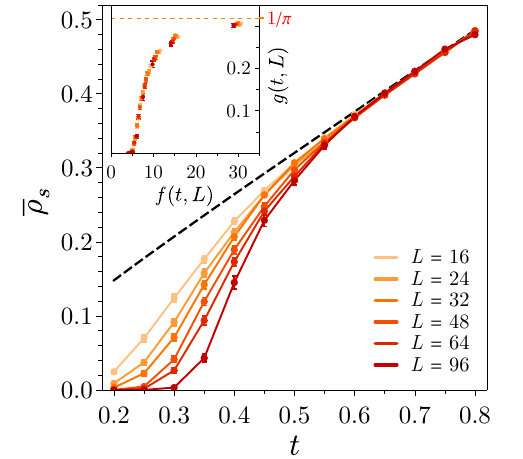}
\caption{Discontinuity in the conditional stiffness $\bar{\rho}_s$, computed using conditional MC at $L=16$--$96$. The black dashed curve shows the bare stiffness $\rho_s$ at $L=96$ obtained from unconditional forward dynamics, which is roughly the same for $L=16$--$96$.
Inset: Finite-size scaling collapse on the disordered side [see Eq.~\eqref{eq:finitesize}] with $f(t,L)\equiv-\ln L+b/\sqrt{t_c-t}$ and $g(t,L)\equiv \bar{\rho}_s/[1+1/(\ln L+c)]$ with $t_c \approx 0.57$, $b \approx 5.0$, $c \approx 6.07$. The red dashed line indicates the universal jump $1/\pi$. The hopping rate here and in subsequent figures on the SSEP is $h=0.05$.}
\label{fig:stiffness}
\end{figure}

Consider a cut through the $(2+1)$-dimensional spacetime that is normal to the spatial $\hat \mu$ direction and that wraps around the torus. The net current through this cut, averaged over cuts, is the integer-valued winding number $W_{\mu}(J) = \frac{1}{L} \sum_{\mathbf{x}}J_{\mathbf{x},\mu}$. The variance of this object over the full current ensemble defines the bare (or unconditional) stiffness
\begin{align}
  \rho_s&=\frac{1}{2}\sum_{\mu=x,y}\text{Var}_{J\sim p_J(J)}(W_\mu)\notag \\&=\frac{1}{2L^2}\sum_{\mathbf x,\mathbf y,\mu}{\rm Cov}\big(J_{\mathbf x,\mu},J_{\mathbf y,\mu}\big).
  \label{eq:rho_bare}
\end{align}
This is an unconditional average as the final charges are also summed over. For an exclusion process at a finite time $t$, currents whose past light cones are disjoint are independent so, for each $\mathbf{x}$, only a finite number of sites $\mathbf{y}$ contribute to the sum. Each of these contributions is a polynomial in the hopping probability $h$. Hence $\rho_s$ is analytic in $h$ and the integer number of time steps $\tau$, and in practice we find that $\rho_s \propto t = h\tau$ in the SSEP [Fig.~\ref{fig:stiffness}, black dashed line].

When the final charges are fixed, the corresponding conditional stiffness $\bar{\rho}_s$ is not necessarily analytic in $t$. The conditional stiffness is the variance in the winding number $W_{\mu}$ computed when the charges at the final time are fixed, and subsequently averaged over configurations of these charges:
\begin{equation}
  \bar\rho_s=\frac{1}{2}\sum_{\mu=x,y}\mathbb{E}_{\delta n}\!\Big[ \text{Var}\big(W_\mu\big|\delta n\big)\Big],
  \label{eq:rho_s}
\end{equation}
where the expectation $\mathbb{E}_{\delta n}$ is with respect to $p(\delta n)$. It is important to note that the continuity equation Eq.~\eqref{eq:cons} only fixes the currents up to closed loops, i.e. we can change $\mathbf{J}_{\mathbf{x}} \to \mathbf{J}_{\mathbf{x}} + \mathbf{j}_{\mathbf{x}}$ for any divergenceless $\mathbf{j}_{\mathbf{x}}$. The variance $\text{Var}\big(W_\mu\big|\delta n\big)$ is therefore a property of a model of closed loops. Moreover, the distribution of $\mathbf{j}$ can have long-range correlations: contributions to $\bar{\rho}_s$ are not limited by lightcones. Because of this, $\bar\rho_s$ can exhibit a nonanalyticity at finite time.

Using the worm algorithm, in Fig.~\ref{fig:stiffness} we provide evidence for a jump in the value of $\bar{\rho}_s$ at a finite ($L$-independent) time $t_c$. For $t > t_c$ we find that $\bar{\rho}_s$ approaches $\rho_s$, which increases linearly in time [Fig.~\ref{fig:stiffness}, black dashed line]. For $t<t_c$ we instead find that, on increasing $L$, $\bar{\rho}_s$ is monotonically decreasing. In Sec.~\ref{sec:effectivetheory} we identify $t_c$ with a transition in the proliferation of closed loops $\mathbf{j}$, and provide evidence that this is a modified BKT transition.

The observation of a BKT-like transition in the conditional stiffness of the SSEP was made previously in Ref.~\cite{hauser2026strong}. Our detection of a finite-time transition in $\bar{\rho}_s$ should be contrasted with the numerical results of Ref.~\cite{hauser2026strong}, however, since there the critical time was found to increase significantly with system size. The model used in that work was defined in continuous time, but is otherwise the same as the one that we study. Technically Ref.~\cite{hauser2026strong} also used a spacetime MC method, although this arose by mapping quantum open-system dynamics to imaginary-time evolution under a quantum Hamiltonian, and then using a stochastic series expansion. We expect that the qualitative differences in our results stem from convergence issues in the MC calculation in Ref.~\cite{hauser2026strong}. As we have discussed in Sec.~\ref{sec:mixingtime}, these issues typically become severe as the Markov length grows. 

\begin{figure*}[t]
\includegraphics[width=\textwidth]{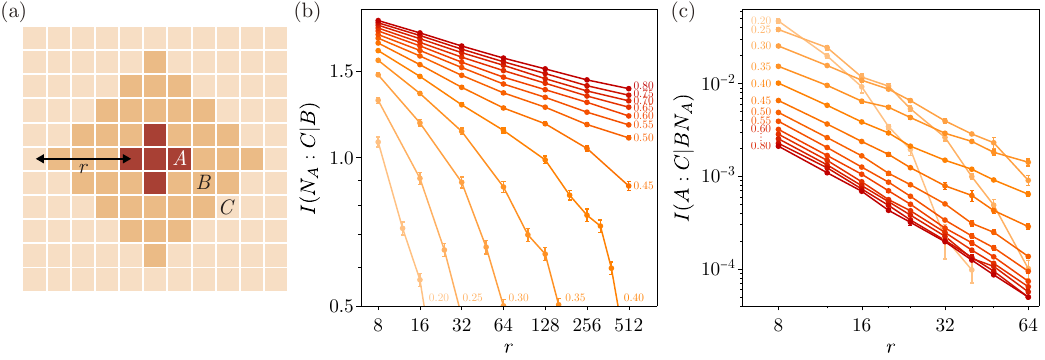}
\caption{Conditional correlations in the SSEP in $d=2$. (a) Geometry for calculations of NCMI and SCMI on the $L\times L$ square lattices with periodic boundary conditions. $A$ is the five-site plus shape (dark red), $B$ is the diamond $|x|+|y|<r$ around it (orange), and $C$ is the whole complement of $AB$ (gray).
(b) NCMI $I(N_A:C|B)$ and (c) SCMI $I(A:C|BN_A)$ in bits against $r$ on log-log scale at $t=0.20$--$0.80$ in steps of $0.05$ (light to dark, labeled by $t$), obtained by conditional MC. For $t<t_c=0.57$ both quantities decay exponentially beyond the BKT length scale $\xi_\text{BKT}$, while for $t>t_c$ the NCMI decays extremely slowly with $r$ [Eq.~\eqref{eq:HNAB}] and the SCMI decays as $r^{-2}$ [Eq.~\eqref{eq:SCMI_gaussian}].
}
\label{fig:cmi}
\end{figure*}

Before analyzing CMI in the early and late-time phases analytically, we present numerical results on the SSEP using our MC method. We work with the diamond geometry in Fig.~\ref{fig:cmi}(a) and compute the NCMI $I(N_A:C|B)$ and SCMI $I(A:C|B N_A)$, whose sum is the CMI $I(A:C|B)$, in Figs.~\ref{fig:cmi}(b) and (c), respectively.

At early times we find a rapid decay of both contributions to the CMI with increasing $r$. On the other hand, beyond the critical time $t_c$, our numerical results in Fig.~\ref{fig:cmi}(b) show an extremely slow decay of the NCMI, which appears to become ever slower as $t$ increases. On the other hand, in Fig.~\ref{fig:cmi}(c), we find that for $t>t_c$ the SCMI decays approximately as $\sim r^{-2}$, with a prefactor that decreases in time. Later we will provide evidence that the SCMI decays as $\sim 1/(tr^2)$ in the late-time phase.

These trends are consistent with an approach to a steady state that is uniform over all configurations with fixed total particle number. There, given $N_A$, every charge configuration in $A$ is equally likely regardless of the configuration outside, so the SCMI vanishes. The NCMI is, on the other hand, constant at large distances. 

\subsection{Effective theory in 2D}\label{sec:effectivetheory}

Here we describe a theory for conditional correlations in the SSEP that is appropriate for general times $t$ in two spatial dimensions. This theory is a model for the joint distribution of local charge fluctuations $\delta n_{\mathbf{x}}$ and currents $J_{\mathbf{x},\mu}$, and was previously studied in the contexts of strong-to-weak spontaneous symmetry breaking (SWSSB) and quantum error correction in Refs.~\cite{lessa2025strong,temkin2025charge}, respectively. Our applications of this theory will instead be to calculate the CMI and SCMI. The model differs microscopically from the SSEP that we study numerically, but we will nevertheless show that it captures long-distance aspects of the physics. After defining the model we first discuss its behavior in situations when all of the charge fluctuations $\delta n_{\mathbf{x}}$ are fixed and when they are all able to fluctuate. Our theory for conditional correlations, which is the subject of the next section, is essentially a combination of these two cases.

To set up the model we start from Eq.~\eqref{eq:PdnJ}, now allowing $\delta n_{\mathbf{x}}$ to take any integer value, and introduce phase variables $\phi_{\mathbf{x}}$ at each spatial site $\mathbf{x}$ via
\begin{align}
    p(\delta n) = \sum_J p_J(J) \int_0^{2\pi} \prod_{\mathbf{x}} \frac{d\phi_{\mathbf{x}}}{2\pi} e^{i\sum_{\mathbf{x}}\phi_{\mathbf{x}}(\delta n_{\mathbf{x}}+\nabla \cdot \mathbf{J}_{\mathbf{x}})},
\end{align}
Integration over the compact variables $\phi_{\mathbf{x}}\in [0,2\pi)$ imposes the continuity equation $\delta n_{\mathbf{x}}=-\nabla \cdot \mathbf{J}_{\mathbf{x}}$ for integer-valued currents and charge fluctuations. Next we assume that the probability for a current $J_{\mathbf{x},\mu}$ is $\sim e^{-J_{\mathbf{x},\mu}^2/2\alpha}$. 
Using Poisson resummation to re-express the sum over $J_{\mathbf{x},\mu}$ on each bond as a sum over a dual integer-valued variable $m_{\mathbf{x},\mu}$ then gives
\begin{align}
  p(\delta n)\propto & \int\!\mathcal \prod_{\mathbf{x}}d\phi_{\mathbf{x}} e^{i\sum_{\mathbf{x}} \phi_{\mathbf{x}}\delta n_{\mathbf{x}} }  \label{eq:villain}\\ &\times \sum_{m_{\mathbf{x},\mu}\in\mathbb{Z}}e^{-\frac{\alpha}{2}\sum_{\mathbf{x},\mu}(\phi_{\mathbf{x}+\hat{\mu}}-\phi_{\mathbf{x}}-2\pi m_{\mathbf{x},\mu})^2}.\notag
\end{align}
Equation~\eqref{eq:villain}, with integer $\delta n_{\mathbf{x}}$, is a modified Villain XY model with coupling $\alpha$. Each charge enters as a factor  $e^{i\phi_{\mathbf x}\delta n_{\mathbf x}}$. Its vortices, which are windings of $\phi_{\mathbf{x}}$ by integer multiples of $2\pi$ around closed paths in the lattice, exist because the currents are integers.

Let us now discuss the unconditional ensemble $\sum_{\delta n} p(\delta n)$. Summing over $\delta n_{\mathbf{x}}$ will generate a periodic potential for $\phi_{\mathbf{x}}$ which acts to confine vortices. Coarse graining beyond the scale of the vortices, we can neglect the fact that $\phi_{\mathbf{x}}$ is compact, although its stiffness must be renormalized as we discuss below; we denote this renormalized value $\tilde \alpha$ for now. A theory for a non-compact field $\phi(\mathbf{x})$ and real (not necessarily integer) $\delta n(\mathbf{x})$ with the appropriate form is
\begin{align}
    p(\delta n) \sim \int D \phi e^{-\int d^2 x \big[ \frac{1}{2}\tilde \alpha (\nabla \phi)^2 - i \phi \delta n + \frac{1}{2\chi}(\delta n)^2\big]}.\label{eq:gauss}
\end{align}
Since $\delta n(\mathbf{x})$ is not compact in this description we have also introduced a term $(2\chi)^{-1}\delta n^2_{\mathbf{x}}$ to control its fluctuations. We fix $\chi=1/4$ from here on so that for large $\tilde \alpha$ (which corresponds to late times) the variance of the charge in a subregion matches that in the steady-state of the SSEP at half filling.

By integrating out $\phi$ we arrive at an approximation to $p(\delta n)$ that can be used to estimate low-order correlations of density fluctuations. The result follows from Gaussian integration in Eq.~\eqref{eq:gauss},
\begin{align}
    p(\delta n) \sim \delta\big(\smallint \delta n\big) e^{-\frac{1}{2}\int d^2 x d^2 y S^{-1}(\mathbf{x},\mathbf{y})\delta n_{\mathbf{x}}\delta n_{\mathbf{y}}}, \label{eq:unconditional}
\end{align}
where the $\delta$-function imposing charge conservation came from the integral over the uniform ($\mathbf{k}=\mathbf{0}$) component of $\phi$. The equal-time structure factor
\begin{align}
    S^{-1}(\mathbf{x},\mathbf{y}) = \frac{1}{\tilde \alpha} G(\mathbf{x}-\mathbf{y}) + \frac{1}{\chi} \delta(\mathbf{x}-\mathbf{y}),
\end{align}
where $G(\mathbf{x})$ is the (free) Green's function for Laplace's equation, i.e. $G(\mathbf{x})=-\frac{1}{2\pi}\ln|\mathbf x|$ for $1 \ll |\mathbf x| \ll L$. In momentum space
\begin{equation}
  S^{-1}(\mathbf{k}) \simeq \frac{1}{\tilde \alpha k^2}+\frac{1}{\chi}.
  \label{eq:K}
\end{equation}
We want to fix the parameter $\tilde \alpha$ in this theory, which from Eq.~\eqref{eq:K} controls long-wavelength charge fluctuations, to a property of the SSEP that we can calculate numerically.
To do this observe that at small $k$ the first term in Eq.~\eqref{eq:K} dominates, and using the continuity equation $\braket{|\delta n(\mathbf{k})|^2} = \sum_{\mu\nu}k_\mu k_\nu\braket{J_\mu(\mathbf{k}) J_\nu(\mathbf{k})}$ we find that the parameter $\tilde \alpha$ is the unconditional stiffness $\rho_s = \tilde \alpha$.

The crossover length scale in this expression is $\xi_{D} = \sqrt{\rho_s/\chi}$ which we can associate with a diffusion length scale $\xi_{D} \sim \sqrt{t}$ via $\rho_s \propto t$. An important point is that the $\chi$ term forces the unconditional correlations to be short-ranged: $S(\textbf{x},\textbf{y})$ decays exponentially with $|\textbf{x}-\textbf{y}|$ beyond $\xi_D$ (in reality unconditional correlations vanish exactly beyond the lightcone, but this feature is not captured in our effective theory). 

Now consider fixing all $\delta n_{\mathbf{x}}$ in Eq.~\eqref{eq:villain}. We no longer have to worry about introducing $\chi$-dependent terms as in Eq.~\eqref{eq:gauss}: the densities only enter through the imaginary disorder $e^{i\phi_{\mathbf{x}}\delta n_{\mathbf{x}}}$. As discussed in Ref.~\cite{temkin2025charge}, on tuning $\alpha$, the resulting model can undergo a modified BKT transition. In our case, since $\alpha \sim \rho_s \propto t$, the critical $\alpha$ corresponds to a transition at a finite critical time $t_c$ \cite{hauser2026strong}. For $t<t_c$, the characteristic length scale of the theory (beyond which vortices are unbound) would then have the functional form 
\begin{align}
    \xi_{\text{BKT}} \simeq \xi_0 e^{b/\sqrt{t_c-t}}, \label{eq:divergence}
\end{align}
on approaching a standard BKT transition \cite{chaikin1995principles}, where $\xi_0$ and $b$ are nonuniversal constants. We point the reader to Refs.~\cite{temkin2025charge,hauser2026strong} for a discussion of modifications to Eq.~\eqref{eq:divergence}; for simplicity here we assume the form in Eq.~\eqref{eq:divergence} and find solid agreement with numerics in Sec.~\ref{sec:earlytime}. 

The transition also has a clear signature in the conditional stiffness: since vortices are unbound for $t<t_c$ winding number fluctuations are suppressed and $\bar{\rho}_s$ decreases to zero with increasing $L$ (see Sec.~\ref{sec:earlytime} for a more detailed discussion). For $t>t_c$, on the other hand, vortices are confined. At the transition $\bar{\rho}_s$ is expected to exhibit a discontinuous jump by the universal value $1/\pi$ \cite{hauser2026strong,temkin2025charge} (rather than $2/\pi$ as in a standard BKT transition \cite{chaikin1995principles}) and then to approach $\rho_s$ with increasing $t >t_c$. In Fig.~\ref{fig:stiffness} we show that this prediction agrees with the behavior of the SSEP in two dimensions. 

To further test this prediction we perform a finite-size scaling collapse of $\bar{\rho}_s(t,L)$, where here we make the dependence on the system linear extent $L$ explicit. Because the jump in the stiffness is $1/\pi$ rather than $2/\pi$, the standard finite-size scaling ansatz for a BKT transition \cite{sandvik1999stochastic} is modified to \cite{temkin2025charge}
\begin{align}
    \bar{\rho}_s(t,L) = \Big( 1 + \frac{1}{c + \ln L}\Big) \psi\Big( -\ln L + \frac{b}{\sqrt{t_c-t}}\Big),\label{eq:finitesize}
\end{align}
where $c$ is another nonuniversal constant and $\psi(\cdot)$ is a function. For a standard BKT transition the term $c + \ln L$ would instead be $c + 2\ln L$. Note that Eq.~\eqref{eq:finitesize} does not account for any other differences in the transition~\cite{hauser2026strong}. In the inset of Fig.~\ref{fig:stiffness} we find a clear collapse with a critical time $t_c \approx 0.57$. 

The unconditional stiffness of the SSEP at this time (which is also determined numerically) is $\rho_s \approx 0.36$. The value of this coarse-grained variable at the transition should be compared with the critical value of the stiffness determined from direct simulations of Eq.~\eqref{eq:villain} in Ref.~\cite{temkin2025charge}. There the critical $\alpha$ was found to be $\alpha_c \approx 0.37$ and in that theory of independently-distributed currents the stiffness can be computed directly. Remarkably, $\alpha_c \approx 0.37$ corresponds to $\rho_s \approx 0.36$, which matches our numerical result in the SSEP.  

In this section we have discussed a simple model for the transition in the two-dimensional SSEP. In particular, from calculations of the conditional stiffness $\bar{\rho}_s$, we have provided numerical evidence for a modified BKT transition, finding a distinct $1/\pi$ jump at a critical time $t_c$. Next we turn to behavior in the late-time phase $t>t_c$, where we will show that the theory in Eq.~\eqref{eq:gauss}, with renormalized stiffness $\tilde \alpha$ fixed to the numerically determined quantity $\rho_s$, accurately describes conditional correlations at long distances.  
 
\subsection{CMI in the late-time phase}\label{sec:fieldtheory2}

Here we outline our analytical results for the behavior of the NCMI and SCMI in our effective theory in the late-time phase, and then compare the predictions with numerical calculations in the SSEP. Calculating these quantities requires mixing the two situations discussed above since we condition on charges in subregions, rather than over the entire system. Analytical progress is possible because, for $t > t_c$, vortices are confined so we can approximate $\phi_{\mathbf{x}}$ as a non-compact variable through all of space. 

Let us start from Eq.~\eqref{eq:gauss} and imagine fixing the charge fluctuations in $B$. If we then integrate out $\phi$ for fixed $\delta n_B = \{\delta n_{\mathbf{x}}|\mathbf{x}\in B\}$ we find a Gaussian theory for the fluctuations $\delta n_A$ and $\delta n_C$ of the form 
\begin{align}
    p_{AC|B}&(\delta n_A,\delta n_C|\delta n_B) \notag \\&\sim \delta\big(\smallint \delta n\big) e^{-\frac{1}{2}\int d^2 x d^2 y S^{-1}_{|B}(\mathbf{x},\mathbf{y})\delta n_{\mathbf{x}}\delta n_{\mathbf{y}}}.\label{eq:gausssB}
\end{align}
Equation~\eqref{eq:gausssB} has almost the same form as in Eq.~\eqref{eq:unconditional}:
\begin{align}
    S^{-1}_{|B}(\mathbf{x},\mathbf{y}) = \frac{1}{\rho_s}G(\mathbf{x}-\mathbf{y}) + \frac{1}{\chi}\delta_{\mathbf{x} \in AC}\delta(\mathbf{x}-\mathbf{y}),
\end{align}
where we have omitted the $(\delta n_{\mathbf{x}})^2$ terms since they are constants. Note also that the spatial integrals run over all of $A$, $B$ and $C$.

For $B$ a disk of radius $r_{\ocircle}$ we can solve for the conditional expectation values and correlations of $\delta n_A$ and $\delta n_C$ by exploiting the circular symmetry of the problem. We defer details to Appendix~\ref{app:analyticCMI} and here outline the results. The basic idea is to express $\delta n_{\mathbf{x}}$ in a multipole expansion so that correlations are organized by angular momentum $\ell=0,1,\ldots$. It will be useful in the following to define the multipoles of $A$ as $Q_{A,\ell} = \sum_{\mathbf{x} \in A} |\mathbf{x}|^{\ell}e^{i \ell \theta_{\mathbf{x}}} \delta n_{\mathbf{x}}$; note that $N_A-N_A(0) = Q_{A,0}$.

To calculate the NCMI we use the fact that ${I(N_A:C|B)=H(N_A|B)}$ when $ABC$ is the full system and the total charge is fixed. Integrating out $C$ we then find a Gaussian distribution for $A$ that can be expressed in terms of the multipoles $Q_{A,\ell}$. The NCMI is simply the entropy of the Gaussian distribution of $N_A$ (conditioned on $B$). The result is 
\begin{align}
    I(N_A:C|B) = \log_2\sqrt{2\pi e} - \log_2\sqrt{\frac{\Lambda}{2\pi\bar\rho_s}+\frac{1}{\chi|A|}},
\label{eq:HNAB}
\end{align}
where at large $r_{\ocircle}/\xi_D$ the coordinate
\begin{align}
    \Lambda =\ln\frac{r_{\ocircle}}{a} + \frac{\bar{\rho}_s}{\rho_s} \frac{\xi_D}{r_{\ocircle}}+\ldots
    \label{eq:LambdaB}
\end{align}
The ellipsis indicates terms that are higher order in $\xi_D/r_{\ocircle}$, and $a$ is a microscopic length scale of order unity that we treat as a fitting parameter. The full expression for $\Lambda$ is important for understanding the approach to the steady state, but since here our focus is on behavior at finite times and for large $r$ we defer it to Appendix~\ref{app:analyticCMI}.

\begin{figure}[t]
\centering
\includegraphics[width=\columnwidth]{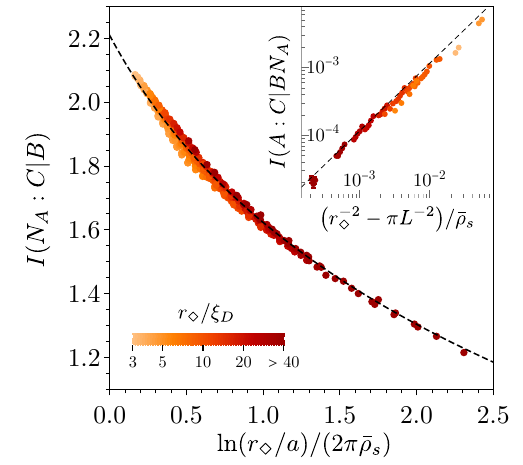}
\caption{Conditional correlations in the SSEP in the late-time phase, $t=0.6$--$2$, for an $L\times L$ torus with diamond buffer $B$. The parameter $r_{\Diamond} \approx 0.763r$ with $r$ defined in Fig.~\ref{fig:cmi}(a).
Main panel: NCMI $I(N_A\!:\!C|B)$ against $\ln(r_{\Diamond}/a)/(2\pi\bar\rho_s)$ for $L/r=2$--$8$ and $r\leq 512$. The dashed line is Eq.~\eqref{eq:HNAB} at large $r_{\Diamond}\gg\xi_{D}$, where $\Lambda \approx\ln(r_{\Diamond}/a)$, with the short-distance cutoff $a=1.88$ the only fitted parameter.
Inset: SCMI $I(A\!:\!C|BN_A)$ against $[(r_{\Diamond})^{-2}-\pi L^{-2}]/\bar\rho_s$ for $r\leq96$ and $L/r=2$--$4$. The colors of points indicate $r_{\Diamond}/\xi_{D}$ with $\xi_{D}=\sqrt{\rho_s/\chi}$. Since we are at half filling $\chi=1/4$, and in this geometry $|A|=5$. The conditional stiffness $\bar\rho_s = \bar\rho_s(t)$ is extracted numerically from Fig.~\ref{fig:stiffness}.}
\label{fig:cmi_gaussian}
\end{figure}

Figure~\ref{fig:cmi_gaussian} compares the prediction Eq.~\eqref{eq:HNAB} with the SSEP data in the diamond geometry illustrated in Fig.~\ref{fig:cmi}(a). To make this comparison we use a conformal transformation to relate the diamond and circular geometries \cite{jackson1999classical}; the only change in our analytical expressions is that $r_{\ocircle}$ is replaced by the conformal radius of a diamond $r_{\Diamond}$~(see Appendix~\ref{app:analyticCMI}), which is related to $r$ in Fig.~\ref{fig:cmi} by $r_{\Diamond} = [4\sqrt{2\pi}/\Gamma^2(1/4)] r\simeq0.763r$ when $r \gg 1$. We also treat the cutoff $a$, which enters the result in Eq.~\eqref{eq:HNAB} through Eq.~\eqref{eq:LambdaB}, as a single fitting parameter. When plotted against $\ln(r_{\Diamond}/a)/ (2\pi\bar\rho_s)$ we see that our results for the NCMI with various $r_{\Diamond}$ collapse onto Eq.~\eqref{eq:HNAB} at large $r_{\Diamond}/\xi_{D}$ [Fig.~\ref{fig:cmi_gaussian}, dashed line in main panel]. 

To determine the SCMI analytically it is again useful to focus on conditional distributions in $A$, so we write $I(A:C|BN_A)=H(A|BN_A)-H(A|BCN_A)$ and calculate the two terms separately. Expressing conditional distributions of $A$ in terms of the multipoles $Q_{A,\ell}$, and using the fact that in each of the two contributions to the SCMI we condition on $Q_{A,0}$, it is clear that only terms with $\ell \geq 1$ affect e.g. $H(A|BN_A)$. Moreover, we find that contributions with larger $\ell$ decay more rapidly with $r_{\ocircle}$, so the long-distance behavior of the SCMI is controlled by the dipole term $\ell=1$. The result, derived in Appendix~\ref{app:analyticCMI}, is
\begin{equation}
I(A:C|BN_A)\simeq\frac{1}{4\pi\bar\rho_s\ln2}\Big(\frac{1}{r_{\ocircle}^2}-\frac{1}{r_C^2}\Big),
\label{eq:SCMI_gaussian}
\end{equation}
where $r_C$ is the outer radius of region $C$; with $ABC$ the whole system $r_C=L/\sqrt{\pi}$ on the torus. The overall scale of the SCMI is set by the $B$- and $N_A$-conditioned variance of dipole moment of $A$, and we have approximated this by its unconditioned variance, which is unity in the Gaussian theory with $\chi=1/4$. 

Again, to compare with our numerical results in the diamond geometry we need only replace $r_{\ocircle}$ with $r_{\Diamond}$. In the inset of Fig.~\ref{fig:cmi_gaussian} we plot the SCMI against $(r_{\Diamond}^{-2}-\pi L^{-2})/ \bar\rho_s$ and find an excellent collapse for various $r_{\Diamond}$ and $t$ onto Eq.~\eqref{eq:SCMI_gaussian}. Strikingly, there are no free parameters in this comparison. As above the conditional stiffness, which enters the Gaussian theory, was determined numerically. 

Sending $L \to \infty$ in Eq.~\eqref{eq:SCMI_gaussian}, and using the fact that $r_{\Diamond} \propto r$ in Fig.~\ref{fig:cmi}(a), we see that in the late-time phase the SCMI decays as
\begin{align}
    I(A:C|BN_A) \propto \frac{1}{tr^2}.
\end{align}
The SCMI therefore approaches its steady-state value of zero on increasing $t$ with fixed $r$.

Note that the Gaussian results for the NCMI above required the conditional distribution of $N_A$ to be broad, i.e.\ $\Lambda/(2\pi\bar\rho_s)$ not too large. Since $\Lambda\approx\ln(r/a)$ grows without bound and pins $N_A$ to a single charge sector for almost every configuration of the buffer, Eq.~\eqref{eq:HNAB} eventually fails at extremely large $r$. The entropy is instead carried by rare configurations of $B$ in which two neighboring values of $N_A$ are equally likely. Counting the probability of such configurations gives~(see Appendix~\ref{app:analyticCMI})
\begin{equation}
 I(N_A\!:\!C|B)\propto \frac{1}{ r^{1/(16\pi\bar\rho_s)}\sqrt{\ln r}},
\label{eq:Hlarge}
\end{equation}
which is approximately a power-law decay, with an exponent set by the conditional stiffness. This asymptotic form requires extremely large $r/\xi_{D}$, far beyond the sizes that we have been able to access numerically in Fig.~\ref{fig:cmi_gaussian}. On the other hand, we do not expect the SCMI in the late-time phase to change its behavior at finite $t$ and large $r$; Eq.~\eqref{eq:SCMI_gaussian} should remain valid.

In the opposite limit $r\ll\xi_{D}$, reached at fixed $r$ and late times since $\xi_{D}\propto\sqrt t$, the unobserved charges no longer screen near the buffer. The parameter $\Lambda$ then saturates at $\Lambda \approx\ln(2e^{-\gamma}\xi_{D}/a)$ with Euler-Mascheroni constant $\gamma$, becoming independent of $r$. Since $\bar\rho_s\propto t$ grows with $t$ faster than $\ln\xi_{D}$, within our theory the distribution $p_{N_A|B}$ becomes a Gaussian with variance $\chi |A|$. Microscopically, it is a binomial distribution with uncorrelated site occupations. This means that
${I(N_A\!:\!C|B)\to\frac12\log_2(2\pi e\chi|A|)=2.21}$ bits for $|A|=5$, which is the vertical-axis intercept of the dashed line in Fig.~\ref{fig:cmi_gaussian}.

Above we calculated the NCMI and SCMI in the Gaussian theory and compared the predictions with properties of the SSEP obtained via Monte Carlo. The results are consistent and show that the NCMI becomes increasingly long-ranged as time increases for $t >t_c$, eventually becoming a constant, while the SCMI decays as $\sim 1/(t r^2)$.

\subsection{CMI in the early-time phase}\label{sec:earlytime}

\begin{figure}
\includegraphics[width=0.47\textwidth]{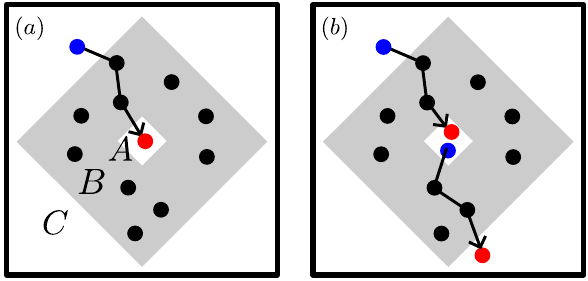}
\caption{Diagrams of processes that contribute to the (a) NCMI and (b) SCMI at early times. With the configuration $b$ of charges in $B$ fixed, current fluctuations allow for the transport of charges along the steps of the solid arrow, such that charges are added or removed from $A$ without changing the state of $B$. In (a) the blue charge is removed from $C$ and the red charge is added to $A$. The SCMI only has contributions from current fluctuations that conserve the total charge in $A$, so a pair of current lines is required to correlate $A$ and $C$; these are represented by the two arrows in (b). One configuration consistent with $B$ is indicated by the blue charges, and another is indicated by the red charges.}
\label{fig:currentlines}
\end{figure}

In the late-time phase vortices in $\phi$ are confined and long-distance properties can be predicted from a Gaussian theory. Here we instead describe the NCMI and SCMI for $t < t_c$. Our analysis will show that both of these quantities decay exponentially with $r$, but that the smarkov length is half of the Markov length governing the decay of the NCMI (and hence the CMI). This comes from considering the processes shown in Fig.~\ref{fig:currentlines} which we discuss further below.

Recall that in our effective theory the probability for an integer-valued current $J_{\mathbf{x},\mu}$ on a bond is $\sim e^{-J^2_{\mathbf{x},\mu}/2\rho_s}$ with $\rho_s \propto t$. At very early times, when conditioning on a configuration of charges, the microscopic currents consistent with these charges are typically zero. For there to be nonzero contribution to a winding number $W_{\mu}$ we require a loop of these currents to wrap around the $\mu$ direction of the torus, and the statistical weight of a $W_{\mu} \neq 0$ contribution is exponentially small in $L$ for typical $b$. Therefore the $b$-conditioned variance of $W_{\mu}$ is typically exponentially small. However, for some rare configurations $b$ it may be that two (or more) different winding numbers $W_{\mu}$ have comparable probabilities, and then the variance of $W_{\mu}$ will be of order unity. In fact, our calculations below will show that the NCMI and SCMI are controlled by the latter configurations --- exponentially rare configurations $b$ for which $W_{\mu}$ is indeterminate --- but for now we will simply assume that this is the case.

\begin{figure*}[t]
\includegraphics[width=\textwidth]{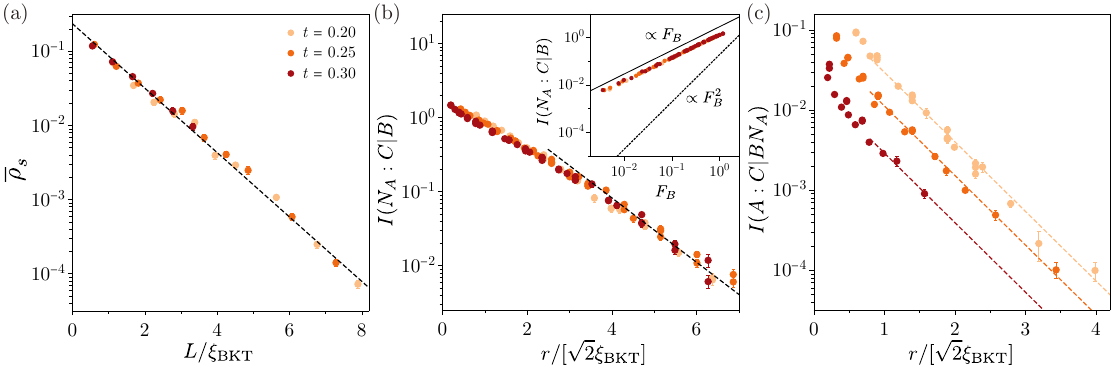}
\caption{Conditional stiffness and conditional correlations in the SSEP in the early-time phase, $t=0.20$, $0.25$, $0.30$ (light to dark). (a) conditional stiffness $\bar\rho_s$ for an $L\times L$ torus against $L/\xi_\text{BKT}$ at $L=8$--$96$. (bc) Conditional correlations, (b) NCMI $I(N_A\!:\!C|B)$ and (c) SCMI $I(A\!:\!C|BN_A)$ against $r/[\sqrt{2}\xi_\text{BKT}]$ for the diamond buffer of Fig.~\ref{fig:cmi}(a), with $C$ the rest of the system. In all main panels, dashed lines are guides to the eye showing (a) $\propto e^{-L/\xi_\text{BKT}}$, (b) $\propto e^{-r/\sqrt{2}\xi_\text{BKT}}$ and (c) $\propto e^{-\sqrt{2}r/\xi_\text{BKT}}$. The BKT length is $\xi_\text{BKT}=\xi_0e^{b/\sqrt{t_c-t}}$, with $t_c$ and $b$ extracted from Fig.~\ref{fig:stiffness}, and $\xi_0=0.0019$ obtained from the fit in (a).
Inset of (b): NCMI against the charge fidelity $F_B$, with the upper (solid) and lower (dashed) bounds of Eq.~\eqref{eq:NCMIbounds}.}
\label{fig:cmi_earlytime}
\end{figure*}

By studying the conditional stiffness $\bar{\rho}_s$ we can infer statistical properties of long current loops. From properties of these current loops we will infer the behavior of the NCMI and SCMI. First, in Fig.~\ref{fig:cmi_earlytime}(a) we numerically demonstrate an exponential decay of $\bar\rho_s(L)$ with $L$ for various $t < t_c$. Assuming $\xi_\text{BKT} = \xi_0 e^{b/\sqrt{t_c-t}}$, with $t_c$ and $b$ extracted from Fig.~\ref{fig:stiffness}, we find a collapse in Fig.~\ref{fig:cmi_earlytime}(a) on fitting the single remaining parameter $\xi_0$. Combined with the interpretation in terms of rare events, this result suggests that the probability that a set of charges is `lined up' in such a way that the winding number can fluctuate is $\sim e^{-L/\xi_{\text{BKT}}}$.

The CMI, which characterizes sums over trajectories in which only the charges in $B$ are fixed, has contributions from currents that flow between $A$ and $C$. While the NCMI has contributions from currents that can change $N_A$, the dominant ones at long distances being current lines that change $N_A$ by unity [Fig.~\ref{fig:currentlines}(a)], the leading contributions to the SCMI involves pairs of current lines that correlate the locations of charges in $A$ and $C$ but that do not change $N_A$ [Fig.~\ref{fig:currentlines}(b)]. This perspective suggests that the NCMI $\sim e^{-r_{\ocircle}/\xi_{\text{BKT}}}$ in a disk geometry. If the pairs of current lines that contribute to the SCMI are statistically independent, the probability that a configuration of $B$ should allow for charge-conserving fluctuations that correlate $A$ and $C$ is $\sim e^{-2r_{\ocircle}/\xi_{\text{BKT}}}$.

Our numerics on the NCMI support the idea that long current lines are rare in the ensemble of $b$. It is helpful to consider the charge fidelity
\begin{equation}
F_B=\mathbb E_b\sum_{k\geq 1}\sum_{N_A}\sqrt{p_{N_A|B}(N_A|b)p_{N_A|B}(N_A+k|b)},
\label{eq:FB}
\end{equation}
for each $b$ and $k$ this is the fidelity between distributions differing by $k$ charges in $A$, which is the weight of adding $k$ additional current lines from $C$ to $A$ (through $B$). For $ABC$ the full system the NCMI $I(N_A\!:\!C|B)=H(N_A|B)$, and $F_B$ bounds the NCMI from above and below (see Appendix~\ref{app:bounds})
\begin{equation}
\frac{4}{|A|(|A|+1)\ln2}\,F_B^2\leq I(N_A\!:\!C|B)\leq\frac{2}{\ln2}\,F_B.
\label{eq:NCMIbounds}
\end{equation}
The two bounds correspond to two opposite ways in which the buffer can leave $N_A$ uncertain. The lower bound is achieved when every configuration of $B$ is equally informative about $N_A$, each leaving the same small residual uncertainty, so that the entropy is spread over all configurations. The upper bound is reached when the NCMI is dominated by configurations of buffer that leave two charge states comparable. If in addition $F_B$ vanishes with increasing buffer size, such configurations must become rare and occur with frequency $\sim F_B$, and dominate the NCMI.

In Fig.~\ref{fig:cmi_earlytime}(b) we show that the NCMI decays as ${\sim e^{-r/\sqrt{2} \xi_{\text{BKT}}}}$ in a diamond geometry, where $r/\sqrt{2}$ is the shortest distance between $A$ and $C$. Therefore $\xi_M \approx \xi_\text{BKT}$. Additionally, in the inset of Fig.~\ref{fig:cmi_earlytime}(b) we show that the NCMI is proportional to $F_B$ in Eq.~\eqref{eq:FB}, i.e. the NCMI follows the scaling in the upper rather than the lower bound in Eq.~\eqref{eq:NCMIbounds}. As discussed there, this bound is saturated when the NCMI is dominated by the rare charge configuration of $B$ that leaves two values of $N_A$ comparable, which corresponds to uncertainty as to whether a single current line connects $A$ and $C$. In other words, this result supports the idea that long-distance current fluctuations are exponentially rare in the ensemble of $b$ (rather than a scenario where all $b$ make comparable contributions).

Finally in Fig.~\ref{fig:cmi_earlytime}(c) we show the SCMI versus $r$. Here we expect that at large $r$ the SCMI $\sim e^{-\sqrt{2} r/\xi_{\text{BKT}}}$ in the diamond geometry since two current lines are required to generate correlations between $A$ and $C$ without changing $N_A$. This $r$-dependence is consistent with our result, showing that the smarkov length $\xi_S \approx \frac{1}{2}\xi_M$. Interestingly, the amplitude of the decay also decays with time; this is reminiscent of behavior for $t>t_c$ where the SCMI $\sim 1/(tr^2)$.

In the early-time phase both conditional correlations are thus controlled by the single length $\xi_\text{BKT}$, set by the probability of a long current line: the NCMI requires one line across the buffer while the SCMI requires two. Since $\xi_\text{BKT}\simeq \xi_0e^{b/\sqrt{t_c-t}}$, both Markov and smarkov lengths diverge as $t\to t_c^-$ at a finite time, while all unconditional correlations remain short-ranged.

Through this section we have studied CMI in exclusion processes in one and two spatial dimensions. In Sec.~\ref{sec:1dnumerics} we showed that in one dimension the Markov lengths of the SSEP and ASEP increase with different powers of time, reflecting the different dynamic exponents of these theories, and benchmarked our Monte Carlo method against MPS calculations. In Sec.~\ref{sec:2dnumerics} we numerically studied winding number fluctuations in a spacetime with fixed initial- and final-time boundary conditions, and provided evidence for a finite-time transition. We also numerically computed the NCMI and SCMI. Section~\ref{sec:effectivetheory} then used a field theory for conditional correlations to predict the behavior of the NCMI and SCMI, and we demonstrated agreement between these theoretical predictions and our numerical results. A key characteristic of the late-time phase in two dimensions is a power-law decay of the SCMI $\sim 1/(tr^2)$ with the width $r$ of the shielding region.

\section{CMI in $\mathbb{Z}_2$ symmetric model}\label{sec:Z2}

\begin{figure*}[t]
\includegraphics[width=\textwidth]{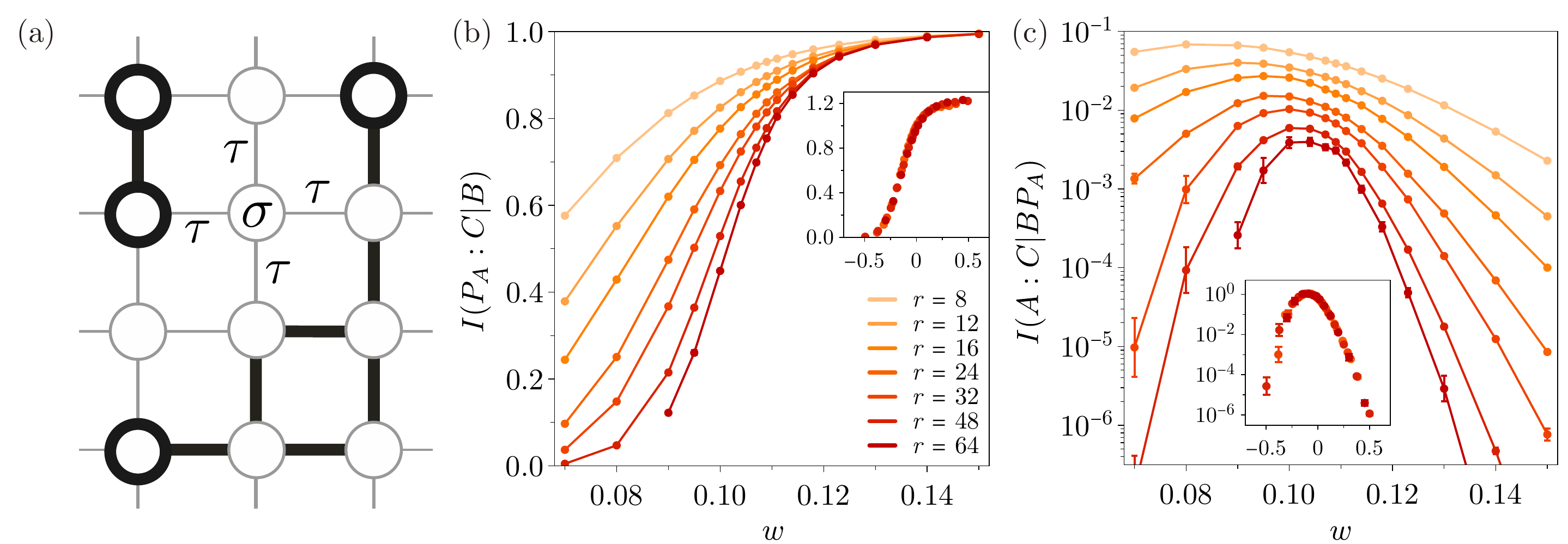}
\caption{Conditional mutual information in the $\mathbb{Z}_2$-symmetric model, computed with Pfaffians. (a) Model on a square lattice. States of the system are configurations $\bm{\sigma}=\{\sigma_v\}$ with $\sigma_v = \pm 1$ and $v$ a vertex of the lattice. For $w=0$ all $\sigma_v=1$. For $w \neq 0$ pairs of neighboring $\sigma_v$ are flipped with probability $w$, and whether or not a pair is flipped across an edge $e$ is indexed by $\tau_e = \pm 1$ (with $\tau=1$ indicating no flip). Edges with $\tau_e =-1$ are shown as thick lines, and vertices with $\sigma_v=-1$ are shown as thick black circles.
(b) Parity CMI $I(P_A:C|B)=H(P_A|B)$ as a function of $w$, for $r=8$–$64$ in $L \times L$ system with periodic boundary conditions and $L=2r$.
(c) SCMI $I(A:C|BP_A)$ as a function of $w$, on a logarithmic scale.
Insets: finite-size collapses of $r^{\alpha}I$ against $(w-w_c)L^{1/\nu}$, with $w_c=0.11$ and $\nu=1.54$. These were obtained from a collapse of $I(A:C|BP_A)$ for $r\ge 16$, with $\alpha=1.34$. The values are consistent with results for the random-bond Ising model on the Nishimori line \cite{merz2002two}. For the parity CMI, $w_c$ and $\nu$ are fixed at these values and only $\alpha=0.053$ is fitted for $r\ge 24$. All calculations are performed in the geometry shown in Fig.~\ref{fig:cmi}(a).}
\label{fig:Z2numerics}
\end{figure*}

It is useful to contrast the behavior of the SCMI under particle number-preserving processes with a less restricted model, where only the parity of the particle number is preserved. The model studied in this section is rather simple and can be simulated using a mapping to fermions, so here we do not use our MC method.

On a square $L \times L$ lattice with vertices $v$ let $\sigma_v = 1$ indicate a vertex with no particle, while $\sigma_v = -1$ when there is a particle. We consider a stochastic process where, at unit rate in time, the occupations of pairs of vertices connected by edges $e$ are updated simultaneously. This can mean creating or annihilating a pair of neighboring particles, or moving a particle between the two vertices connected by the edge. Two successive updates on an edge leads to no net change in the occupations $\sigma_v$. After time $t$, the probability that an odd number of updates have occurred on a given edge $e$ is
$w \equiv (t + t^3/6 + \ldots)e^{-t}$. Moreover, we imagine initializing in the configuration with $\sigma_v = 1$ on all vertices $v$, so $\prod_v \sigma_v = 1$ for all $w$.

This process is most easily parametrized in terms of variables $\tau_e = \pm 1$ on edges $e$ of the lattice. These degrees of freedom are independent of one another, and take the values $\tau_e = 1$ with probability $1-w$ and $\tau_e = -1$ with probability $w$. With periodic boundary conditions there are $2L^2$ edges and $L^2$ vertices, and the $\sigma$ variables are uniquely specified by $\sigma_v = \prod_{e \sim v}\tau_e$, where the product is over all edges connected to vertex $v$. The model is illustrated in Fig.~\ref{fig:Z2numerics}(a). It is important to note that states of the system are labeled only by configurations $\bm{\sigma} = \{\sigma_v\}$. The `trajectory' by which a particular configuration is generated is labeled by $\bm{\tau} = \{\tau_e\}$. Many different trajectories $\bm{\tau}$ can lead to the same system configuration. 

Note that this is identical to a model for the creation of anyons by statistically independent bit- or phase-flip errors in the toric code. It is known that there is a transition in this model, at $w = w_c \approx 0.11$ \cite{dennis2002topological}, where the CMI for the $\tau$ degrees of freedom becomes long-ranged \cite{sang2025stability}. The corresponding transition in conditional correlations in the dual quantum Ising model has been studied in Refs.~\cite{lessa2025strong,sala2024spontaneous}. It is also known that, in both formulations, mixed quantum states within each of the two phases are connected to each other by finite-depth local channels \cite{lessa2025strong}.

To understand the implications for the CMI let us decompose it into the SCMI and a contribution from the parity $P_A = \prod_{v \in A} \sigma_v$ of subregion $A$:
\begin{align}
    I(A:C|B) = I(P_A:C|B)+I(A:C|P_AB).\label{eq:PCMI}
\end{align}
The first term is the parity CMI (PCMI) and the second is the SCMI. For $w < w_c$ the full CMI of the $\sigma$ degrees of freedom decays exponentially with the width of the shield over the Markov length $\xi_M$, and $\xi_M$ diverges as a power law as $w \to w_c$ from below. 

For $w > w_c$, the PCMI approaches a constant at large distances due to the parity constraint $\prod_v \sigma_v = 1$, and we demonstrate this numerically in Fig.~\ref{fig:Z2numerics}(b). There we express the probability distribution in terms of transfer matrices acting on one-dimensional rows of $\sigma$ degrees of freedom, and perform large-scale calculations using a representation of this transfer matrix in terms of fermions \cite{merz2002two}. 

The SCMI has different behavior. First, for $w=0.5$, each edge $\tau_e = \pm 1$ with equal probability. The probability distribution over states $\bm{\sigma} = \{\sigma_v\}$ is then given simply by a Kronecker delta $\delta_{\prod_v \sigma_v,1}$ up to an overall normalization. Following almost identical arguments as in our discussion of the canonical ensemble above, we find that the SCMI is zero for $w=0.5$.

In fact, the full behavior of the SCMI for general $w$ is implied by results of Ref.~\cite{sang2025mixed} on the decohered toric code. Starting from the stabilizer toric code on a square lattice, with qubits on edges, applying phase flip decoherence at rate $w$ generates a finite density of anyons on vertices of the lattice. The quantum CMI of the qubits is, remarkably, \emph{equal} to the (classical) SCMI of the $\sigma$ degrees of freedom. 

Through a mapping to properties of the random-bond Ising model it can then be inferred that the SCMI of the $\sigma$ degrees of freedom decays (i) exponentially with distance for $w < w_c$ and $w > w_c$ and (ii) as a power of distance at $w=w_c$. Therefore, while the Markov length governing the decay of the CMI of the $\sigma$ degrees of freedom is finite only for $w<w_c$, the smarkov length $\xi_S$ governing the decay of the SCMI $\sim e^{-r/\xi_S}$ is finite on both sides of the transition. In Fig.~\ref{fig:Z2numerics} we compute the SCMI for various $w$ and $r$, showing a clear peak centered on $w_c$. In Appendix~\ref{app:Z2expansion} we also show how the exponential decay of the SCMI in the $w>w_c$ phase can be understood through an expansion in the parameter $1-2w$.

This result, combined with the generalization of Eq.~\eqref{eq:SCMIrecovery} to $\mathbb{Z}_2$-symmetric systems, implies that the $\sigma$ distributions within each phase are two-way connected under finite-depth geometrically local stochastic processes.  

\section{Discussion and outlook}\label{sec:discussion}

We have uncovered new universal features in non-equilibrium probability distributions generated by stochastic processes. Our focus has been on the CMI between spatially separated regions in systems with conservation laws, and on a decomposition of the CMI into a sum of two contributions. One contribution describes conditional correlations between the symmetry charges of subregions. For example, in systems with fixed particle number this is the NCMI. The second contribution, the SCMI, describes correlations that are present even after resolving the state into blocks associated with different values of the symmetry charge. This decomposition is useful in part because the SCMI controls the locality of recovery operations following charge-preserving noise. The SCMI is, moreover, short-ranged in states that are proximate to canonical ensembles, while the NCMI (and hence CMI) is long-ranged simply as a consequence of the global constraint on the symmetry charge. 

Using this decomposition we have characterized a finite-time transition in probability distributions generated by two-dimensional exclusion processes. At early times $t$ particles have only hopped a short distance and it is possible to locally recover the initial configuration at $t=0$. This is because the identities of particles at small $t$ can be uniquely associated with those at $t=0$. However, as time increases, different possible permutations of the particles contribute to the final state. Accurately recovering the initial configuration then requires information on progressively larger spatial regions, and this manifests in a growth of the length scales $\xi_M$ and $\xi_S$ governing the decays of the CMI and SCMI, respectively. At a critical time $t_c = O(1)$ information about how the particles have exchanged with one another delocalizes, $\xi_M$ and $\xi_S$ diverge, and the system enters a phase with quasi-long-range conditional correlations. 

In the limit of infinite times the system approaches a uniform distribution of all particle configurations with fixed total number, and the NCMI approaches a constant at large distances. Long before this, but still for $t > t_c$, we have identified a variety of universal features in conditional correlations. First, the NCMI already approaches a constant value when the subregion $B$ has width $r = \exp O(t)$. The decay of the NCMI beyond this exponentially large scale is controlled by non-universal aspects of the short-distance physics. On the other hand, at fixed finite $t > t_c$ the SCMI decays algebraically $\sim 1/(tr^2)$. This means that the configuration of particles in a small subregion depends sensitively on the configurations of particles at a distance $\sim 1/\sqrt{t}$ away. Altogether, the picture is that the NCMI becomes long-ranged while the SCMI relevant to number-conserving recovery operations becomes effectively short-ranged at large times. The results described above were found using both the approximate Gaussian theories of Refs.~\cite{temkin2025charge,hauser2026strong} and also using our MC method, which we discuss shortly. 

First let us compare behavior under number- and parity-conserving processes. We can understand conditional correlations arising from parity-conserving dynamics in two dimensions through a simple relation to decohered toric codes, where the CMI was calculated in Ref.~\cite{sang2025mixed}. Here the CMI is a sum of the PCMI and the SCMI. Starting from a state with no particles, at early times the SCMI and PCMI are short-ranged. In two dimensions there is a finite critical time at which both the SCMI and PCMI decay algebraically with distance, while in the late-time phase the SCMI decays exponentially and the PCMI is long-ranged. This is qualitatively similar to the number-conserving case, in the sense that the SCMI becomes short-ranged at late times, although the forms of decay depend on whether the system has a discrete or continuous symmetry.

To arrive at our results we introduced a Monte Carlo method for calculating conditional correlations in distributions generated by stochastic processes.  Crucially, this method does not require one to post-select on unlikely events, and instead involves sampling from conditional probability distributions. The first step is to represent the time-evolved distribution as a sum over stochastic trajectories in spacetime, with the weights of trajectories given by their probabilities. Monte Carlo updates of trajectories can be defined which satisfy a detailed balance condition with respect to these probabilities. For the exclusion process we used a worm algorithm to sample trajectories; the corresponding updates satisfy detailed balance at the level of trajectories, and since they are nonlocal the algorithm can remain efficient even in the vicinity of the finite-time transition (where a local update would suffer from critical slowing down).

Our numerical approach is to be contrasted with tensor-network methods based on explicit representations of the time-evolved probability distribution \cite{chen2026local,lloyd2025diverging,hauser2026strong,wang2026universal,sang2025mixed,putz2026learning}. Those methods are practically limited to one spatial dimension \cite{chen2026local,lloyd2025diverging,hauser2026strong,wang2026universal}, or otherwise to two-dimensional systems whose probability distributions permit representations with finite bond dimension \cite{sang2025mixed,putz2026learning}. Extending tensor-network methods to late-time behavior in two dimensions, or even to early-times in three dimensions, is computationally challenging. An additional problem, which applies even in one dimensional tensor network simulations, is that an accurate representation of the unconditional distribution does not necessarily imply an accurate representation of a conditional. In particular, bond-dimension truncation and conditioning are not commuting operations. By contrast, Monte Carlo sampling of trajectories provides unbiased estimates for conditional correlations. 

The transitions that we have studied in this work are classical analogs of strong-to-weak spontaneous symmetry breaking \cite{lessa2025strong,wang2026strong}, and are also closely related to quantum error correction thresholds \cite{sang2025mixed,temkin2025charge}. An alternative direction is to characterize more conventional nonequilibrium phase transitions through the lens of conditional correlations. For example Ref.~\cite{chen2026local} has shown that the directed percolation transition in one spatial dimension is characterized by power-law CMI. However, studies beyond one dimension were previously limited by the lack of numerical methods. Natural targets for our Monte Carlo method are nonequilibrium phenomena in two- and higher-dimensional active matter, such as flocking \cite{toner1995long,vicsek1995novel} and motility-induced phase separation \cite{tailleur2008statistical}. It would also be interesting to develop an understanding of robust classical memories using the CMI. Alongside the classic example of Toom's rule \cite{toom1974nonergodic,toom1980stable}, many other memories that can protect classical information in the presence of symmetry-breaking noise have now been identified \cite{poulin2019self,lake2026squeezing,pajouheshgar2026exploring,stahl2026slow,thorngren2026perturbatively,balasubramanian2026thermally}. 

\acknowledgements

The authors are grateful to Yu-Hsueh Chen, Matthew Fisher, Tarun Grover, Ethan Lake, Nick O'Dea, Kaixiang Su, Sagar Vijay, and especially Zack Weinstein for useful discussions. We also acknowledge the use of Claude Opus and ChatGPT Astra for assistance with numerical simulations and technical derivations. SG acknowledges support from NSF QLCI (awards No. OMA-2120757 and
No. OSI-2553574). SJG was supported by a Brown Investigator Award, a program of the Brown Institute for Basic Sciences at the California Institute of Technology. Numerical calculations used services provided by the Open Science Grid Consortium~\cite{osg1,osg2,osg3,osg4}, which is supported by the National Science Foundation awards \#2030508 and \#2323298.

\emph{Note added.}---
We would like to highlight (i) parallel work by Grover, to appear in the same arXiv listing, which introduces measures of non-Markovianity based on collision probabilities and shows that they can remain long-ranged even for systems with short-range CMI, and (ii) upcoming work by Kim et al. on the SCMI \cite{kim2026diagnostics}.

\appendix

\section{Recovery theorem for quantum SCMI}\label{app:recovery}

Here we define the SCMI for quantum systems and prove that it controls the ability to recover a state after a strongly symmetric local channel is applied. 

Starting from a density matrix $\rho$ of $ABC$, consider applying an isometry $W$ that coherently writes the particle number $N_A$ in subsystem $A$ into a register denoted $N_X$. This isometry is
\begin{align}
	W = \sum_{n_A} \ket{n_A}_{N_A} \otimes \Pi_A\Big(\sum_{j \in A} n_j = n_A\Big),
\end{align}
where $\Pi_A(\cdots)$ on the right is the projector, on subsystem $A$, into the subspace where the total number of particles $\sum_{j \in A} n_j$ in $A$ is $n_A$, and $\ket{n_A}_{N_A}$ is a state of the register degree of freedom. The SCMI is then defined as 
\begin{align}
	\rm{SCMI} &:= I_{W\rho W^{\dag}}(A:C|BN_A)
\end{align}
For a classical probability distribution the SCMI is $I(A:C|B N_A)$ as described in the main text. To distinguish the general quantum expression from the simpler classical one we will use density matrices as subscripts in the quantum case.

First we discuss a related decomposition of the mutual information $I_{\rho}(A:C)$. Since $W$ is an isometry we have
\begin{align}
	I_{\rho}(A:C) &= I_{W \rho W^{\dag}}(AN_A:C).\\
	&= I_{W\rho W^{\dag}}(A:C|N_A) + I_{W\rho W^{\dag}}(N_A:C),\notag
\end{align}
where we have used the standard chain rule. The first term on the right-hand side is a symmetry-resolved mutual information, and this expression shows that the mutual information between $A$ and $C$ can be viewed as a sum of (i) the correlations between $N_A$ and $C$ and (ii) the correlations between $A$ and $C$ conditioned on $N_A$. 

The above line of reasoning is unchanged if we also condition on $B$. This gives the relation between the CMI and SCMI of a quantum system
\begin{align}
	I_{\rho}(A:C|B) &= I_{W\rho W^{\dag}}(A:C|BN_A) \\&+ I_{W\rho W^{\dag}}(N_A:C|B), \notag
\end{align}
where the left-hand side is the standard CMI and the first term on the right-hand side is the SCMI.

The SCMI controls the ability to recover from strongly symmetric local channels. This is the reason the SCMI is important for understanding the structure of classical Monte Carlo algorithms and their quantum analogs. In particular, by modifying an argument from Ref.~\cite{sang2025stability}, we now show that a small SCMI implies that, if a local strongly symmetric channel $\mathcal{N}$ is applied to $A$, then there must exist an accurate strongly symmetric recovery channel $\mathcal{R}$ for the state that acts on $AB$. 

Let $\mathcal{N}$ be a strongly symmetric recovery channel acting on subsystem $A$, and recall that $W$ is the isometry that coherently copies the particle number in subsystem $A$ into a register $N_A$. Writing $\sigma_{ABC} = \rho_{AB}\rho_C$, the fidelity $F(\rho, \mathcal{P}_{\sigma,\mathcal{N}}[\mathcal{N}[\rho]])$ of the twisted Petz recovery map for $\mathcal{N}$ is related to the CMI via \cite{sang2025mixed}
\begin{align}
	I_{\rho}(A:C|B) - I_{\mathcal{N}[\rho]}(A:C|B) \geq -2\log_2 F(\rho, \mathcal{P}_{\sigma,\mathcal{N}}[\mathcal{N}[\rho]]). \label{eq:fidbound}
\end{align}
Now we can replace both terms on the left-hand side using e.g.
\begin{align}
	I_{\mathcal{N}[\rho]}(A:C|B) &= I_{W \mathcal{N}[\rho] W^{-1}}(AN_A:C|B),
\end{align}
because $W$ is an isometry. Next use the chain rule,
\begin{align}
	I_{W \mathcal{N}[\rho] W^{-1}}(AN_A:C|B) &= I_{W \mathcal{N}[\rho] W^{-1}}(N_A:C|B) \label{eq:IWEchain}\\&+ I_{W \mathcal{N}[\rho] W^{-1}}(A:C|BN_A).\notag
\end{align}
For strongly symmetric $\mathcal{N}$ we have
\begin{align}
	I_{W \mathcal{N}[\rho] W^{-1}}(N_A:C|B) = I_{W \rho W^{-1}}(N_A:C|B). \label{eq:INA_cancel}
\end{align}
Inserting Eq.~\eqref{eq:IWEchain} into the left-hand side of the inequality \eqref{eq:fidbound}, that expression then becomes
\begin{align}
	{\rm SCMI}_{\rho}(A:C|BN_A) - {\rm SCMI}_{\mathcal{N}[\rho]}(A:C|BN_A),
\end{align}
where the other contributions to the two CMIs have canceled due to Eq.~\eqref{eq:INA_cancel}. Because $W$ and $\mathcal{N}$ commute, a data processing inequality applies to the SCMI, meaning that this expression is positive. Therefore, from Eq.~\eqref{eq:fidbound},
\begin{align}
	{\rm SCMI}_{\rho}(A:C|BN_A) \geq -2\log_2 F(\rho, \mathcal{P}_{\sigma,\mathcal{N}}[\mathcal{N}[\rho]]).
\end{align}
A small SCMI implies that there is an accurate recovery operation, acting on $AB$, following a strongly symmetric channel on $A$.

Note that, although we are here primarily interested in $\rm{U}(1)$ symmetry, this result generalizes to any on-site symmetry. For example, in a system with strong $\rm{Z}_2$ symmetry whose generator (the parity operator) can be expressed as a product of operators acting in $A$ and its complement, one would replace the isometry $W$ above with one that coherently writes the parity of subsystem $A$ into the register $N_A$. 

\section{Equal-time structure factors in exclusion processes}\label{app:structurefactor}

In a Gaussian approximation to the distribution of spatially coarse-grained densities the equal-time structure factor controls the CMI and SCMI. Here we outline the behavior expected in the SSEP and ASEP. 

We denote the coarse-grained local particle density by $(N/L^d) + n(\bm{x},t)$, where $n(\bm{x},t)$ is the fluctuation around the mean value $N/L^d$, and $\bm{x}=(x_1,\cdots,x_d)$ is a $d$-dimensional spatial coordinate. Under particle-number conserving dynamics we have 
\begin{align}
    \partial_t n + \partial_i j_i = 0, \quad
    j_i = -D \partial_i n + \delta_{i1}\lambda n^2 + \xi_i + \ldots \label{eq:coarsegrained}
\end{align}
where $j_i$ is the current along coordinate axis $i$ ($=1,\ldots,d$) and we sum over repeated indices. The bias $\lambda$ along the $i=1$ direction is zero in the SSEP and nonzero in the ASEP, and the noise is white $\braket{\xi_i(\bm{x},t) \xi_{i'}(\bm{x}',t')} = \delta(\bm{x}-\bm{x'})\delta(t-t')$. The ellipsis denotes contributions that are higher order in spatial derivatives and powers of the density fluctuation. 

We are interested in the evolution of the density profile under this dynamics after starting from a uniform configuration, so that $n(\bm{x},0)=0$. Particle number conservation also imposes $\int d^d x\, n(\bm{x},t)=0$. Since the dynamics is local, equal-time correlations $C_t(\bm{x}) = \braket{n(\bm{0},t)n(\bm{x},t)}$ decay rapidly at large distances, so the structure factor $S_t(\bm{k})$ is analytic at small $\bm{k}$ and finite $t$,
\begin{align}
    S_t(\bm{k}) \equiv \int d^d x \, e^{i \bm{k} \cdot \bm{x}} C(\bm{x},t) = u(t) \bm{k}^2 + O(k^4), \label{eq:Sk2}
\end{align}
where the ellipses indicate contributions $O(\bm{k}^4)$, and we note that a $\bm{k}$-independent contribution must vanish since the total particle number is conserved. The function $u(t)$ depends on the spatial dimension $d$ and on the bias $\lambda$, and satisfies $u(0)=0$. 

To determine $u(t)$ in Eq.~\eqref{eq:Sk2} in both the SSEP and ASEP, consider scaling transformations of the form $n(x,t) = b^{-\zeta} n'(x',t')$ with $x'=x/b, t'=t/b^z$. Here $z$ and $\zeta$ are scaling exponents that depend on the system in question. If for appropriate exponents the evolution of $n(x,t)$ matches that of $n'(x',t')$, in the sense that $C_t(\bm{x}) = b^{-2\zeta}C_{t/b^z}(\bm{x}/b)$, i.e. 
\begin{align}
    S_t(\bm{k}) = b^{d-2\zeta}S_{t/b^z}(b\bm{k}),
    \label{eq:Skscaling}
\end{align}
then setting $b \sim t^{1/z}$ and matching the result to Eq.~\eqref{eq:Sk2} we find
\begin{align}
    S_t(\bm{k}) \sim t^{(d-2\zeta+2)/z} k^2 + O(k^4). \label{eq:Skt}
\end{align}
For $\lambda=0$ the dynamics is diffusive, with $z=2$ and $\zeta = d/2$, so in Eq.~\eqref{eq:Skt} we have $S_t(\bm{k}) \sim t k^2$. We expect similar behavior for $\lambda \neq 0$ and $d \geq 2$. For $\lambda \neq 0$ and $d=1$, on the other hand, the dynamics is at large scales described by the Kardar-Parisi-Zhang (KPZ) universality class, with $\zeta=1/2$ and $z=3/2$. We then find ${S_t(\bm{k}) \sim t^{4/3} k^2}$.

\section{Late-time smarkov length in $\mathbb{Z}_2$-symmetric process}\label{app:Z2expansion}

In this Appendix we study the two-dimensional $\mathbb{Z}_2$ symmetric process described in Sec.~\ref{sec:Z2}. Conditional correlations between the $\sigma$ (vertex) degrees of freedom undergo a transition at $w = w_c \approx 0.11$, and $\sigma$ distributions at $w < w_c$ and $w > w_c$ can be viewed as belonging to two different phases. Here we provide a simple argument, based on an expansion appropriate for $w \approx 0.5$, that the smarkov length (governing the decay of the SCMI) in the $w > w_c$ phase is finite.

\begin{figure}
\includegraphics[width=0.47\textwidth]{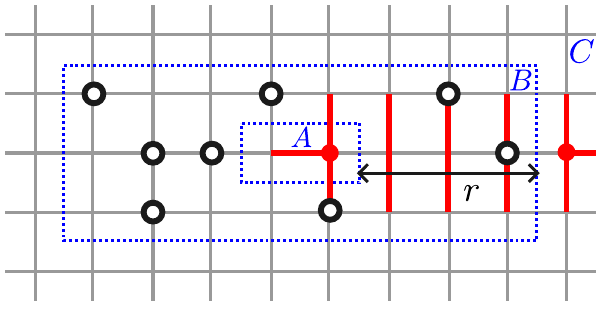}
\caption{Connected conditional correlations in the $\mathbb{Z}_2$ symmetric model on a square lattice. We are interested in correlations between $\sigma_v$ variables in $A$ and in $C$ (solid red circles), conditioned on a fixed state of $B$. Vertices $v$ in $B$ having $\sigma_v=-1$ are shown as thick circles. The dotted blue boxes are used to indicate the three subregions $A$, $B$ and $C$. In a small-$h$ expansion (appropriate for $w$ near $0.5$) the conditional correlation function can be expressed in terms of a product of trajectory variables $\tau_e$ indicated by red lines.}
\label{fig:Z2diagram}
\end{figure}

Here it suffices to consider a geometry where $A$ consists of two adjacent sites, and $B$ shields $A$ from $C$ as usual; see Fig.~\ref{fig:Z2diagram}. The states of $A$ can then be indexed by $P_A$ and the value of one of the two vertex degrees of freedom $\sigma_v$ in $A$. From the definition in Eq.~\eqref{eq:PCMI} we see that if, after conditioning on a state of $B$, there are correlations between vertex degrees of freedom in $A$ and in $C$, then the SCMI $I(A:C|BP_A) \neq 0$. 

Using an expansion in $h = \frac{1}{2}\ln|1-1/w|$ we now show that correlations between $A$ and $C$, conditioned on states of $B$ and on the parity $P_A$, decay exponentially in the width of the shield. It is convenient to work in the $\tau$ representation where $\sigma_v = \prod_{e \sim v}\tau_e$. Then a standard unconditional correlation between $\sigma_{v_A}$ and $\sigma_{v_C}$, where $v_{A,C} \in A,C$ respectively, is
\begin{align}
    \braket{\sigma_{v,A}\sigma_{v,C}} = \sum_{\bm{\tau}} \prod_{e} \frac{e^{h \tau_{e}}}{2\cosh(h)}\prod_{e' \sim v_A,v_C} \tau_{e'}.
\end{align}
Here the sum is over all trajectories $\bm{\tau}$. Clearly the connected part of this correlation function vanishes since the $\tau$ variables are statistically independent. Note also that $\sum_{\bm{\tau}} \prod_e [2 \cosh (h)]^{-1}e^{h \tau_e} = 1$, which involves a sum over processes $\bm{\tau}$, is in this example our partition function over trajectories. 

If we condition on a set of $\sigma_{v_B}$ for all $v_B \in B$ we must restrict the partition function to only include trajectories $\bm{\tau}$ consist with $\{\sigma_{v_B}\}$. This partition function is
\begin{align}
    \mathcal{Z}(\{\sigma_{v_B}\}) = \sum_{\bm{\tau}} e^{h\sum_e \tau_e} \prod_{v_B \in B} \Big( 1 + \sigma_{v_B}\prod_{e' \sim v_B}\tau_{e'}\Big), \label{eq:Z2conditionalpartition}
\end{align}
where we have omitted an overall normalization. The fixed $\sigma_{v_B}$ degrees of freedom are indicated by thick circles in Fig.~\ref{fig:Z2diagram}. The conditional correlation function between $\sigma_{v,A}$ and $\sigma_{v,C}$ is then obtained by averaging $\prod_{e' \sim v_A,v_C} \tau_{e'}$ over trajectories according to the weights appearing in Eq.~\eqref{eq:Z2conditionalpartition}. 

For vertices $v_A$ and $v_C$ indicated by the small red circles in Fig.~\ref{fig:Z2diagram} we can compute the connected part of this correlation function in a small $h$ expansion as follows. The lowest order contribution comes from a term 
\begin{align}
    \prod_{v_B \in B}\sigma_{v_B}\prod_{e' \sim v_B}\tau_{e'} \prod_{e \sim v_A,v_C} \tau_{e}. \label{eq:Z2SCMIproduct}
\end{align}
The first two products come from conditioning on $B$ in Eq.~\eqref{eq:Z2conditionalpartition}, and the last one defines the observable. Note that $\prod_{v_B \in B}\sigma_{v_B} = \pm 1$, so this term simply changes the sign of the connected correlation function in the conditioned ensemble over trajectories; we are ultimately only interested in the magnitude of this correlation function. In fact, we should also condition on the parity of $A$ in this calculation, but introducing this additional constraint in the partition function (through a factor $1+\prod_{v \in A} \sigma_v$) will not change our conclusion. 

Several factors of $\tau_e$ cancel in \eqref{eq:Z2SCMIproduct}, and we are left with a product of $2r + O(1)$ trajectory variables. These are indicated by red lines in Fig.~\ref{fig:Z2diagram}. In a small-$h$ expansion we therefore find that the connected part of the two-point function $\braket{\sigma_{v,A}\sigma_{v,C}}$ decays as $\sim h^{2r}$ in the ensemble defined by Eq.~\eqref{eq:Z2conditionalpartition}. Although we have only calculated a two-point function here, it is straightforward to confirm that all other conditional correlations between $\sigma$ variables (and their products) in $A$ and in $C$ decay at least exponentially with $r$. The only exception is the total parity constraint: the connected correlation between $\prod_{v_A \in A}\sigma_{v_A}$ and $\prod_{v_C \in C}\sigma_{v_C}$ with respect to the conditional ensemble in Eq.~\eqref{eq:Z2conditionalpartition} has unit magnitude. However, by construction, this correlation does not enter the SCMI. The above implies that at small $h$ the SCMI decays exponentially over a smarkov length $\xi_S$ that vanishes as $w$ approaches $0.5$ in the $w>w_c$ phase.

\section{Field theory for conditional correlations in $\mathrm{U}(1)$-symmetric process}\label{app:analyticCMI}

In this Appendix we provide the derivations behind Sec.~\ref{sec:fieldtheory2} for $t>t_c$: the solution of the Green's function Eq.~\eqref{eq:green} for conditional ensemble on a disk, the dipole formula Eq.~\eqref{eq:SCMI_gaussian} and its torus correction, the conformal radius of the diamond buffer, and the asymptotic rare-event decay Eq.~\eqref{eq:Hlarge}.

\subsection{Green's function for a circular buffer}

Here consider $A$ a disk with radius of order unity and $B$ a larger disk surrounding (and centered on) $A$ and having radius $r_{\ocircle}$. $C$ is the rest of the system. To determine behavior in a diamond geometry used in numerics we later perform a coordinate transformation, but for now let us restrict to this geometry with circular symmetry.

To calculate the distribution of $\delta n_A = \{\delta n_{\mathbf{x}}|\mathbf{x} \in A\}$ conditioned on $\delta n_B = \{\delta n_{\mathbf{x}}|\mathbf{x} \in B\}$ it suffices to determine the joint distribution $p[\delta n_A,\delta n_B]$, since the marginal probability of $\delta n_B$ enters only through the normalization. We therefore sum over the charges in $C$ in Eq.~\eqref{eq:villain} and keep charges in both $A$ and $B$ fixed. As discussed in Sec.~\ref{sec:effectivetheory}, summing over the charges in $C$ generates a pinning potential for $\phi_{\mathbf x}$, whereas in $AB$ this potential is absent. For $t>t_c$ vortices in $AB$ are bound in pairs and their effect at large distances is to renormalize the stiffness to $\bar\rho_s$. We thus approximate the stiffness by $\bar\rho_s$ in $AB$ and $\rho_s$ in $C$. Integrating out $\phi$ in this Gaussian approximation gives the conditional distribution
\begin{align}
p[\delta n_A|&\delta n_B]\propto \prod_{\mathbf x\in A} w(\delta n_{\mathbf x})\notag\\ 
&\times\exp\!\bigg[-\frac{1}{2\bar\rho_s} \sum_{\mathbf x,\mathbf y\in AB}\! \delta n_{\mathbf x}G_{|B}(\mathbf x,\mathbf y)\delta n_{\mathbf y}\bigg],\label{eq:PAB}
\end{align}
Here the local weight $w(\delta n_\mathbf{x})$ corresponds to the Gaussian suppression in Eq.~\eqref{eq:gauss}. The Green's function $G_{|B}$ accounts for the long-distance interaction, which arises from conditioning charges in $B$ and summing over charges in $C$. Specifically, the Green's function $G_{|B}$ follows
\begin{equation}
\bigg[-\nabla_{\mathbf x}\cdot\Big(\frac{\rho_{\mathbf x}}{\bar\rho_s}\nabla_{\mathbf x}\Big)+\frac{\chi}{\bar\rho_s}\delta_{\mathbf x\in C}\bigg]G_{|B}(\mathbf x,\mathbf y)=\delta_{\mathbf x,\mathbf y},\label{eq:green}
\end{equation}
where $\rho_{\mathbf{x}\in AB}=\bar\rho_s$ and $\rho_{\mathbf x\in C}=\rho_s$. For $\mathbf y$ inside the disk, $-\nabla_{\mathbf x}^2 G_{|B}(\mathbf x,\mathbf y) =\delta(\mathbf x-\mathbf y)$ and $(-\nabla_{\mathbf x}^2+\xi_D^{-2})G_{|B}=0$ for $\mathbf x$ inside and outside the disk, respectively.

Consider the angular expansion of the Green's function $G_{|B}(|\mathbf x|,|\mathbf y|)=\sum_{\ell =0}^\infty f_\ell(|\mathbf x|,|\mathbf y|)\cos[\ell(\theta_\mathbf{x}-\theta_\mathbf{y})]$ with $|\mathbf y|<r_\ocircle$. For $|\mathbf x|<r_\ocircle$ the solution is the sum of the free Green's function in the infinite plane~\cite{jackson1999classical},
\begin{align}
-\frac{1}{2\pi}\ln\frac{|\mathbf x-\mathbf y|}{a}={}&-\frac{1}{2\pi}\ln\frac{r_>}{a}\\
&+\sum_{\ell\geq1}\frac{1}{2\pi\ell}\Big(\frac{r_<}{r_>}\Big)^\ell\cos[\ell(\theta_{\mathbf x}-\theta_{\mathbf y})],\notag
\end{align}
and a harmonic function accounting for the boundary conditions at $|\mathbf x|=r_\ocircle$. Here $r_>=\max(|\mathbf x|,|\mathbf y|)$ and $r_<=\min(|\mathbf x|,|\mathbf y|)$. Since the latter contribution is regular at the origin and harmonic in both $\mathbf x$ and $\mathbf y$, its $\ell$th angular harmonic is proportional to $(|\mathbf x||\mathbf y|)^\ell$. For $|\mathbf x|,|\mathbf y|< r_\ocircle$ we can therefore write
\begin{equation}
\begin{aligned}
f_0(|\mathbf x|,|\mathbf y|)&=\frac{1}{2\pi}\left[-\ln\frac{r_>}{a}+\Lambda\right],\\
f_{\ell\geq 1}(|\mathbf x|,|\mathbf y|)&=\frac{1}{2\pi\ell}\bigg[\Big(\frac{r_<}{r_>}\Big)^\ell-\Big(\frac{|\mathbf x||\mathbf y|}{r_{\ocircle,\ell}^2}\Big)^\ell\bigg],
\end{aligned}
\end{equation}
where $\Lambda$ and $r_{\ocircle,\ell}$ are given below; for $\ell=0$ we fix $r_{\ocircle}=r_{\ocircle,0}$.

For $|\mathbf x|>r_{\ocircle}$ the solution that vanishes at infinity is proportional to the modified Bessel function $K_\ell(|\mathbf x|/\xi_D)$. Matching $f_\ell$ and $\rho_{\mathbf x}\partial_{|\mathbf x|} f_\ell$ at $|\mathbf x|=r_{\ocircle}$ gives
\begin{equation}
\bar\rho_s r_{\ocircle}\partial_{|\mathbf x|} f_\ell(r_{\ocircle}^-,|\mathbf y|)=\rho_s\frac{zK_\ell'(z)}{K_\ell(z)}f_\ell(r_{\ocircle},|\mathbf y|),
\end{equation}
where $z=r_{\ocircle}/\xi_D$. Using $K_\ell'(z)=-K_{\ell-1}(z)-(\ell/z)K_\ell(z)$ we find
\begin{equation}
\Lambda=\ln\frac{r_{\ocircle}}{a}+\frac{\bar\rho_s}{\rho_s}\frac{K_0(z)}{zK_1(z)},
\end{equation}
and for $\ell\geq 1$
\begin{equation}
\left(\frac{r_{\ocircle}}{r_{\ocircle,\ell}}\right)^{2\ell}=\frac{(w_\ell+\ell)\rho_s-\ell\bar\rho_s}{(w_\ell+\ell)\rho_s+\ell\bar\rho_s},\label{eq:rol}
\end{equation}
where $w_\ell=zK_{\ell-1}(z)/K_\ell(z)$.

We are primarily interested in the limit $r_{\ocircle}\gg\xi_D$, where the charges outside the disk screen the potential over a distance small compared with the radius of the disk. Using the large-$z$ behavior of large-argument expansion $K_\ell(z)\simeq\sqrt{\pi/(2z)}e^{-z}$ we find for finite $\ell$ that
\begin{equation}
\begin{aligned}
\Lambda&\simeq\ln\frac{r_{\ocircle}}{a}+\frac{\bar\rho_s}{\rho_s}\frac{\xi_D}{r_{\ocircle}},\\
r_{\ocircle,\ell \geq 1}&\simeq r_{\ocircle}+\frac{\bar\rho_s}{\rho_s}\xi_D.
\end{aligned}
\end{equation}
To leading order in $\xi_D/r_{\ocircle}$ we thus recover the Dirichlet Green's function for a disk, which vanishes at $r_{\ocircle}$.

In the opposite limit $r_{\ocircle}\ll\xi_D$, screening is ineffective on the scale of the disk. Using $K_0(z)\simeq\ln(2e^{-\gamma}/z)$ and $K_\ell(z)\simeq 2^{\ell-1}(\ell-1)!z^{-\ell}$ for $\ell\geq1$, where $\gamma$ is the Euler-Mascheroni constant, we find
\begin{equation}
\Lambda\simeq\ln\frac{r_\ocircle}{a}+\frac{\bar\rho_s}{\rho_s}\ln\frac{2e^{-\gamma}\xi_D}{r_\ocircle},
\end{equation}
while $w_1\simeq z^2\ln(2e^{-\gamma}/z)$ and $w_{\ell\geq2}\simeq z^2/[2(\ell-1)]$. Taking $t\to\infty$ at fixed $r_\ocircle$, both $w_\ell$ and $(\rho_s-\bar\rho_s)/\rho_s$ vanish. From Eq.~\eqref{eq:rol} we then have $r_{\ocircle,\ell}\to\infty$, so that the boundary corrections for $\ell\geq1$ vanish, and $\Lambda\simeq\ln(2e^{-\gamma}\xi_D/a)$ becomes independent of $r_\ocircle$ to leading order.

\subsection{Charge contribution to the NCMI}
To obtain the NCMI $I(N_A:C|B)=H(N_A|B)$ for $ABC$ being the whole system, we sum $G_{|B}(\mathbf{x},\mathbf{y})$ over charge fluctuations in $A$ in the exponent of Eq.~\eqref{eq:PAB}. Collecting the $N_A$-dependent term, the conditional distribution of the charge reads
\begin{equation}
p_{N_A|B}(N_A|b)\propto w_A(N_A)e^{-(\Lambda/4\pi\bar\rho_s)[N_A-\bar{N}_A(b)]^2}.
\label{eq:PNA}
\end{equation}
Here $w_A(N_A)$ is proportional to the unconditional distribution over the total charge in $A$ (microscopically, it is binomial at late times). The mean $\bar{N}_A(b)=N_A(0)-(2\pi/\Lambda)\sum_{\mathbf y\in B}G_{|B}(\mathbf 0,\mathbf y)\delta n_\mathbf{y}$ depends on the particular charges observed in $B$. The inverse variance of the Gaussian term, $\Lambda/(2\pi\bar\rho_s)$, has a simple meaning: it is the Coulomb energy cost of moving a unit charge from $A$ across $B$ to $C$. The larger the observed region, the greater this cost, and hence the more sharply the charge of $A$ is determined by the state of $B$. 

As long as $p_{N_A|B}(N_A|b)$ is spread over several charge values it is safe to use a Gaussian approximation for $w_A(N_A)$ with variance $\chi|A|$. To match behavior at late times, at half filling we have $\chi=1/4$. With $w_A(N_A)$ Gaussian the conditional distribution $p_{N_A|B}(N_A|b)$ is Gaussian and we find the conditional entropy in Eq.~\eqref{eq:HNAB}
\begin{align}
    H(N_A|B) = \log_2\sqrt{2\pi e} - \log_2\sqrt{\frac{\Lambda}{2\pi\bar\rho_s}+\frac{1}{\chi|A|}}\label{eq:HNABapp}
\end{align}
When $C$ is the rest of the system, the total charge fixes $N_A$ once both $B$ and $C$ are observed, so $H(N_A|BC)=0$ and Eq.~\eqref{eq:HNABapp} is the NCMI $I(N_A:C|B)$. Since $\Lambda\approx\ln(r_{\ocircle}/a)$ the NCMI decays very slowly with the size of the buffer $r_{\ocircle}$. 

\subsection{Dipole contribution to the SCMI}
We now consider SCMI. For fixed configurations $b,c$ and particle number $N_A=n$, the SCMI is the average relative entropy between $q(a)=p_{A|BCN_A}(a|bcN_A)$ and $q'(a)=p_{A|BN_A}(a|bN_A)$
\begin{equation}
I(A:C|BN_A)=\mathbb E_{b,c,n}\big[D(q\|q')\big],
\end{equation}
where the relative entropy between two probability distributions $q$ and $q'$ is defined in bits as $D(q\|q')=\sum_a q(a)\log_2\frac{q(a)}{q'(a)}$. Unlike $p_{N_A|B}(N_A|B)$, neither $p_{A|BCN_A}(a|bcN_A)$ nor $p_{A|BN_A}(a|bN_A)$ becomes `sharp' (i.e. concentrated on a particular $a$) for large $B$ and $C$ since the arrangement of charges within $A$ is never fixed by its surroundings. The SCMI instead measure how much information about these arrangements is gained by additionally observing $C$.

In the Gaussian theory and for large buffers, we expect the change in the conditional distribution upon observing $C$ to be small. It is then convenient to expand the relative entropy in the log-likelihood ratio $X(a)=\ln[q(a)/q'(a)]$. Since $\langle e^X\rangle_{q'}=1$ by normalization, expanding to second order gives $\langle X\rangle_{q'}\simeq-\langle X^2\rangle_{q'}/2$. To the same order we thus have
\begin{equation}
D(q\|q')=\frac{\langle Xe^X\rangle_{q'}}{\ln2}\simeq\frac{1}{2\ln2}\text{Var}_{q'}(X).
\label{eq:KLexpansion}
\end{equation}

We therefore need to determine how the log-likelihood ratio varies between different configurations of $A$ with the same particle number. From Eq.~\eqref{eq:PAB} we have
\begin{align}
X(a)={}&-\frac{1}{2\bar\rho_s}\sum_{\mathbf x,\mathbf y\in A}\delta n_{\mathbf x}\Delta G(\mathbf x,\mathbf y)\delta n_{\mathbf y}\notag\\
&-\frac{1}{\bar\rho_s}\sum_{\mathbf x\in A}\delta n_{\mathbf x}\Delta\Phi(\mathbf x)+\text{const.},\label{eq:logdiff}
\end{align}
where the constant is independent of the configuration $a$ of $A$. The first term on the right-hand side comes from the change in the interactions between charges in $A$ with $\Delta G=G_{|BC}-G_{|B}$, where $G_{|BC}$ denotes the Green's function in which $BC$ is observed. The second term arises from the change in the potential generated by the observed charges, and $\Delta\Phi(\mathbf x)=\sum_{\mathbf y\in B}\Delta G(\mathbf x,\mathbf y)\delta n_{\mathbf y}+\sum_{\mathbf y\in C}G_{BC}(\mathbf x,\mathbf y)\delta n_{\mathbf y}$. Note that the bare Coulomb interaction cancels in $\Delta G$, so both $\Delta G$ and $\Delta\Phi$ are governed by the boundary terms and vary slowly across $A$. This allows us to organize Eq.~\eqref{eq:logdiff} in a multipole expansion by expanding them around the origin.

Introducing the multipole moments $Q_{A,\ell}=\sum_{\mathbf x\in A}|\mathbf x|^\ell e^{i\ell\theta_{\mathbf x}}\delta n_{\mathbf x}$ and using the angular expansion of the Green's function derived above, we find
\begin{align}
&-\frac{1}{2\bar\rho_s}\sum_{\mathbf x,\mathbf y\in A}\delta n_{\mathbf x}\Delta G(\mathbf x,\mathbf y)\delta n_{\mathbf y}\\
&=-\frac{1}{4\pi\bar\rho_s}\sum_{\ell\geq1}\frac{|Q_{A,\ell}|^2}{\ell}\bigg(\frac{1}{r_{\ocircle,\ell}^{2\ell}}-\frac{1}{r_{C,\ell}^{2\ell}}\bigg)+\text{const.},\notag
\end{align}
where we have introduced $r_{C,\ell}$ which is defined analogously to $r_{\ocircle,\ell}$ but in terms of the outer radius $r_C$ of $C$ rather than the outer radius $r_{\ocircle}$ of $B$. We are mostly concerned with $r_{C,\ell} \sim L$ so that the second term in parentheses can be neglected. The constant term above denotes the monopole contribution since $Q_{A,0}=N_A-N_A(0)$ is fixed. For $A$ of fixed linear size $l_A$ and $r_{\ocircle} \gg l_A,\xi_D$, the contribution of the $\ell$th multipole is of order $(l_A/r_\ocircle)^{2\ell}$.

Similarly, expanding $\Delta\Phi(\mathbf x)$ about the origin, the constant term couples only to the monopole moment and can again be dropped. The first-order spatial derivative couples to the dipole moment $\mathbf d_A(a)=\sum_{\mathbf x\in A}\mathbf x\,\delta n_{\mathbf x}$, with $|\mathbf d_A|^2=|Q_{A,1}|^2$. Retaining the dipole contributions to both terms in Eq.~\eqref{eq:logdiff} gives
\begin{equation}
\ln\frac{p_{A|BCN_A}(a|bcN_A)}{p_{A|BN_A}(a|bN_A)}\simeq\mathbf E_c\cdot\mathbf d_A(a)-\frac{\epsilon}{2}|\mathbf d_A(a)|^2+\text{const.},\label{eq:dipolelog}
\end{equation}
where $\mathbf E_c=-\nabla\Delta\Phi(\mathbf 0)/\bar\rho_s$ is the change of the field at $A$ upon observing $C$, and $\epsilon=\frac{1}{2\pi\bar\rho_s}\big(r_{\ocircle,1}^{-2}-r_{C,1}^{-2}\big)$.

To determine which of the two contributions in Eq.~\eqref{eq:dipolelog} dominates at large $r_{\ocircle}$, we need to estimate the typical magnitude of $\mathbf E_c$. In the Gaussian approximation for the charges in $C$, fluctuations of $\mathbf E_c$ are Gaussian since the field is linear in these charges. By rotational symmetry the two components of the fluctuating field are uncorrelated and have the same variance $\sigma_E^2$.

We can determine this variance from the consistency condition $\mathbb E_{c|b,N_A}[q(a)/q'(a)]=1$, which holds for every configuration $a$. Exponentiating Eq.~\eqref{eq:dipolelog} and averaging over the Gaussian field fluctuations generates a contribution $\sigma_E^2|\mathbf d_A|^2/2$ to the exponent. Since the result must be independent of $a$, this contribution must cancel the quadratic term in Eq.~\eqref{eq:dipolelog}. To leading order we thus find
\begin{equation}
\sigma_E^2\simeq\epsilon=\frac{1}{2\pi\bar\rho_s}\left(\frac{1}{r_{\ocircle,1}^2}-\frac{1}{r_{C,1}^2}\right).
\label{eq:fieldvariance}
\end{equation}

We thus see that the typical magnitude of $\mathbf E_c$ is of order $\sqrt{\epsilon}\sim r_{\ocircle}^{-1}$, whereas the quadratic term in Eq.~\eqref{eq:dipolelog} is of order $r_{\ocircle}^{-2}$. The leading contribution to the variance of $X$ therefore comes from the coupling of the dipole moment to the fluctuating field. Using Eq.~\eqref{eq:KLexpansion} and averaging first over $c$ we find
\begin{align}
I(A:C|BN_A)&\simeq\frac{1}{2\ln2}\mathbb E_{b,c,N_A}\big[\text{Var}_{a|b,N_A}(\mathbf E_c\cdot\mathbf d_A)\big]\notag\\
&\simeq\frac{\sigma_E^2}{2\ln2}\mathbb E_{b,N_A}\bigg[\sum_{i=x,y}\text{Var}_{a|b,N_A}(d_{A,i})\bigg].
\end{align}
Denoting the mean square fluctuation of the dipole moment at fixed $B$ and $N_A$ by $\sigma_A^2=\mathbb E_{b,N_A}[\langle|\mathbf d_A|^2\rangle_{a|b,N_A}-|\langle\mathbf d_A\rangle_{a|b,N_A}|^2]$ and substituting Eq.~\eqref{eq:fieldvariance}, we finally obtain
\begin{equation}
I(A:C|BN_A)\simeq\frac{\sigma_A^2}{4\pi\bar\rho_s\ln2}\bigg(\frac{1}{r_{\ocircle,1}^2}-\frac{1}{r_{C,1}^2}\bigg).
\end{equation}
Note that we have made no Gaussian approximation to the distribution of charges within $A$; the Gaussian theory is used to determine the strength of fluctuating field coupled to the dipole. For large buffers we expect $\sigma_A^2$ to approach a finite value determined by local charge fluctuations, $\sigma_A^2\simeq \chi\sum_{\mathbf x\in A}|\mathbf x|^2$. The leading dependence of the SCMI on the size of the buffer is then determined by the dipole contribution to the Green's function.

We note that when $C$ is the rest of the system, as we mainly consider in the main text, we need to modify the Green's function $G_{BC}$. On an $L\times L$ torus, the removal of the uniform mode gives $-\nabla^2G_{|BC}(\mathbf x)=\delta(\mathbf x)-L^{-2}$. By fourfold rotational symmetry the leading correction to the bare Coulomb potential at small distances is proportional to $|\mathbf x|^2$. We then have
\begin{equation}
G_{|BC}(\mathbf x,\mathbf y)=-\frac{1}{2\pi}\ln\frac{|\mathbf x-\mathbf y|}{a}+\frac{|\mathbf x-\mathbf y|^2}{4L^2}+\cdots,
\end{equation}
where we have omitted a constant. Comparing the cross term $-\mathbf x\cdot\mathbf y/(2L^2)$ with the dipole contribution $-\mathbf x\cdot\mathbf y/(2\pi r_{C,1}^2)$ in the angular expansion of the Green's function, we identify $r_{C,1}^{-2}=\pi/L^2$ as used in Eq.~\eqref{eq:SCMI_gaussian} of the main text.

\subsection{Diamond-shaped buffer}

For comparison with our numerical results in the main text we consider the diamond-shaped buffer. For $r\gg\xi_D$ we can again impose a vanishing potential at the boundary, and the resulting two-dimensional Dirichlet Green's function is invariant under conformal maps~\cite{jackson1999classical}. Hence we need to construct a conformal mapping $w=f(z)$ from a disk $|z|<r_\diamond$ to a diamond $|\text{Re}(w)|+|\text{Im}(w)|<r$, and we demand the position of the center and the short-range cutoff $a$ invariant, which corresponds to $f(0)=0$ and $|f'(0)|=1$, respectively. This will fix $r_\diamond$ to be the conformal radius of the diamond.

The map is given by the Schwarz--Christoffel transformation~\cite{schinzinger2003conformal}
\begin{equation}
f(z)=\int_0^z\frac{du}{\sqrt{1-(u/r_\diamond)^4}},
\end{equation}
which takes four points $z=\pm r_\diamond,\pm ir_\diamond$ on a disk to the four corners $w=\pm r,\pm ir$ of the diamond. Requiring $f(r_\diamond)=r$ gives
\begin{equation}
r_\diamond=\frac{4\sqrt{2\pi}}{\Gamma(1/4)^2}\,r\simeq0.763\,r.
\end{equation}

Near the center $f(z)=z+z^5/(10r_\diamond^4)+\cdots$, where the lower-order corrections are absent because of the fourfold symmetry of the diamond. For $\mathbf x,\mathbf y\in A$ we can therefore set $w=z$, up to relative corrections of order $(l_A/r)^4$, and the Green's function of the diamond region is that of a disk of radius $r_\diamond$,
\begin{equation}
G_{|B}(\mathbf x,\mathbf y)\simeq\frac{1}{2\pi}\left[-\ln\frac{|\mathbf x-\mathbf y|}{a}+\ln\frac{r_\diamond}{a}-\frac{\mathbf x\cdot\mathbf y}{r_\diamond^2}+\cdots\right].
\end{equation}
The first term is the bare interaction and does not depend on $B$. The second is the monopole term, which determines the NCMI, and the third is the dipole term, which determines the SCMI. Both involve the same length $r_\diamond$, so our results for the disk apply to the diamond with $r_\ocircle$ and $r_{\ocircle,1}$ replaced by $r_\diamond$.

\subsection{NCMI for extremely large buffers}
We finally derive the asymptotic decay of the NCMI in Eq.~\eqref{eq:Hlarge} at fixed $t>t_c$ and extremely large $r$. Keeping only the monopole contribution in Eq.~\eqref{eq:PAB} and completing the square recovers Eq.~\eqref{eq:PNA},
\begin{equation}
p_{N_A|B}(N_A|b)\propto w_A(N_A)\,e^{-[N_A-\bar N_A(b)]^2\Lambda/(4\pi\bar\rho_s)},
\end{equation}
where $\bar N_A(b)=N_A(0)-(2\pi/\Lambda)\sum_{\mathbf y\in B}G_{|B}(\mathbf 0,\mathbf y)\delta n_{\mathbf y}$. Since $p_{N_A|B}$ depends on $B$ only through $\bar N_A(b)$, the NCMI with $C$ the complement of $AB$ is
\begin{equation}
I(N_A:C|B)=\int d\bar N_A\,p(\bar N_A)\,H(N_A|\bar N_A).
\end{equation}

To determine the distribution of $\bar N_A$, it is helpful to express the deviation of $\bar N_A$ from the actual charge $N_A$ in terms of the currents. Using the continuity equation $\delta n_{\mathbf y}=-\nabla\cdot\mathbf J_{\mathbf y}$ and summing by parts give
\begin{align}
\bar N_A={}&N_A(0)-\frac{2\pi}{\Lambda}\Big[\sum_{\mathbf y\in B}\mathbf J_{\mathbf y}\cdot\nabla_{\mathbf y}G_{|B}(\mathbf 0,\mathbf y)\nonumber\\
&-\delta N_A\,G_{|B}\big|_{\partial A}+(\delta N_A+\delta N_B)\,G_{|B}\big|_{r_\ocircle}\Big]\nonumber\\
\simeq{}&N_A-\frac{2\pi}{\Lambda}\sum_{\mathbf y\in B}\mathbf J_{\mathbf y}\cdot\nabla_{\mathbf y}G_{|B}(\mathbf 0,\mathbf y),
\end{align}
where we have used $G_{|B}|_{\partial A}\simeq \Lambda/(2\pi)$ and $G_{|B}|_{r_\ocircle}\simeq 0$ at $r_\ocircle\gg \xi_D$. At large distances beyond $\xi_D$ the currents have zero mean and their variances are characterized by the conditional stiffness $\bar\rho_s$, so $\bar N_A-N_A$ is approximated by the weighted sum of independent Gaussian variables. Using $|\nabla_{\mathbf y}G_{|B}(\mathbf 0,\mathbf y)|\simeq1/(2\pi|\mathbf y|)$, we thus find to leading order in $\xi_D/r_\ocircle$, $p_{\bar N_A|N_A}$ is Gaussian with
\begin{align}
\langle\bar N_A\rangle_{\bar N_A|N_A}&\simeq N_A,\\
\operatorname{Var}(\bar N_A|N_A)&\simeq\big(\frac{2\pi}{\Lambda}\big)^2\bar\rho_s\sum_{\mathbf y}|\nabla_{\mathbf y}G_{|B}(\mathbf 0,\mathbf y)|^2\simeq\frac{2\pi\bar\rho_s}{\Lambda}.
\end{align}
Summing $p_{\bar N_A|N_A}$ over $N_A$ we obtain
\begin{equation}
p(\bar N_A)\simeq\sum_{N_A}p_{N_A}(N_A)\frac{1}{2\pi}\sqrt{\frac{\Lambda}{\bar\rho_s}}\,e^{-(\bar N_A-N_A)^2\Lambda/(4\pi\bar\rho_s)},
\end{equation}
where the unconditional distribution $p_{N_A}(n)$ does not depend on buffer. For large $\Lambda/\bar\rho_s$ this consists of narrow peaks at integer $\bar N_A$, one for each charge sector.

We can now evaluate the NCMI. For $\Lambda/\bar\rho_s\gg1$ and $\bar N_A$ between $n$ and $n+1$, only these two charge sectors contribute appreciably to the conditional entropy. Writing $\bar N_A=n+1/2+(2\pi\bar\rho_s/\Lambda)u$, their relative probability is
\begin{equation}
\frac{p_{N_A|B}(n+1|b)}{p_{N_A|B}(n|b)}=e^{u+\ell_n},\ \  \ell_n=\ln\frac{w_A(n+1)}{w_A(n)}.
\end{equation}
The conditional entropy then reduces to the binary entropy $h(u+\ell_n)$, where $h(v)$ denotes the entropy in bits of two outcomes with relative probability $e^v$. Keeping the corresponding two peaks in $p(\bar N_A)$, we find
\begin{align}
I(&N_A:C|B)\simeq{}\sqrt{\frac{\bar\rho_s}{\Lambda}}e^{-\Lambda/(16\pi\bar\rho_s)}\sum_n\int du\,e^{-\pi\bar\rho_s u^2/\Lambda}\nonumber\\
&\times\Big[p_{N_A}(n)e^{-u/2}+p_{N_A}(n+1)e^{u/2}\Big]h(u+\ell_n),
\end{align}
where the integral runs over $|u|<\Lambda/(4\pi\bar\rho_s)$. Since $h(v)$ decays as $|v|e^{-|v|}$ at large $|v|$, the integrand decays exponentially in $|u|$ even as $\Lambda\to\infty$. The integral is therefore dominated by $|u|\lesssim O(1)$ and approaches a constant independent of the buffer size. Using $\Lambda\simeq\ln(r_\diamond/a)$ and $r_\diamond\propto r$, we finally recover Eq.~\eqref{eq:Hlarge},
\begin{equation}
I(N_A:C|B)\propto\sqrt{\frac{\bar\rho_s}{\Lambda}}e^{-\Lambda/(16\pi\bar\rho_s)}\propto\frac{1}{r^{1/(16\pi\bar\rho_s)}\sqrt{\ln r}}.
\end{equation}

We thus see that the NCMI is carried by rare configurations of $B$ for which $\bar N_A$ lies within $O(\bar\rho_s/\Lambda)$ of a half-integer. Such configurations leave two neighboring charge sectors comparably likely and contribute an entropy of order unity. The exponential factor above comes from the probability density halfway between two Gaussian peaks, while the additional factor $\sqrt{\bar\rho_s/\Lambda}$ comes from the ratio of the width of this ambiguous window~(with $|u|\lesssim O(1)$) to the width of each peak. For typical configurations of $B$, $\bar N_A$ instead lies within $O(\sqrt{\bar\rho_s/\Lambda})$ of an integer and the conditional entropy is exponentially smaller.

\section{Fidelity bounds on NCMI}\label{app:bounds}

In Sec.~\ref{sec:earlytime} we used bounds on the NCMI, expressed in terms of the $F_B$, to infer statistical properties of current conditioned on charges. Here we derive these bounds (which apply at any time).

We take $C$ to be the complement of $AB$, so that $I(N_A:C|B)=H(N_A|B)$ since the total particle number is fixed. To bound the NCMI we first consider a particular configuration $b$ of $B$ and write $q_n=p(N_A=n|b)$. The NCMI is then the average of the Shannon entropy of this distribution, $\mathbb E_b[H(q)]$.

Since the R\'enyi entropies decrease monotonically with their order, we have $H_2(q)\leq H(q)\leq H_{1/2}(q)$. Using $\sum_n q_n=1$ we find
\begin{align}
H_{1/2}(q)&=\log_2\!\big(1+2\sum_{m<n}\sqrt{q_mq_n}\big),\\
H_2(q)&=-\log_2\!\big(1-2\sum_{m<n}q_mq_n\big).
\end{align}
It follows from $\ln(1+y)\leq y$ for $y>-1$ that
\begin{equation}
\frac{2}{\ln 2}\sum_{m<n}q_mq_n\leq H(q)\leq\frac{2}{\ln 2}\sum_{m<n}\sqrt{q_mq_n}.\label{eq:renyibound}
\end{equation}

Averaging Eq.~\eqref{eq:renyibound} over $b$ gives upper and lower bounds on the NCMI. We now show that both bounds can be expressed in terms of the same quantity. Writing $x_b=\sum_{m<n}\sqrt{q_mq_n}$, we define the charge fidelity
\begin{align}
F_B=\mathbb E_b[x_b]=\mathbb E_b\sum_{k\geq1}\sum_{N_A}\sqrt{p_{N_A|B}(N_A|b)p_{N_A|B}(N_A+k|b)}.
\end{align}
The upper bound in Eq.~\eqref{eq:renyibound} then gives $I(N_A:C|B)\leq 2F_B/\ln2$. For the lower bound, there are $|A|+1$ possible particle numbers and hence $|A|(|A|+1)/2$ distinct pairs. By the Cauchy--Schwarz inequality,
\begin{equation}
x_b^2\leq\frac{|A|(|A|+1)}{2}\sum_{m<n}q_mq_n.
\end{equation}
Averaging over $b$ and using $\mathbb E_b[x_b^2]\geq\mathbb E_b[x_b]^2=F_B^2$, we thus obtain the bounds in Eq.~\eqref{eq:NCMIbounds},
\begin{equation}
\frac{4}{|A|(|A|+1)\ln2}F_B^2\leq I(N_A:C|B)\leq\frac{2}{\ln2}F_B.
\end{equation}

It is useful to relate the charge fidelity to the local fidelity correlator introduced in Ref.~\cite{divi2026local} to characterize strong-to-weak spontaneous symmetry breaking. Consider the joint distribution of $N_A$ and $B$ written as a diagonal density matrix
\begin{equation}
\rho_{N_AB}=\sum_{n,b}p_{N_AB}(N_Ab)|N_Ab\rangle\langle N_Ab|.
\end{equation}
For an operator $O_k=\sum_{N_A=0}^{|A|-k}|N_A+k\rangle\langle N_A|$ that increases the particle number in the register $N_A$ by $k$, the local fidelity correlator is
\begin{align}
F(&\,\rho_{N_AB},O_k\rho_{N_AB}O_k^\dagger)\notag \\
&=\sum_{N_A,b}\sqrt{p_{N_AB}(N_Ab)p_{N_AB}(N_A+k,b)}\notag\\
&=\mathbb E_b\sum_{N_A}\sqrt{p_{N_A|B}(N_A|b)p_{N_A|B}(N_A+k|b)}.
\end{align}
Thus $F_B$ is the sum of these correlators over $k\geq1$. In Refs.~\cite{divi2026local,liu2026local,zhang2026local} it was shown that for strongly symmetric quantum states the CMI is bounded from below by the square of a local fidelity correlator up to a numerical constant. Here, by isolating the contribution to the CMI from fluctuations in the particle number, we obtain both upper and lower bounds in terms of the charge fidelity. In particular, for fixed $A$, the NCMI vanishes in the limit of large buffers if and only if the charge fidelity vanishes.

\section{Details on MPS simulations}\label{app:mps}

In this Appendix we provide additional details on the matrix-product state computations used in Section~\ref{sec:1dnumerics} for the SSEP and ASEP in one dimension. We follow the approach for calculating the CMI from an MPS representation introduced in Ref.~\cite{lloyd2025diverging}. We represent the probability distribution $p(n)$ over particle configurations $n=\{n_x\}$, $n_x\in\{0,1\}$, of the infinite chain at time $t$ as a translationally invariant infinite matrix-product state (iMPS) with a two-site unit cell,
\begin{equation}
  p(n) \propto \cdots\, \Gamma_1^{n_{2k-1}} \Lambda_1\, \Gamma_2^{n_{2k}} \Lambda_2\, \Gamma_1^{n_{2k+1}} \Lambda_1 \cdots ,
\end{equation}
with site tensors $\Gamma_s^{n_x}$ ($\chi_{\rm MPS} \times \chi_{\rm MPS}$ matrices for each $n_x$) on odd ($s=1$) and even ($s=2$) sites, and diagonal bond matrices $\Lambda_s$.
The two-site cell matches the brickwork structure of the dynamics.
The N\'eel initial state, with particles on even sites, is a product state with bond dimension $\chi_{\rm MPS} = 1$.
\begin{figure*}
   \centering
   \includegraphics[width=0.95\linewidth]{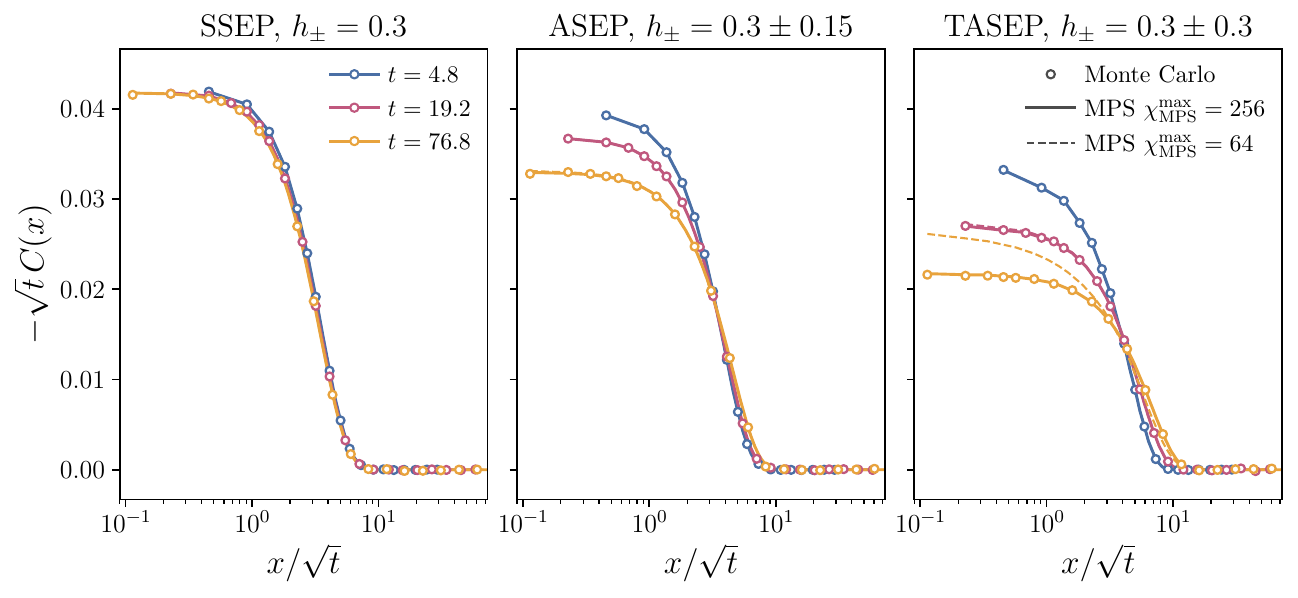}
   \caption{Connected density-density correlator $C(x)$, computed via the MPS (lines) and unconditional Monte Carlo (points, 72000 samples), for the SSEP ($h_\pm=0.3$), ASEP ($h_\pm=0.3\pm0.15$) and TASEP ($h_\pm=0.3\pm0.3$). We show data for three times $t\in \{4.8, 19.2, 76.8\}$, i.e.\ $\tau\in\{16,64,256\}$ steps, and two maximum bond dimensions $\chi_{\rm MPS}^{\max}\in \{64, 256\}$.}
   \label{fig:MPSvMC}
\end{figure*}
All marginals of the infinite chain follow from the classical transfer matrix of one unit cell, in which the physical indices are summed over,
\begin{equation}
  E = \sum_{n_{2k-1}, n_{2k}} \Gamma_1^{n_{2k-1}} \Lambda_1\, \Gamma_2^{n_{2k}} \Lambda_2,
\end{equation}
and without loss of generality we take the leading eigenvalue $e_0=1$. The left and right leading eigenvectors are $\langle v_L|$ and $|v_R\rangle$, normalized so that $\langle v_L | v_R \rangle = 1$. Local marginals are then obtained by sandwiching the corresponding tensors between $\langle v_L|$ and $|v_R\rangle$, with all sites outside the block summed over.

\subsection{Time evolution}

The dynamics is the brickwork circuit of Sec.~\ref{sec:models}: in each time step a two-site stochastic gate acts first on all pairs $(2k-1,2k)$, and then on all pairs $(2k,2k+1)$. After $\tau$ steps the time is $t=\bar h \tau$ with $\bar h=\frac{1}{2}(h_++h_-)$. In the basis $(00, 01, 10, 11)$ the gate is
\begin{equation}
  G = \begin{pmatrix}
    1 & 0 & 0 & 0 \\
    0 & 1 - h_- & h_- & 0 \\
    0 & h_+ & 1 - h_+ & 0 \\
    0 & 0 & 0 & 1
  \end{pmatrix},
\end{equation}
so that a particle hops right with probability $h_+$ and left with probability $h_-$, provided the target site is empty. The SSEP has $h_\pm=h$, and TASEP has $h_+=2h$, $h_-=0$. Our numerics use $h=0.3$, with $h_\pm=0.3\pm0.15$ for the ASEP; the relative bias in Fig.~\ref{fig:1d} is $(h_+-h_-)/(h_++h_-)$. In all cases $\bar h=h=0.3$.

Each layer of gates is applied using infinite time-evolving block decimation (iTEBD)~\cite{Vidal2007}, with the unitary gate replaced by $G$, and after each layer the MPS bonds are truncated to a maximum bond dimension $\chi_{\rm MPS}^{\max}$. To verify the accuracy of the MPS we check convergence in $\chi_{\rm MPS}^{\max}$, comparing the connected density-density correlator $C(x) = \langle n_0 n_x\rangle-\langle n_0\rangle\langle n_x\rangle$ obtained from the MPS with that obtained from standard Monte Carlo sampling of the dynamics. The data are shown in Fig.~\ref{fig:MPSvMC}. For three different times $t\in \{4.8, 19.2, 76.8\}$ (i.e.\ $\tau\in\{16,64,256\}$ steps) we compare the MPS predictions at bond dimensions $\chi_{\rm MPS}^{\max} = 64, 256$ (lines) with the MC data (points). The largest deviations are seen for the TASEP, where $\chi_{\rm MPS}^{\max} = 64$ visibly fails to reproduce the correlations while $\chi_{\rm MPS}^{\max} = 256$ is sufficiently accurate. In the main text we use  bond dimension $256$ for the MPS data, except for TASEP where we use a bond dimension of $384$.

\subsection{Conditional mutual information}

We compute the CMI in the geometry $ABC$, with $B$ a buffer of $r$ sites and $A$ and $C$ each a single site. We estimate the CMI of the MPS using the following algorithm~\cite{lloyd2025diverging}. We first sample configurations $b$ of $B$ exactly from $p_B(b)$ using the perfect-sampling algorithm for MPS~\cite{Ferris2012}. Write $M^{n_x} = \Gamma_s^{n_x}\Lambda_s$ for the site matrix on the appropriate sublattice.
The marginal probability of the first $k$ buffer sites $b_1 \dots b_k$ is
\begin{equation}
  p_B(b_1 \dots b_k) = \langle v_L |\, M^{b_1} \cdots M^{b_k}\, | v_R \rangle .
\end{equation}
The configuration is generated site by site from the chain rule,
\begin{gather}
  p_B(b) = \prod_{k=1}^{r} p_B(b_k | b_1 \dots b_{k-1}),
  \\
  p_B(b_k | b_1 \dots b_{k-1}) = \frac{p_B(b_1 \dots b_k)}{p_B(b_1 \dots b_{k-1})} \nonumber.
\end{gather}
For a given sample $b$, the joint conditional distribution of $A$ and $C$ follows from the same contraction with their indices left open,
\begin{equation}\label{eq:app_conditional}
  p_{AC|B}(ac | b) = \frac{\langle v_L |\, M^{a}\, M^{b_1} \cdots M^{b_{r}}\, M^{c}\, | v_R \rangle}{p_B(b)}.
\end{equation}
The CMI is then
\begin{equation}
    I(A:C|B) = \mathbb{E}_{b\sim p_B}\big[I(A:C|B=b)\big],
\end{equation}
where $I(A:C|B=b)$ is the mutual information of the conditional distribution in Eq.~\eqref{eq:app_conditional}. To compute the Markov lengths in Fig.~\ref{fig:1d} we draw 40000 samples $b$ for each $r$. The Markov length is extracted from an exponential fit $I(A:C|B) \propto e^{-r/\xi_M}$ in the window $6\tau \leq r \leq 10\tau$, i.e.\ just outside the light cone. The error bars in Fig.~\ref{fig:1d} are obtained by splitting the dataset into four independent sets of 10000 samples each and taking the standard error of the Markov length over the four sets.

\newpage


\begin{thebibliography}{68}%
\makeatletter
\providecommand \@ifxundefined [1]{%
 \@ifx{#1\undefined}
}%
\providecommand \@ifnum [1]{%
 \ifnum #1\expandafter \@firstoftwo
 \else \expandafter \@secondoftwo
 \fi
}%
\providecommand \@ifx [1]{%
 \ifx #1\expandafter \@firstoftwo
 \else \expandafter \@secondoftwo
 \fi
}%
\providecommand \natexlab [1]{#1}%
\providecommand \enquote  [1]{``#1''}%
\providecommand \bibnamefont  [1]{#1}%
\providecommand \bibfnamefont [1]{#1}%
\providecommand \citenamefont [1]{#1}%
\providecommand \href@noop [0]{\@secondoftwo}%
\providecommand \href [0]{\begingroup \@sanitize@url \@href}%
\providecommand \@href[1]{\@@startlink{#1}\@@href}%
\providecommand \@@href[1]{\endgroup#1\@@endlink}%
\providecommand \@sanitize@url [0]{\catcode `\\12\catcode `\$12\catcode
  `\&12\catcode `\#12\catcode `\^12\catcode `\_12\catcode `\%12\relax}%
\providecommand \@@startlink[1]{}%
\providecommand \@@endlink[0]{}%
\providecommand \url  [0]{\begingroup\@sanitize@url \@url }%
\providecommand \@url [1]{\endgroup\@href {#1}{\urlprefix }}%
\providecommand \urlprefix  [0]{URL }%
\providecommand \Eprint [0]{\href }%
\providecommand \doibase [0]{https://doi.org/}%
\providecommand \selectlanguage [0]{\@gobble}%
\providecommand \bibinfo  [0]{\@secondoftwo}%
\providecommand \bibfield  [0]{\@secondoftwo}%
\providecommand \translation [1]{[#1]}%
\providecommand \BibitemOpen [0]{}%
\providecommand \bibitemStop [0]{}%
\providecommand \bibitemNoStop [0]{.\EOS\space}%
\providecommand \EOS [0]{\spacefactor3000\relax}%
\providecommand \BibitemShut  [1]{\csname bibitem#1\endcsname}%
\let\auto@bib@innerbib\@empty
\bibitem [{\citenamefont {Chaikin}\ and\ \citenamefont
  {Lubensky}(1995)}]{chaikin1995principles}%
  \BibitemOpen
  \bibfield  {author} {\bibinfo {author} {\bibfnamefont {P.~M.}\ \bibnamefont
  {Chaikin}}\ and\ \bibinfo {author} {\bibfnamefont {T.~C.}\ \bibnamefont
  {Lubensky}},\ }\href {https://doi.org/10.1017/CBO9780511813467} {\emph
  {\bibinfo {title} {Principles of Condensed Matter Physics}}}\ (\bibinfo
  {publisher} {Cambridge University Press},\ \bibinfo {address} {Cambridge},\
  \bibinfo {year} {1995})\BibitemShut {NoStop}%
\bibitem [{\citenamefont {Coser}\ and\ \citenamefont
  {P{\'{e}}rez-Garc{\'{i}}a}(2019)}]{coser2019classification}%
  \BibitemOpen
  \bibfield  {author} {\bibinfo {author} {\bibfnamefont {A.}~\bibnamefont
  {Coser}}\ and\ \bibinfo {author} {\bibfnamefont {D.}~\bibnamefont
  {P{\'{e}}rez-Garc{\'{i}}a}},\ }\bibfield  {title} {\bibinfo {title}
  {Classification of phases for mixed states via fast dissipative evolution},\
  }\href {https://doi.org/10.22331/q-2019-08-12-174} {\bibfield  {journal}
  {\bibinfo  {journal} {Quantum}\ }\textbf {\bibinfo {volume} {3}},\ \bibinfo
  {pages} {174} (\bibinfo {year} {2019})}\BibitemShut {NoStop}%
\bibitem [{\citenamefont {Rakovszky}\ \emph {et~al.}(2024)\citenamefont
  {Rakovszky}, \citenamefont {Gopalakrishnan},\ and\ \citenamefont {von
  Keyserlingk}}]{rakovszky2024defining}%
  \BibitemOpen
  \bibfield  {author} {\bibinfo {author} {\bibfnamefont {T.}~\bibnamefont
  {Rakovszky}}, \bibinfo {author} {\bibfnamefont {S.}~\bibnamefont
  {Gopalakrishnan}},\ and\ \bibinfo {author} {\bibfnamefont {C.}~\bibnamefont
  {von Keyserlingk}},\ }\bibfield  {title} {\bibinfo {title} {Defining stable
  phases of open quantum systems},\ }\href
  {https://doi.org/10.1103/PhysRevX.14.041031} {\bibfield  {journal} {\bibinfo
  {journal} {Phys. Rev. X}\ }\textbf {\bibinfo {volume} {14}},\ \bibinfo
  {pages} {041031} (\bibinfo {year} {2024})}\BibitemShut {NoStop}%
\bibitem [{\citenamefont {Sang}\ and\ \citenamefont
  {Hsieh}(2025)}]{sang2025stability}%
  \BibitemOpen
  \bibfield  {author} {\bibinfo {author} {\bibfnamefont {S.}~\bibnamefont
  {Sang}}\ and\ \bibinfo {author} {\bibfnamefont {T.~H.}\ \bibnamefont
  {Hsieh}},\ }\bibfield  {title} {\bibinfo {title} {Stability of mixed-state
  quantum phases via finite {Markov} length},\ }\href
  {https://doi.org/10.1103/PhysRevLett.134.070403} {\bibfield  {journal}
  {\bibinfo  {journal} {Phys. Rev. Lett.}\ }\textbf {\bibinfo {volume} {134}},\
  \bibinfo {pages} {070403} (\bibinfo {year} {2025})}\BibitemShut {NoStop}%
\bibitem [{\citenamefont {Sang}\ \emph {et~al.}(2025)\citenamefont {Sang},
  \citenamefont {Lessa}, \citenamefont {Mong}, \citenamefont {Grover},
  \citenamefont {Wang},\ and\ \citenamefont {Hsieh}}]{sang2025mixed}%
  \BibitemOpen
  \bibfield  {author} {\bibinfo {author} {\bibfnamefont {S.}~\bibnamefont
  {Sang}}, \bibinfo {author} {\bibfnamefont {L.~A.}\ \bibnamefont {Lessa}},
  \bibinfo {author} {\bibfnamefont {R.~S.~K.}\ \bibnamefont {Mong}}, \bibinfo
  {author} {\bibfnamefont {T.}~\bibnamefont {Grover}}, \bibinfo {author}
  {\bibfnamefont {C.}~\bibnamefont {Wang}},\ and\ \bibinfo {author}
  {\bibfnamefont {T.~H.}\ \bibnamefont {Hsieh}},\ }\href
  {https://arxiv.org/abs/2507.02292} {\bibinfo {title} {Mixed-state phases from
  local reversibility}} (\bibinfo {year} {2025}),\ \Eprint
  {https://arxiv.org/abs/2507.02292} {arXiv:2507.02292 [quant-ph]} \BibitemShut
  {NoStop}%
\bibitem [{\citenamefont {Clifford}\ and\ \citenamefont
  {Hammersley}(1971)}]{clifford1971markov}%
  \BibitemOpen
  \bibfield  {author} {\bibinfo {author} {\bibfnamefont {P.}~\bibnamefont
  {Clifford}}\ and\ \bibinfo {author} {\bibfnamefont {J.~M.}\ \bibnamefont
  {Hammersley}},\ }\bibfield  {title} {\bibinfo {title} {{Markov} fields on
  finite graphs and lattices}} (\bibinfo {year} {1971}),\ \bibinfo {note}
  {unpublished}\BibitemShut {NoStop}%
\bibitem [{\citenamefont {Lessa}\ \emph {et~al.}(2025)\citenamefont {Lessa},
  \citenamefont {Ma}, \citenamefont {Zhang}, \citenamefont {Bi}, \citenamefont
  {Cheng},\ and\ \citenamefont {Wang}}]{lessa2025strong}%
  \BibitemOpen
  \bibfield  {author} {\bibinfo {author} {\bibfnamefont {L.~A.}\ \bibnamefont
  {Lessa}}, \bibinfo {author} {\bibfnamefont {R.}~\bibnamefont {Ma}}, \bibinfo
  {author} {\bibfnamefont {J.-H.}\ \bibnamefont {Zhang}}, \bibinfo {author}
  {\bibfnamefont {Z.}~\bibnamefont {Bi}}, \bibinfo {author} {\bibfnamefont
  {M.}~\bibnamefont {Cheng}},\ and\ \bibinfo {author} {\bibfnamefont
  {C.}~\bibnamefont {Wang}},\ }\bibfield  {title} {\bibinfo {title}
  {Strong-to-weak spontaneous symmetry breaking in mixed quantum states},\
  }\href {https://doi.org/10.1103/PRXQuantum.6.010344} {\bibfield  {journal}
  {\bibinfo  {journal} {PRX Quantum}\ }\textbf {\bibinfo {volume} {6}},\
  \bibinfo {pages} {010344} (\bibinfo {year} {2025})}\BibitemShut {NoStop}%
\bibitem [{\citenamefont {Kumar}\ \emph {et~al.}(2026)\citenamefont {Kumar},
  \citenamefont {Zou}, \citenamefont {Negari}, \citenamefont {Melko},\ and\
  \citenamefont {Hsieh}}]{kumar2026unlearnable}%
  \BibitemOpen
  \bibfield  {author} {\bibinfo {author} {\bibfnamefont {T.~A.}\ \bibnamefont
  {Kumar}}, \bibinfo {author} {\bibfnamefont {Y.}~\bibnamefont {Zou}}, \bibinfo
  {author} {\bibfnamefont {A.-R.}\ \bibnamefont {Negari}}, \bibinfo {author}
  {\bibfnamefont {R.~G.}\ \bibnamefont {Melko}},\ and\ \bibinfo {author}
  {\bibfnamefont {T.~H.}\ \bibnamefont {Hsieh}},\ }\href
  {https://arxiv.org/abs/2602.11262} {\bibinfo {title} {Unlearnable phases of
  matter}} (\bibinfo {year} {2026}),\ \Eprint
  {https://arxiv.org/abs/2602.11262} {arXiv:2602.11262 [cond-mat.dis-nn]}
  \BibitemShut {NoStop}%
\bibitem [{\citenamefont {Hu}\ \emph {et~al.}(2026{\natexlab{a}})\citenamefont
  {Hu}, \citenamefont {Kokail}, \citenamefont {Kornjača}, \citenamefont
  {Lopes}, \citenamefont {Gong}, \citenamefont {Wang}, \citenamefont {Gao},\
  and\ \citenamefont {Ostermann}}]{hu2026learning}%
  \BibitemOpen
  \bibfield  {author} {\bibinfo {author} {\bibfnamefont {F.}~\bibnamefont
  {Hu}}, \bibinfo {author} {\bibfnamefont {C.}~\bibnamefont {Kokail}}, \bibinfo
  {author} {\bibfnamefont {M.}~\bibnamefont {Kornjača}}, \bibinfo {author}
  {\bibfnamefont {P.~L.~S.}\ \bibnamefont {Lopes}}, \bibinfo {author}
  {\bibfnamefont {W.}~\bibnamefont {Gong}}, \bibinfo {author} {\bibfnamefont
  {S.-T.}\ \bibnamefont {Wang}}, \bibinfo {author} {\bibfnamefont
  {X.}~\bibnamefont {Gao}},\ and\ \bibinfo {author} {\bibfnamefont
  {S.}~\bibnamefont {Ostermann}},\ }\href {https://arxiv.org/abs/2604.01197}
  {\bibinfo {title} {Learning and generating mixed states prepared by shallow
  channel circuits}} (\bibinfo {year} {2026}{\natexlab{a}}),\ \Eprint
  {https://arxiv.org/abs/2604.01197} {arXiv:2604.01197 [quant-ph]} \BibitemShut
  {NoStop}%
\bibitem [{\citenamefont {Hu}\ \emph {et~al.}(2026{\natexlab{b}})\citenamefont
  {Hu}, \citenamefont {Liu}, \citenamefont {Zhang},\ and\ \citenamefont
  {Gao}}]{hu2026local}%
  \BibitemOpen
  \bibfield  {author} {\bibinfo {author} {\bibfnamefont {F.}~\bibnamefont
  {Hu}}, \bibinfo {author} {\bibfnamefont {G.}~\bibnamefont {Liu}}, \bibinfo
  {author} {\bibfnamefont {Y.~F.}\ \bibnamefont {Zhang}},\ and\ \bibinfo
  {author} {\bibfnamefont {X.}~\bibnamefont {Gao}},\ }\href
  {https://arxiv.org/abs/2508.06614} {\bibinfo {title} {Local diffusion models
  and phases of data distributions}} (\bibinfo {year} {2026}{\natexlab{b}}),\
  \Eprint {https://arxiv.org/abs/2508.06614} {arXiv:2508.06614 [cs.LG]}
  \BibitemShut {NoStop}%
\bibitem [{\citenamefont {Chen}\ and\ \citenamefont
  {Grover}(2026{\natexlab{a}})}]{chen2026nonperturbative}%
  \BibitemOpen
  \bibfield  {author} {\bibinfo {author} {\bibfnamefont {Y.-H.}\ \bibnamefont
  {Chen}}\ and\ \bibinfo {author} {\bibfnamefont {T.}~\bibnamefont {Grover}},\
  }\href {https://arxiv.org/abs/2602.04961} {\bibinfo {title} {Non-perturbative
  constraints on stability and renormalization group flows in nonequilibrium
  matter}} (\bibinfo {year} {2026}{\natexlab{a}}),\ \Eprint
  {https://arxiv.org/abs/2602.04961} {arXiv:2602.04961 [cond-mat.stat-mech]}
  \BibitemShut {NoStop}%
\bibitem [{\citenamefont {Chen}\ and\ \citenamefont
  {Grover}(2026{\natexlab{b}})}]{chen2026local}%
  \BibitemOpen
  \bibfield  {author} {\bibinfo {author} {\bibfnamefont {Y.-H.}\ \bibnamefont
  {Chen}}\ and\ \bibinfo {author} {\bibfnamefont {T.}~\bibnamefont {Grover}},\
  }\bibfield  {title} {\bibinfo {title} {Local reversibility and divergent
  {Markov} length in {$1+1$-D} directed percolation},\ }\href
  {https://doi.org/10.1103/bwqg-3862} {\bibfield  {journal} {\bibinfo
  {journal} {Phys. Rev. Lett.}\ }\textbf {\bibinfo {volume} {137}},\ \bibinfo
  {pages} {110402} (\bibinfo {year} {2026}{\natexlab{b}})}\BibitemShut
  {NoStop}%
\bibitem [{\citenamefont {Chen}\ and\ \citenamefont
  {Grover}(2026{\natexlab{c}})}]{chen2026markov}%
  \BibitemOpen
  \bibfield  {author} {\bibinfo {author} {\bibfnamefont {Y.-H.}\ \bibnamefont
  {Chen}}\ and\ \bibinfo {author} {\bibfnamefont {T.}~\bibnamefont {Grover}},\
  }\href {https://arxiv.org/abs/2610.11235} {\bibinfo {title} {{Markov} length
  can diverge in systems whose universal physics is spatially {Markovian}}}
  (\bibinfo {year} {2026}{\natexlab{c}}),\ \Eprint
  {https://arxiv.org/abs/2610.11235} {arXiv:2610.11235 [cond-mat.stat-mech]}
  \BibitemShut {NoStop}%
\bibitem [{\citenamefont {Hauser}\ \emph {et~al.}(2026)\citenamefont {Hauser},
  \citenamefont {Su}, \citenamefont {Ha}, \citenamefont {Lloyd}, \citenamefont
  {Kiely}, \citenamefont {Vasseur}, \citenamefont {Gopalakrishnan},
  \citenamefont {Xu},\ and\ \citenamefont {Fisher}}]{hauser2026strong}%
  \BibitemOpen
  \bibfield  {author} {\bibinfo {author} {\bibfnamefont {J.}~\bibnamefont
  {Hauser}}, \bibinfo {author} {\bibfnamefont {K.}~\bibnamefont {Su}}, \bibinfo
  {author} {\bibfnamefont {H.}~\bibnamefont {Ha}}, \bibinfo {author}
  {\bibfnamefont {J.}~\bibnamefont {Lloyd}}, \bibinfo {author} {\bibfnamefont
  {T.~G.}\ \bibnamefont {Kiely}}, \bibinfo {author} {\bibfnamefont
  {R.}~\bibnamefont {Vasseur}}, \bibinfo {author} {\bibfnamefont
  {S.}~\bibnamefont {Gopalakrishnan}}, \bibinfo {author} {\bibfnamefont
  {C.}~\bibnamefont {Xu}},\ and\ \bibinfo {author} {\bibfnamefont {M.~P.~A.}\
  \bibnamefont {Fisher}},\ }\href {https://arxiv.org/abs/2602.16045} {\bibinfo
  {title} {Strong-to-weak symmetry breaking in open quantum systems: From
  discrete particles to continuum hydrodynamics}} (\bibinfo {year} {2026}),\
  \Eprint {https://arxiv.org/abs/2602.16045} {arXiv:2602.16045 [quant-ph]}
  \BibitemShut {NoStop}%
\bibitem [{\citenamefont {Lloyd}\ \emph {et~al.}(2025)\citenamefont {Lloyd},
  \citenamefont {Abanin},\ and\ \citenamefont
  {Gopalakrishnan}}]{lloyd2025diverging}%
  \BibitemOpen
  \bibfield  {author} {\bibinfo {author} {\bibfnamefont {J.}~\bibnamefont
  {Lloyd}}, \bibinfo {author} {\bibfnamefont {D.~A.}\ \bibnamefont {Abanin}},\
  and\ \bibinfo {author} {\bibfnamefont {S.}~\bibnamefont {Gopalakrishnan}},\
  }\href {https://arxiv.org/abs/2508.02567} {\bibinfo {title} {Diverging
  conditional correlation lengths in the approach to high temperature}}
  (\bibinfo {year} {2025}),\ \Eprint {https://arxiv.org/abs/2508.02567}
  {arXiv:2508.02567 [quant-ph]} \BibitemShut {NoStop}%
\bibitem [{\citenamefont {Temkin}\ \emph {et~al.}(2025)\citenamefont {Temkin},
  \citenamefont {Weinstein}, \citenamefont {Fan}, \citenamefont {Podolsky},\
  and\ \citenamefont {Altman}}]{temkin2025charge}%
  \BibitemOpen
  \bibfield  {author} {\bibinfo {author} {\bibfnamefont {V.}~\bibnamefont
  {Temkin}}, \bibinfo {author} {\bibfnamefont {Z.}~\bibnamefont {Weinstein}},
  \bibinfo {author} {\bibfnamefont {R.}~\bibnamefont {Fan}}, \bibinfo {author}
  {\bibfnamefont {D.}~\bibnamefont {Podolsky}},\ and\ \bibinfo {author}
  {\bibfnamefont {E.}~\bibnamefont {Altman}},\ }\href
  {https://arxiv.org/abs/2512.22119} {\bibinfo {title} {Charge-informed quantum
  error correction}} (\bibinfo {year} {2025}),\ \Eprint
  {https://arxiv.org/abs/2512.22119} {arXiv:2512.22119 [quant-ph]} \BibitemShut
  {NoStop}%
\bibitem [{\citenamefont {Vijay}\ and\ \citenamefont
  {Lee}(2026)}]{vijay2026information}%
  \BibitemOpen
  \bibfield  {author} {\bibinfo {author} {\bibfnamefont {A.}~\bibnamefont
  {Vijay}}\ and\ \bibinfo {author} {\bibfnamefont {J.~Y.}\ \bibnamefont
  {Lee}},\ }\href {https://arxiv.org/abs/2512.22121} {\bibinfo {title}
  {Information critical phases under decoherence}} (\bibinfo {year} {2026}),\
  \Eprint {https://arxiv.org/abs/2512.22121} {arXiv:2512.22121 [quant-ph]}
  \BibitemShut {NoStop}%
\bibitem [{\citenamefont {Zhang}(2026)}]{zhang2026local}%
  \BibitemOpen
  \bibfield  {author} {\bibinfo {author} {\bibfnamefont {C.}~\bibnamefont
  {Zhang}},\ }\href {https://arxiv.org/abs/2605.29113} {\bibinfo {title} {Local
  diagnostics for strong-to-weak spontaneous symmetry breaking and
  non-equilibrium phase transitions}} (\bibinfo {year} {2026}),\ \Eprint
  {https://arxiv.org/abs/2605.29113} {arXiv:2605.29113 [quant-ph]} \BibitemShut
  {NoStop}%
\bibitem [{\citenamefont {Fisher}\ \emph {et~al.}(2023)\citenamefont {Fisher},
  \citenamefont {Khemani}, \citenamefont {Nahum},\ and\ \citenamefont
  {Vijay}}]{Fisher2023RandomQuantumCircuits}%
  \BibitemOpen
  \bibfield  {author} {\bibinfo {author} {\bibfnamefont {M.~P.~A.}\
  \bibnamefont {Fisher}}, \bibinfo {author} {\bibfnamefont {V.}~\bibnamefont
  {Khemani}}, \bibinfo {author} {\bibfnamefont {A.}~\bibnamefont {Nahum}},\
  and\ \bibinfo {author} {\bibfnamefont {S.}~\bibnamefont {Vijay}},\ }\bibfield
   {title} {\bibinfo {title} {Random quantum circuits},\ }\href
  {https://doi.org/10.1146/annurev-conmatphys-031720-030658} {\bibfield
  {journal} {\bibinfo  {journal} {Annu. Rev. Condens. Matter Phys.}\ }\textbf
  {\bibinfo {volume} {14}},\ \bibinfo {pages} {335} (\bibinfo {year}
  {2023})}\BibitemShut {NoStop}%
\bibitem [{\citenamefont {Prokof'ev}\ and\ \citenamefont
  {Svistunov}(2001)}]{prokofev2001worm}%
  \BibitemOpen
  \bibfield  {author} {\bibinfo {author} {\bibfnamefont {N.}~\bibnamefont
  {Prokof'ev}}\ and\ \bibinfo {author} {\bibfnamefont {B.}~\bibnamefont
  {Svistunov}},\ }\bibfield  {title} {\bibinfo {title} {Worm algorithms for
  classical statistical models},\ }\href
  {https://doi.org/10.1103/PhysRevLett.87.160601} {\bibfield  {journal}
  {\bibinfo  {journal} {Phys. Rev. Lett.}\ }\textbf {\bibinfo {volume} {87}},\
  \bibinfo {pages} {160601} (\bibinfo {year} {2001})}\BibitemShut {NoStop}%
\bibitem [{\citenamefont {Pratt}(1986)}]{pratt1986statistical}%
  \BibitemOpen
  \bibfield  {author} {\bibinfo {author} {\bibfnamefont {L.~R.}\ \bibnamefont
  {Pratt}},\ }\bibfield  {title} {\bibinfo {title} {A statistical method for
  identifying transition states in high dimensional problems},\ }\href
  {https://doi.org/10.1063/1.451695} {\bibfield  {journal} {\bibinfo  {journal}
  {J. Chem. Phys.}\ }\textbf {\bibinfo {volume} {85}},\ \bibinfo {pages} {5045}
  (\bibinfo {year} {1986})}\BibitemShut {NoStop}%
\bibitem [{\citenamefont {Bolhuis}\ \emph {et~al.}(2002)\citenamefont
  {Bolhuis}, \citenamefont {Chandler}, \citenamefont {Dellago},\ and\
  \citenamefont {Geissler}}]{bolhuis2002transition}%
  \BibitemOpen
  \bibfield  {author} {\bibinfo {author} {\bibfnamefont {P.~G.}\ \bibnamefont
  {Bolhuis}}, \bibinfo {author} {\bibfnamefont {D.}~\bibnamefont {Chandler}},
  \bibinfo {author} {\bibfnamefont {C.}~\bibnamefont {Dellago}},\ and\ \bibinfo
  {author} {\bibfnamefont {P.~L.}\ \bibnamefont {Geissler}},\ }\bibfield
  {title} {\bibinfo {title} {Transition path sampling: Throwing ropes over
  rough mountain passes, in the dark},\ }\href
  {https://doi.org/10.1146/annurev.physchem.53.082301.113146} {\bibfield
  {journal} {\bibinfo  {journal} {Annu. Rev. Phys. Chem.}\ }\textbf {\bibinfo
  {volume} {53}},\ \bibinfo {pages} {291} (\bibinfo {year} {2002})}\BibitemShut
  {NoStop}%
\bibitem [{\citenamefont {Baweja}\ \emph {et~al.}(2025)\citenamefont {Baweja},
  \citenamefont {Luitz},\ and\ \citenamefont {Garratt}}]{baweja2025post}%
  \BibitemOpen
  \bibfield  {author} {\bibinfo {author} {\bibfnamefont {K.}~\bibnamefont
  {Baweja}}, \bibinfo {author} {\bibfnamefont {D.~J.}\ \bibnamefont {Luitz}},\
  and\ \bibinfo {author} {\bibfnamefont {S.~J.}\ \bibnamefont {Garratt}},\
  }\bibfield  {title} {\bibinfo {title} {Post-measurement quantum {Monte
  Carlo}},\ }\href {https://doi.org/10.1103/2tx2-7z18} {\bibfield  {journal}
  {\bibinfo  {journal} {Phys. Rev. B}\ }\textbf {\bibinfo {volume} {112}},\
  \bibinfo {pages} {184417} (\bibinfo {year} {2025})}\BibitemShut {NoStop}%
\bibitem [{\citenamefont {Baweja}\ \emph {et~al.}(2026)\citenamefont {Baweja},
  \citenamefont {Zahra}, \citenamefont {Garratt}, \citenamefont {Luitz},\ and\
  \citenamefont {Dubail}}]{baweja2026shape}%
  \BibitemOpen
  \bibfield  {author} {\bibinfo {author} {\bibfnamefont {K.}~\bibnamefont
  {Baweja}}, \bibinfo {author} {\bibfnamefont {A.}~\bibnamefont {Zahra}},
  \bibinfo {author} {\bibfnamefont {S.~J.}\ \bibnamefont {Garratt}}, \bibinfo
  {author} {\bibfnamefont {D.~J.}\ \bibnamefont {Luitz}},\ and\ \bibinfo
  {author} {\bibfnamefont {J.}~\bibnamefont {Dubail}},\ }\href
  {https://arxiv.org/abs/2612.39868} {\bibinfo {title} {The shape of rare
  charge fluctuations in quantum ground states}} (\bibinfo {year} {2026}),\
  \Eprint {https://arxiv.org/abs/2612.39868} {arXiv:2612.39868
  [cond-mat.quant-gas]} \BibitemShut {NoStop}%
\bibitem [{\citenamefont {Weinstein}\ and\ \citenamefont
  {Garratt}(2026)}]{weinstein2026quantum}%
  \BibitemOpen
  \bibfield  {author} {\bibinfo {author} {\bibfnamefont {Z.}~\bibnamefont
  {Weinstein}}\ and\ \bibinfo {author} {\bibfnamefont {S.~J.}\ \bibnamefont
  {Garratt}},\ }\href {https://arxiv.org/abs/2611.05375} {\bibinfo {title}
  {Quantum error correction in nearly critical toric codes}} (\bibinfo {year}
  {2026}),\ \Eprint {https://arxiv.org/abs/2611.05375} {arXiv:2611.05375
  [cond-mat.stat-mech]} \BibitemShut {NoStop}%
\bibitem [{\citenamefont {Sun}\ \emph {et~al.}(2026)\citenamefont {Sun},
  \citenamefont {Moody},\ and\ \citenamefont {Barthel}}]{sun2026rare}%
  \BibitemOpen
  \bibfield  {author} {\bibinfo {author} {\bibfnamefont {J.}~\bibnamefont
  {Sun}}, \bibinfo {author} {\bibfnamefont {J.}~\bibnamefont {Moody}},\ and\
  \bibinfo {author} {\bibfnamefont {T.}~\bibnamefont {Barthel}},\ }\href
  {https://arxiv.org/abs/2608.16171} {\bibinfo {title} {Rare-event sampling for
  stochastic dynamics in network systems using cluster updates}} (\bibinfo
  {year} {2026}),\ \Eprint {https://arxiv.org/abs/2608.16171} {arXiv:2608.16171
  [cond-mat.stat-mech]} \BibitemShut {NoStop}%
\bibitem [{\citenamefont {Barthel}\ \emph {et~al.}(2026)\citenamefont
  {Barthel}, \citenamefont {Sun},\ and\ \citenamefont
  {Peng}}]{barthel2026conditional}%
  \BibitemOpen
  \bibfield  {author} {\bibinfo {author} {\bibfnamefont {T.}~\bibnamefont
  {Barthel}}, \bibinfo {author} {\bibfnamefont {J.}~\bibnamefont {Sun}},\ and\
  \bibinfo {author} {\bibfnamefont {J.-H.}\ \bibnamefont {Peng}},\ }\href
  {https://arxiv.org/abs/2608.17511} {\bibinfo {title} {Conditional-path {Monte
  Carlo} for rare stochastic dynamics on networks: Details and derivations}}
  (\bibinfo {year} {2026}),\ \Eprint {https://arxiv.org/abs/2608.17511}
  {arXiv:2608.17511 [cond-mat.stat-mech]} \BibitemShut {NoStop}%
\bibitem [{\citenamefont {Nahum}\ and\ \citenamefont
  {Jacobsen}(2025)}]{nahum2025bayesian}%
  \BibitemOpen
  \bibfield  {author} {\bibinfo {author} {\bibfnamefont {A.}~\bibnamefont
  {Nahum}}\ and\ \bibinfo {author} {\bibfnamefont {J.~L.}\ \bibnamefont
  {Jacobsen}},\ }\href {https://arxiv.org/abs/2504.01264} {\bibinfo {title}
  {{Bayesian} critical points in classical lattice models}} (\bibinfo {year}
  {2025}),\ \Eprint {https://arxiv.org/abs/2504.01264} {arXiv:2504.01264
  [cond-mat.stat-mech]} \BibitemShut {NoStop}%
\bibitem [{\citenamefont {P{\"u}tz}\ \emph {et~al.}(2026)\citenamefont
  {P{\"u}tz}, \citenamefont {Garratt}, \citenamefont {Nishimori}, \citenamefont
  {Trebst},\ and\ \citenamefont {Zhu}}]{putz2026learning}%
  \BibitemOpen
  \bibfield  {author} {\bibinfo {author} {\bibfnamefont {M.}~\bibnamefont
  {P{\"u}tz}}, \bibinfo {author} {\bibfnamefont {S.~J.}\ \bibnamefont
  {Garratt}}, \bibinfo {author} {\bibfnamefont {H.}~\bibnamefont {Nishimori}},
  \bibinfo {author} {\bibfnamefont {S.}~\bibnamefont {Trebst}},\ and\ \bibinfo
  {author} {\bibfnamefont {G.-Y.}\ \bibnamefont {Zhu}},\ }\bibfield  {title}
  {\bibinfo {title} {Learning transitions in classical {Ising} models and
  deformed toric codes},\ }\href {https://doi.org/10.1103/4dwm-kn11} {\bibfield
   {journal} {\bibinfo  {journal} {Phys. Rev. Lett.}\ }\textbf {\bibinfo
  {volume} {136}},\ \bibinfo {pages} {190402} (\bibinfo {year}
  {2026})}\BibitemShut {NoStop}%
\bibitem [{\citenamefont {Patil}\ and\ \citenamefont
  {Ludwig}(2025)}]{patil2025shannon}%
  \BibitemOpen
  \bibfield  {author} {\bibinfo {author} {\bibfnamefont {R.~A.}\ \bibnamefont
  {Patil}}\ and\ \bibinfo {author} {\bibfnamefont {A.~W.~W.}\ \bibnamefont
  {Ludwig}},\ }\href {https://arxiv.org/abs/2507.07959} {\bibinfo {title}
  {{Shannon} entropy of the measurement record at measurement-dominated
  criticality and {RG} flow: A c-theorem for effective central charge and a
  g-theorem for effective boundary entropy}} (\bibinfo {year} {2025}),\ \Eprint
  {https://arxiv.org/abs/2507.07959} {arXiv:2507.07959 [cond-mat.stat-mech]}
  \BibitemShut {NoStop}%
\bibitem [{\citenamefont {Gopalakrishnan}\ \emph {et~al.}(2026)\citenamefont
  {Gopalakrishnan}, \citenamefont {McCulloch},\ and\ \citenamefont
  {Vasseur}}]{gopalakrishnan2026monitored}%
  \BibitemOpen
  \bibfield  {author} {\bibinfo {author} {\bibfnamefont {S.}~\bibnamefont
  {Gopalakrishnan}}, \bibinfo {author} {\bibfnamefont {E.}~\bibnamefont
  {McCulloch}},\ and\ \bibinfo {author} {\bibfnamefont {R.}~\bibnamefont
  {Vasseur}},\ }\bibfield  {title} {\bibinfo {title} {Monitored fluctuating
  hydrodynamics},\ }\href {https://doi.org/10.1103/295c-lj1w} {\bibfield
  {journal} {\bibinfo  {journal} {Phys. Rev. X}\ }\textbf {\bibinfo {volume}
  {16}},\ \bibinfo {pages} {011024} (\bibinfo {year} {2026})}\BibitemShut
  {NoStop}%
\bibitem [{\citenamefont {Wiese}\ \emph {et~al.}(2026)\citenamefont {Wiese},
  \citenamefont {Das},\ and\ \citenamefont {Nahum}}]{wiese2026bayesian}%
  \BibitemOpen
  \bibfield  {author} {\bibinfo {author} {\bibfnamefont {K.~J.}\ \bibnamefont
  {Wiese}}, \bibinfo {author} {\bibfnamefont {A.}~\bibnamefont {Das}},\ and\
  \bibinfo {author} {\bibfnamefont {A.}~\bibnamefont {Nahum}},\ }\href
  {https://arxiv.org/abs/2604.23346} {\bibinfo {title} {{Bayesian} phase
  transition for the critical {Ising} model: Enlarged replica symmetry in the
  epsilon expansion and in {2D}}} (\bibinfo {year} {2026}),\ \Eprint
  {https://arxiv.org/abs/2604.23346} {arXiv:2604.23346 [cond-mat.stat-mech]}
  \BibitemShut {NoStop}%
\bibitem [{\citenamefont {Patil}\ \emph {et~al.}(2026)\citenamefont {Patil},
  \citenamefont {Pütz}, \citenamefont {Mukherjee}, \citenamefont {Zhu},
  \citenamefont {Trebst},\ and\ \citenamefont {Ludwig}}]{patil2026learning}%
  \BibitemOpen
  \bibfield  {author} {\bibinfo {author} {\bibfnamefont {R.~A.}\ \bibnamefont
  {Patil}}, \bibinfo {author} {\bibfnamefont {M.}~\bibnamefont {Pütz}},
  \bibinfo {author} {\bibfnamefont {R.}~\bibnamefont {Mukherjee}}, \bibinfo
  {author} {\bibfnamefont {G.-Y.}\ \bibnamefont {Zhu}}, \bibinfo {author}
  {\bibfnamefont {S.}~\bibnamefont {Trebst}},\ and\ \bibinfo {author}
  {\bibfnamefont {A.~W.~W.}\ \bibnamefont {Ludwig}},\ }\href
  {https://arxiv.org/abs/2608.20268} {\bibinfo {title} {Learning {Potts} models
  and {$Z_3$} toric codes: Higher and ordinary {Nishimori} criticality}}
  (\bibinfo {year} {2026}),\ \Eprint {https://arxiv.org/abs/2608.20268}
  {arXiv:2608.20268 [cond-mat.stat-mech]} \BibitemShut {NoStop}%
\bibitem [{\citenamefont {Iba}(1999)}]{iba1999nishimori}%
  \BibitemOpen
  \bibfield  {author} {\bibinfo {author} {\bibfnamefont {Y.}~\bibnamefont
  {Iba}},\ }\bibfield  {title} {\bibinfo {title} {The {Nishimori} line and
  {Bayesian} statistics},\ }\href {https://doi.org/10.1088/0305-4470/32/21/302}
  {\bibfield  {journal} {\bibinfo  {journal} {J. Phys. A: Math. Gen.}\ }\textbf
  {\bibinfo {volume} {32}},\ \bibinfo {pages} {3875} (\bibinfo {year}
  {1999})}\BibitemShut {NoStop}%
\bibitem [{\citenamefont {Zdeborová}\ and\ \citenamefont
  {Krzakala}(2016)}]{zdeborova2016statistical}%
  \BibitemOpen
  \bibfield  {author} {\bibinfo {author} {\bibfnamefont {L.}~\bibnamefont
  {Zdeborová}}\ and\ \bibinfo {author} {\bibfnamefont {F.}~\bibnamefont
  {Krzakala}},\ }\bibfield  {title} {\bibinfo {title} {Statistical physics of
  inference: thresholds and algorithms},\ }\href
  {https://doi.org/10.1080/00018732.2016.1211393} {\bibfield  {journal}
  {\bibinfo  {journal} {Adv. Phys.}\ }\textbf {\bibinfo {volume} {65}},\
  \bibinfo {pages} {453} (\bibinfo {year} {2016})}\BibitemShut {NoStop}%
\bibitem [{\citenamefont {Fawzi}\ and\ \citenamefont
  {Renner}(2015)}]{fawzi2015quantum}%
  \BibitemOpen
  \bibfield  {author} {\bibinfo {author} {\bibfnamefont {O.}~\bibnamefont
  {Fawzi}}\ and\ \bibinfo {author} {\bibfnamefont {R.}~\bibnamefont {Renner}},\
  }\bibfield  {title} {\bibinfo {title} {Quantum conditional mutual information
  and approximate {Markov} chains},\ }\href
  {https://doi.org/10.1007/s00220-015-2466-x} {\bibfield  {journal} {\bibinfo
  {journal} {Commun. Math. Phys.}\ }\textbf {\bibinfo {volume} {340}},\
  \bibinfo {pages} {575} (\bibinfo {year} {2015})}\BibitemShut {NoStop}%
\bibitem [{\citenamefont {Kawasaki}(1966)}]{kawasaki1966diffusion}%
  \BibitemOpen
  \bibfield  {author} {\bibinfo {author} {\bibfnamefont {K.}~\bibnamefont
  {Kawasaki}},\ }\bibfield  {title} {\bibinfo {title} {Diffusion constants near
  the critical point for time-dependent {Ising} models. {I}},\ }\href
  {https://doi.org/10.1103/PhysRev.145.224} {\bibfield  {journal} {\bibinfo
  {journal} {Phys. Rev.}\ }\textbf {\bibinfo {volume} {145}},\ \bibinfo {pages}
  {224} (\bibinfo {year} {1966})}\BibitemShut {NoStop}%
\bibitem [{\citenamefont {Kim}\ \emph {et~al.}()\citenamefont {Kim},
  \citenamefont {Hauser}, \citenamefont {Fisher},\ and\ \citenamefont
  {Vijay}}]{kim2026diagnostics}%
  \BibitemOpen
  \bibfield  {author} {\bibinfo {author} {\bibfnamefont {Y.}~\bibnamefont
  {Kim}}, \bibinfo {author} {\bibfnamefont {J.}~\bibnamefont {Hauser}},
  \bibinfo {author} {\bibfnamefont {M.~P.~A.}\ \bibnamefont {Fisher}},\ and\
  \bibinfo {author} {\bibfnamefont {S.}~\bibnamefont {Vijay}},\ }\bibfield
  {title} {\bibinfo {title} {Diagnostics of symmetric two-way connectivity for
  the strong-to-weak spontaneous symmetry-breaking},\ }\bibinfo {note} {in
  preparation}\BibitemShut {NoStop}%
\bibitem [{\citenamefont {Masaoka}\ \emph {et~al.}(2025)\citenamefont
  {Masaoka}, \citenamefont {Soejima},\ and\ \citenamefont
  {Watanabe}}]{masaoka2025rigorous}%
  \BibitemOpen
  \bibfield  {author} {\bibinfo {author} {\bibfnamefont {R.}~\bibnamefont
  {Masaoka}}, \bibinfo {author} {\bibfnamefont {T.}~\bibnamefont {Soejima}},\
  and\ \bibinfo {author} {\bibfnamefont {H.}~\bibnamefont {Watanabe}},\
  }\bibfield  {title} {\bibinfo {title} {Rigorous lower bound on dynamical
  exponents in gapless frustration-free systems},\ }\href
  {https://doi.org/10.1103/d4c4-5p2r} {\bibfield  {journal} {\bibinfo
  {journal} {Phys. Rev. X}\ }\textbf {\bibinfo {volume} {15}},\ \bibinfo
  {pages} {041050} (\bibinfo {year} {2025})}\BibitemShut {NoStop}%
\bibitem [{\citenamefont {Weinstein}(2025)}]{weinstein2025efficient}%
  \BibitemOpen
  \bibfield  {author} {\bibinfo {author} {\bibfnamefont {Z.}~\bibnamefont
  {Weinstein}},\ }\bibfield  {title} {\bibinfo {title} {Efficient detection of
  strong-to-weak spontaneous symmetry breaking via the {R\'enyi}-1
  correlator},\ }\href {https://doi.org/10.1103/PhysRevLett.134.150405}
  {\bibfield  {journal} {\bibinfo  {journal} {Phys. Rev. Lett.}\ }\textbf
  {\bibinfo {volume} {134}},\ \bibinfo {pages} {150405} (\bibinfo {year}
  {2025})}\BibitemShut {NoStop}%
\bibitem [{\citenamefont {Liu}\ \emph {et~al.}(2025)\citenamefont {Liu},
  \citenamefont {Chen}, \citenamefont {Zhang}, \citenamefont {Zhou},\ and\
  \citenamefont {Zhang}}]{liu2025diagnosing}%
  \BibitemOpen
  \bibfield  {author} {\bibinfo {author} {\bibfnamefont {Z.}~\bibnamefont
  {Liu}}, \bibinfo {author} {\bibfnamefont {L.}~\bibnamefont {Chen}}, \bibinfo
  {author} {\bibfnamefont {Y.}~\bibnamefont {Zhang}}, \bibinfo {author}
  {\bibfnamefont {S.}~\bibnamefont {Zhou}},\ and\ \bibinfo {author}
  {\bibfnamefont {P.}~\bibnamefont {Zhang}},\ }\bibfield  {title} {\bibinfo
  {title} {Diagnosing strong-to-weak symmetry breaking via {Wightman}
  correlators},\ }\href {https://doi.org/10.1038/s42005-025-02199-7} {\bibfield
   {journal} {\bibinfo  {journal} {Commun. Phys.}\ }\textbf {\bibinfo {volume}
  {8}},\ \bibinfo {pages} {274} (\bibinfo {year} {2025})}\BibitemShut {NoStop}%
\bibitem [{\citenamefont {Sandvik}(1999)}]{sandvik1999stochastic}%
  \BibitemOpen
  \bibfield  {author} {\bibinfo {author} {\bibfnamefont {A.~W.}\ \bibnamefont
  {Sandvik}},\ }\bibfield  {title} {\bibinfo {title} {Stochastic series
  expansion method with operator-loop update},\ }\href
  {https://doi.org/10.1103/PhysRevB.59.R14157} {\bibfield  {journal} {\bibinfo
  {journal} {Phys. Rev. B}\ }\textbf {\bibinfo {volume} {59}},\ \bibinfo
  {pages} {R14157} (\bibinfo {year} {1999})}\BibitemShut {NoStop}%
\bibitem [{\citenamefont {Jackson}(1999)}]{jackson1999classical}%
  \BibitemOpen
  \bibfield  {author} {\bibinfo {author} {\bibfnamefont {J.~D.}\ \bibnamefont
  {Jackson}},\ }\href@noop {} {\emph {\bibinfo {title} {Classical
  Electrodynamics}}},\ \bibinfo {edition} {3rd}\ ed.\ (\bibinfo  {publisher}
  {Wiley},\ \bibinfo {address} {New York},\ \bibinfo {year} {1999})\BibitemShut
  {NoStop}%
\bibitem [{\citenamefont {Merz}\ and\ \citenamefont
  {Chalker}(2002)}]{merz2002two}%
  \BibitemOpen
  \bibfield  {author} {\bibinfo {author} {\bibfnamefont {F.}~\bibnamefont
  {Merz}}\ and\ \bibinfo {author} {\bibfnamefont {J.~T.}\ \bibnamefont
  {Chalker}},\ }\bibfield  {title} {\bibinfo {title} {Two-dimensional
  random-bond {Ising} model, free fermions, and the network model},\ }\href
  {https://doi.org/10.1103/PhysRevB.65.054425} {\bibfield  {journal} {\bibinfo
  {journal} {Phys. Rev. B}\ }\textbf {\bibinfo {volume} {65}},\ \bibinfo
  {pages} {054425} (\bibinfo {year} {2002})}\BibitemShut {NoStop}%
\bibitem [{\citenamefont {Dennis}\ \emph {et~al.}(2002)\citenamefont {Dennis},
  \citenamefont {Kitaev}, \citenamefont {Landahl},\ and\ \citenamefont
  {Preskill}}]{dennis2002topological}%
  \BibitemOpen
  \bibfield  {author} {\bibinfo {author} {\bibfnamefont {E.}~\bibnamefont
  {Dennis}}, \bibinfo {author} {\bibfnamefont {A.}~\bibnamefont {Kitaev}},
  \bibinfo {author} {\bibfnamefont {A.}~\bibnamefont {Landahl}},\ and\ \bibinfo
  {author} {\bibfnamefont {J.}~\bibnamefont {Preskill}},\ }\bibfield  {title}
  {\bibinfo {title} {Topological quantum memory},\ }\href
  {https://doi.org/10.1063/1.1499754} {\bibfield  {journal} {\bibinfo
  {journal} {J. Math. Phys.}\ }\textbf {\bibinfo {volume} {43}},\ \bibinfo
  {pages} {4452} (\bibinfo {year} {2002})}\BibitemShut {NoStop}%
\bibitem [{\citenamefont {Sala}\ \emph {et~al.}(2024)\citenamefont {Sala},
  \citenamefont {Gopalakrishnan}, \citenamefont {Oshikawa},\ and\ \citenamefont
  {You}}]{sala2024spontaneous}%
  \BibitemOpen
  \bibfield  {author} {\bibinfo {author} {\bibfnamefont {P.}~\bibnamefont
  {Sala}}, \bibinfo {author} {\bibfnamefont {S.}~\bibnamefont
  {Gopalakrishnan}}, \bibinfo {author} {\bibfnamefont {M.}~\bibnamefont
  {Oshikawa}},\ and\ \bibinfo {author} {\bibfnamefont {Y.}~\bibnamefont
  {You}},\ }\bibfield  {title} {\bibinfo {title} {Spontaneous strong symmetry
  breaking in open systems: Purification perspective},\ }\href
  {https://doi.org/10.1103/PhysRevB.110.155150} {\bibfield  {journal} {\bibinfo
   {journal} {Phys. Rev. B}\ }\textbf {\bibinfo {volume} {110}},\ \bibinfo
  {pages} {155150} (\bibinfo {year} {2024})}\BibitemShut {NoStop}%
\bibitem [{\citenamefont {Wang}\ \emph {et~al.}(2026)\citenamefont {Wang},
  \citenamefont {Liang},\ and\ \citenamefont {Yang}}]{wang2026universal}%
  \BibitemOpen
  \bibfield  {author} {\bibinfo {author} {\bibfnamefont {S.}~\bibnamefont
  {Wang}}, \bibinfo {author} {\bibfnamefont {C.}~\bibnamefont {Liang}},\ and\
  \bibinfo {author} {\bibfnamefont {Z.-C.}\ \bibnamefont {Yang}},\ }\href
  {https://arxiv.org/abs/2610.36058} {\bibinfo {title} {Universal scaling of
  conditional mutual information in classical stochastic dynamics}} (\bibinfo
  {year} {2026}),\ \Eprint {https://arxiv.org/abs/2610.36058} {arXiv:2610.36058
  [cond-mat.stat-mech]} \BibitemShut {NoStop}%
\bibitem [{\citenamefont {Wang}(2026)}]{wang2026strong}%
  \BibitemOpen
  \bibfield  {author} {\bibinfo {author} {\bibfnamefont {C.}~\bibnamefont
  {Wang}},\ }\bibfield  {title} {\bibinfo {title} {Strong-to-weak spontaneous
  symmetry breaking},\ }\bibfield  {journal} {\bibinfo  {journal} {Annu. Rev.
  Condens. Matter Phys.}\ }\textbf {\bibinfo {volume} {18}},\ \href
  {https://doi.org/10.1146/annurev-conmatphys-032825-011552}
  {10.1146/annurev-conmatphys-032825-011552} (\bibinfo {year} {2026}),\
  \bibinfo {note} {in press}\BibitemShut {NoStop}%
\bibitem [{\citenamefont {Toner}\ and\ \citenamefont
  {Tu}(1995)}]{toner1995long}%
  \BibitemOpen
  \bibfield  {author} {\bibinfo {author} {\bibfnamefont {J.}~\bibnamefont
  {Toner}}\ and\ \bibinfo {author} {\bibfnamefont {Y.}~\bibnamefont {Tu}},\
  }\bibfield  {title} {\bibinfo {title} {Long-range order in a two-dimensional
  dynamical {$\mathrm{XY}$} model: How birds fly together},\ }\href
  {https://doi.org/10.1103/PhysRevLett.75.4326} {\bibfield  {journal} {\bibinfo
   {journal} {Phys. Rev. Lett.}\ }\textbf {\bibinfo {volume} {75}},\ \bibinfo
  {pages} {4326} (\bibinfo {year} {1995})}\BibitemShut {NoStop}%
\bibitem [{\citenamefont {Vicsek}\ \emph {et~al.}(1995)\citenamefont {Vicsek},
  \citenamefont {Czir{\'o}k}, \citenamefont {Ben-Jacob}, \citenamefont
  {Cohen},\ and\ \citenamefont {Shochet}}]{vicsek1995novel}%
  \BibitemOpen
  \bibfield  {author} {\bibinfo {author} {\bibfnamefont {T.}~\bibnamefont
  {Vicsek}}, \bibinfo {author} {\bibfnamefont {A.}~\bibnamefont {Czir{\'o}k}},
  \bibinfo {author} {\bibfnamefont {E.}~\bibnamefont {Ben-Jacob}}, \bibinfo
  {author} {\bibfnamefont {I.}~\bibnamefont {Cohen}},\ and\ \bibinfo {author}
  {\bibfnamefont {O.}~\bibnamefont {Shochet}},\ }\bibfield  {title} {\bibinfo
  {title} {Novel type of phase transition in a system of self-driven
  particles},\ }\href {https://doi.org/10.1103/PhysRevLett.75.1226} {\bibfield
  {journal} {\bibinfo  {journal} {Phys. Rev. Lett.}\ }\textbf {\bibinfo
  {volume} {75}},\ \bibinfo {pages} {1226} (\bibinfo {year}
  {1995})}\BibitemShut {NoStop}%
\bibitem [{\citenamefont {Tailleur}\ and\ \citenamefont
  {Cates}(2008)}]{tailleur2008statistical}%
  \BibitemOpen
  \bibfield  {author} {\bibinfo {author} {\bibfnamefont {J.}~\bibnamefont
  {Tailleur}}\ and\ \bibinfo {author} {\bibfnamefont {M.~E.}\ \bibnamefont
  {Cates}},\ }\bibfield  {title} {\bibinfo {title} {Statistical mechanics of
  interacting run-and-tumble bacteria},\ }\href
  {https://doi.org/10.1103/PhysRevLett.100.218103} {\bibfield  {journal}
  {\bibinfo  {journal} {Phys. Rev. Lett.}\ }\textbf {\bibinfo {volume} {100}},\
  \bibinfo {pages} {218103} (\bibinfo {year} {2008})}\BibitemShut {NoStop}%
\bibitem [{\citenamefont {Toom}(1974)}]{toom1974nonergodic}%
  \BibitemOpen
  \bibfield  {author} {\bibinfo {author} {\bibfnamefont {A.~L.}\ \bibnamefont
  {Toom}},\ }\bibfield  {title} {\bibinfo {title} {Nonergodic multidimensional
  system of automata},\ }\href@noop {} {\bibfield  {journal} {\bibinfo
  {journal} {Probl. Peredachi Inf.}\ }\textbf {\bibinfo {volume} {10}},\
  \bibinfo {pages} {70} (\bibinfo {year} {1974})}\BibitemShut {NoStop}%
\bibitem [{\citenamefont {Toom}(1980)}]{toom1980stable}%
  \BibitemOpen
  \bibfield  {author} {\bibinfo {author} {\bibfnamefont {A.~L.}\ \bibnamefont
  {Toom}},\ }\bibfield  {title} {\bibinfo {title} {Stable and attractive
  trajectories in multicomponent systems},\ }in\ \href@noop {} {\emph {\bibinfo
  {booktitle} {Multicomponent Random Systems}}},\ \bibinfo {series} {Advances
  in Probability and Related Topics}, Vol.~\bibinfo {volume} {6},\ \bibinfo
  {editor} {edited by\ \bibinfo {editor} {\bibfnamefont {R.~L.}\ \bibnamefont
  {Dobrushin}}\ and\ \bibinfo {editor} {\bibfnamefont {{\relax Ya}.~G.}\
  \bibnamefont {Sinai}}}\ (\bibinfo  {publisher} {Marcel Dekker},\ \bibinfo
  {address} {New York},\ \bibinfo {year} {1980})\ pp.\ \bibinfo {pages}
  {549--575}\BibitemShut {NoStop}%
\bibitem [{\citenamefont {Poulin}\ \emph {et~al.}(2019)\citenamefont {Poulin},
  \citenamefont {Melko},\ and\ \citenamefont {Hastings}}]{poulin2019self}%
  \BibitemOpen
  \bibfield  {author} {\bibinfo {author} {\bibfnamefont {D.}~\bibnamefont
  {Poulin}}, \bibinfo {author} {\bibfnamefont {R.~G.}\ \bibnamefont {Melko}},\
  and\ \bibinfo {author} {\bibfnamefont {M.~B.}\ \bibnamefont {Hastings}},\
  }\bibfield  {title} {\bibinfo {title} {Self-correction in {Wegner}'s
  three-dimensional {Ising} lattice gauge theory},\ }\href
  {https://doi.org/10.1103/PhysRevB.99.094103} {\bibfield  {journal} {\bibinfo
  {journal} {Phys. Rev. B}\ }\textbf {\bibinfo {volume} {99}},\ \bibinfo
  {pages} {094103} (\bibinfo {year} {2019})}\BibitemShut {NoStop}%
\bibitem [{\citenamefont {Lake}\ and\ \citenamefont
  {Ro}(2026)}]{lake2026squeezing}%
  \BibitemOpen
  \bibfield  {author} {\bibinfo {author} {\bibfnamefont {E.}~\bibnamefont
  {Lake}}\ and\ \bibinfo {author} {\bibfnamefont {S.}~\bibnamefont {Ro}},\
  }\href {https://arxiv.org/abs/2509.20730} {\bibinfo {title} {Squeezing codes:
  robust fluctuation-stabilized memories}} (\bibinfo {year} {2026}),\ \Eprint
  {https://arxiv.org/abs/2509.20730} {arXiv:2509.20730 [cond-mat.stat-mech]}
  \BibitemShut {NoStop}%
\bibitem [{\citenamefont {Pajouheshgar}\ \emph {et~al.}(2026)\citenamefont
  {Pajouheshgar}, \citenamefont {Bhardwaj}, \citenamefont {Selub},\ and\
  \citenamefont {Lake}}]{pajouheshgar2026exploring}%
  \BibitemOpen
  \bibfield  {author} {\bibinfo {author} {\bibfnamefont {E.}~\bibnamefont
  {Pajouheshgar}}, \bibinfo {author} {\bibfnamefont {A.}~\bibnamefont
  {Bhardwaj}}, \bibinfo {author} {\bibfnamefont {N.}~\bibnamefont {Selub}},\
  and\ \bibinfo {author} {\bibfnamefont {E.}~\bibnamefont {Lake}},\ }\bibfield
  {title} {\bibinfo {title} {Exploring the landscape of nonequilibrium memories
  with neural cellular automata},\ }\href {https://doi.org/10.1103/2f97-49t1}
  {\bibfield  {journal} {\bibinfo  {journal} {Phys. Rev. Lett.}\ }\textbf
  {\bibinfo {volume} {136}},\ \bibinfo {pages} {037102} (\bibinfo {year}
  {2026})}\BibitemShut {NoStop}%
\bibitem [{\citenamefont {Stahl}\ \emph {et~al.}(2026)\citenamefont {Stahl},
  \citenamefont {Placke}, \citenamefont {Khemani},\ and\ \citenamefont
  {Li}}]{stahl2026slow}%
  \BibitemOpen
  \bibfield  {author} {\bibinfo {author} {\bibfnamefont {C.}~\bibnamefont
  {Stahl}}, \bibinfo {author} {\bibfnamefont {B.}~\bibnamefont {Placke}},
  \bibinfo {author} {\bibfnamefont {V.}~\bibnamefont {Khemani}},\ and\ \bibinfo
  {author} {\bibfnamefont {Y.}~\bibnamefont {Li}},\ }\bibfield  {title}
  {\bibinfo {title} {Slow mixing and emergent one-form symmetries in
  three-dimensional {${\mathbb{Z}}_{2}$} gauge theory},\ }\href
  {https://doi.org/10.1103/5ypm-x96s} {\bibfield  {journal} {\bibinfo
  {journal} {Phys. Rev. E}\ }\textbf {\bibinfo {volume} {114}},\ \bibinfo
  {pages} {034126} (\bibinfo {year} {2026})}\BibitemShut {NoStop}%
\bibitem [{\citenamefont {Thorngren}(2026)}]{thorngren2026perturbatively}%
  \BibitemOpen
  \bibfield  {author} {\bibinfo {author} {\bibfnamefont {R.}~\bibnamefont
  {Thorngren}},\ }\href {https://arxiv.org/abs/2607.20605} {\bibinfo {title}
  {Perturbatively stable self-correcting classical memory from gauge
  averaging}} (\bibinfo {year} {2026}),\ \Eprint
  {https://arxiv.org/abs/2607.20605} {arXiv:2607.20605 [quant-ph]} \BibitemShut
  {NoStop}%
\bibitem [{\citenamefont {Balasubramanian}\ \emph {et~al.}(2026)\citenamefont
  {Balasubramanian}, \citenamefont {Davydova}, \citenamefont {Lin},\ and\
  \citenamefont {Thorngren}}]{balasubramanian2026thermally}%
  \BibitemOpen
  \bibfield  {author} {\bibinfo {author} {\bibfnamefont {S.}~\bibnamefont
  {Balasubramanian}}, \bibinfo {author} {\bibfnamefont {M.}~\bibnamefont
  {Davydova}}, \bibinfo {author} {\bibfnamefont {T.-C.}\ \bibnamefont {Lin}},\
  and\ \bibinfo {author} {\bibfnamefont {R.}~\bibnamefont {Thorngren}},\ }\href
  {https://arxiv.org/abs/2610.22548} {\bibinfo {title} {A thermally and
  perturbatively stable classical spin model in two dimensions}} (\bibinfo
  {year} {2026}),\ \Eprint {https://arxiv.org/abs/2610.22548} {arXiv:2610.22548
  [quant-ph]} \BibitemShut {NoStop}%
\bibitem [{\citenamefont {Pordes}\ \emph {et~al.}(2007)\citenamefont {Pordes},
  \citenamefont {Petravick}, \citenamefont {Kramer}, \citenamefont {Olson},
  \citenamefont {Livny}, \citenamefont {Roy}, \citenamefont {Avery},
  \citenamefont {Blackburn}, \citenamefont {Wenaus}, \citenamefont
  {W{\"u}rthwein}, \citenamefont {Foster}, \citenamefont {Gardner},
  \citenamefont {Wilde}, \citenamefont {Blatecky}, \citenamefont {McGee},\ and\
  \citenamefont {Quick}}]{osg1}%
  \BibitemOpen
  \bibfield  {author} {\bibinfo {author} {\bibfnamefont {R.}~\bibnamefont
  {Pordes}}, \bibinfo {author} {\bibfnamefont {D.}~\bibnamefont {Petravick}},
  \bibinfo {author} {\bibfnamefont {B.}~\bibnamefont {Kramer}}, \bibinfo
  {author} {\bibfnamefont {D.}~\bibnamefont {Olson}}, \bibinfo {author}
  {\bibfnamefont {M.}~\bibnamefont {Livny}}, \bibinfo {author} {\bibfnamefont
  {A.}~\bibnamefont {Roy}}, \bibinfo {author} {\bibfnamefont {P.}~\bibnamefont
  {Avery}}, \bibinfo {author} {\bibfnamefont {K.}~\bibnamefont {Blackburn}},
  \bibinfo {author} {\bibfnamefont {T.}~\bibnamefont {Wenaus}}, \bibinfo
  {author} {\bibfnamefont {F.}~\bibnamefont {W{\"u}rthwein}}, \bibinfo {author}
  {\bibfnamefont {I.}~\bibnamefont {Foster}}, \bibinfo {author} {\bibfnamefont
  {R.}~\bibnamefont {Gardner}}, \bibinfo {author} {\bibfnamefont
  {M.}~\bibnamefont {Wilde}}, \bibinfo {author} {\bibfnamefont
  {A.}~\bibnamefont {Blatecky}}, \bibinfo {author} {\bibfnamefont
  {J.}~\bibnamefont {McGee}},\ and\ \bibinfo {author} {\bibfnamefont
  {R.}~\bibnamefont {Quick}},\ }\bibfield  {title} {\bibinfo {title} {The {Open
  Science Grid}},\ }\href {https://doi.org/10.1088/1742-6596/78/1/012057}
  {\bibfield  {journal} {\bibinfo  {journal} {J. Phys.: Conf. Ser.}\ }\textbf
  {\bibinfo {volume} {78}},\ \bibinfo {pages} {012057} (\bibinfo {year}
  {2007})}\BibitemShut {NoStop}%
\bibitem [{\citenamefont {Sfiligoi}\ \emph {et~al.}(2009)\citenamefont
  {Sfiligoi}, \citenamefont {Bradley}, \citenamefont {Holzman}, \citenamefont
  {Mhashilkar}, \citenamefont {Padhi},\ and\ \citenamefont {Wurthwein}}]{osg2}%
  \BibitemOpen
  \bibfield  {author} {\bibinfo {author} {\bibfnamefont {I.}~\bibnamefont
  {Sfiligoi}}, \bibinfo {author} {\bibfnamefont {D.~C.}\ \bibnamefont
  {Bradley}}, \bibinfo {author} {\bibfnamefont {B.}~\bibnamefont {Holzman}},
  \bibinfo {author} {\bibfnamefont {P.}~\bibnamefont {Mhashilkar}}, \bibinfo
  {author} {\bibfnamefont {S.}~\bibnamefont {Padhi}},\ and\ \bibinfo {author}
  {\bibfnamefont {F.}~\bibnamefont {Wurthwein}},\ }\bibfield  {title} {\bibinfo
  {title} {The pilot way to grid resources using {glideinWMS}},\ }in\ \href
  {https://doi.org/10.1109/CSIE.2009.950} {\emph {\bibinfo {booktitle} {2009
  WRI World Congress on Computer Science and Information Engineering}}},\
  Vol.~\bibinfo {volume} {2}\ (\bibinfo {year} {2009})\ pp.\ \bibinfo {pages}
  {428--432}\BibitemShut {NoStop}%
\bibitem [{\citenamefont {{OSG}}(2006)}]{osg3}%
  \BibitemOpen
  \bibfield  {author} {\bibinfo {author} {\bibnamefont {{OSG}}},\ }\href
  {https://doi.org/10.21231/906P-4D78} {\bibinfo {title} {{OSPool}}} (\bibinfo
  {year} {2006})\BibitemShut {NoStop}%
\bibitem [{\citenamefont {{OSG}}(2015)}]{osg4}%
  \BibitemOpen
  \bibfield  {author} {\bibinfo {author} {\bibnamefont {{OSG}}},\ }\href
  {https://doi.org/10.21231/0KVZ-VE57} {\bibinfo {title} {{Open Science Data
  Federation}}} (\bibinfo {year} {2015})\BibitemShut {NoStop}%
\bibitem [{\citenamefont {Schinzinger}\ and\ \citenamefont
  {Laura}(2003)}]{schinzinger2003conformal}%
  \BibitemOpen
  \bibfield  {author} {\bibinfo {author} {\bibfnamefont {R.}~\bibnamefont
  {Schinzinger}}\ and\ \bibinfo {author} {\bibfnamefont {P.~A.~A.}\
  \bibnamefont {Laura}},\ }\href@noop {} {\emph {\bibinfo {title} {Conformal
  Mapping: Methods and Applications}}}\ (\bibinfo  {publisher} {Dover
  Publications},\ \bibinfo {address} {Mineola},\ \bibinfo {year}
  {2003})\BibitemShut {NoStop}%
\bibitem [{\citenamefont {Divi}\ \emph {et~al.}(2026)\citenamefont {Divi},
  \citenamefont {Lessa},\ and\ \citenamefont {Wang}}]{divi2026local}%
  \BibitemOpen
  \bibfield  {author} {\bibinfo {author} {\bibfnamefont {F.}~\bibnamefont
  {Divi}}, \bibinfo {author} {\bibfnamefont {L.~A.}\ \bibnamefont {Lessa}},\
  and\ \bibinfo {author} {\bibfnamefont {C.}~\bibnamefont {Wang}},\ }\href
  {https://arxiv.org/abs/2605.28967} {\bibinfo {title} {Local strong-to-weak
  spontaneous symmetry breaking}} (\bibinfo {year} {2026}),\ \Eprint
  {https://arxiv.org/abs/2605.28967} {arXiv:2605.28967 [quant-ph]} \BibitemShut
  {NoStop}%
\bibitem [{\citenamefont {Liu}\ \emph {et~al.}(2026)\citenamefont {Liu},
  \citenamefont {Yi},\ and\ \citenamefont {Else}}]{liu2026local}%
  \BibitemOpen
  \bibfield  {author} {\bibinfo {author} {\bibfnamefont {R.}~\bibnamefont
  {Liu}}, \bibinfo {author} {\bibfnamefont {J.}~\bibnamefont {Yi}},\ and\
  \bibinfo {author} {\bibfnamefont {D.~V.}\ \bibnamefont {Else}},\ }\href
  {https://arxiv.org/abs/2605.28925} {\bibinfo {title} {A local description of
  strong symmetries and strong-to-weak symmetry breaking in quantum many-body
  systems}} (\bibinfo {year} {2026}),\ \Eprint
  {https://arxiv.org/abs/2605.28925} {arXiv:2605.28925 [quant-ph]} \BibitemShut
  {NoStop}%
\bibitem [{\citenamefont {Vidal}(2007)}]{Vidal2007}%
  \BibitemOpen
  \bibfield  {author} {\bibinfo {author} {\bibfnamefont {G.}~\bibnamefont
  {Vidal}},\ }\bibfield  {title} {\bibinfo {title} {Classical simulation of
  infinite-size quantum lattice systems in one spatial dimension},\ }\href
  {https://doi.org/10.1103/PhysRevLett.98.070201} {\bibfield  {journal}
  {\bibinfo  {journal} {Phys. Rev. Lett.}\ }\textbf {\bibinfo {volume} {98}},\
  \bibinfo {pages} {070201} (\bibinfo {year} {2007})}\BibitemShut {NoStop}%
\bibitem [{\citenamefont {Ferris}\ and\ \citenamefont
  {Vidal}(2012)}]{Ferris2012}%
  \BibitemOpen
  \bibfield  {author} {\bibinfo {author} {\bibfnamefont {A.~J.}\ \bibnamefont
  {Ferris}}\ and\ \bibinfo {author} {\bibfnamefont {G.}~\bibnamefont {Vidal}},\
  }\bibfield  {title} {\bibinfo {title} {Perfect sampling with unitary tensor
  networks},\ }\href {https://doi.org/10.1103/PhysRevB.85.165146} {\bibfield
  {journal} {\bibinfo  {journal} {Phys. Rev. B}\ }\textbf {\bibinfo {volume}
  {85}},\ \bibinfo {pages} {165146} (\bibinfo {year} {2012})}\BibitemShut
  {NoStop}%
\end{thebibliography}

%

\end{document}